\documentclass[pdflatex,sn-nature]{sn-jnl}
\usepackage{graphicx}
\usepackage{amsmath,amssymb}
\usepackage{fix-cm}
\usepackage{booktabs,tabularx,array,longtable}
\usepackage{manyfoot,xcolor,placeins}
\makeatletter
\providecommand{\headerps@out}[1]{}
\makeatother
\usepackage{xr-hyper}
\usepackage{hyperref}
\usepackage{xurl}
\setcitestyle{super,sort&compress}
\makeatletter
\renewcommand\NAT@open{}
\renewcommand\NAT@close{}
\renewcommand\@biblabel[1]{#1.}
\makeatother
\hypersetup{hidelinks}


\renewcommand{\floatpagefraction}{0.8}

\newcounter{supnote}
\newcommand{\suppnote}[2]{\FloatBarrier\refstepcounter{supnote}\section*{Supplementary Note \thesupnote: #1}\label{#2}\addcontentsline{toc}{section}{Supplementary Note \thesupnote: #1}}

\usepackage[strict]{changepage}
\newcommand{\figblock}[1]{\vbox to \textheight{\vss\checkoddpage\hbox to \textwidth{%
  \hspace*{\dimexpr(\paperwidth-180mm)/2-1in-\hoffset-\ifoddpage\oddsidemargin\else\evensidemargin\fi\relax}%
  \begin{minipage}{180mm}#1\end{minipage}\hss}\vss}}
\newcounter{edfig}
\newenvironment{edfigure}{\begin{figure}[tp]\refstepcounter{edfig}\renewcommand{\figurename}{Extended Data Fig.}%
  \renewcommand{\thefigure}{\arabic{edfig}}\addtocounter{figure}{-1}}{\end{figure}}

\makeatletter
\newcounter{paper@authors}
\def\paper@mainauthors{}
\def\paper@affils{}
\def\paper@corraffil{0}
\newcommand{\paperauthor}[3]{
  \g@addto@macro\paper@mainauthors{\author[#1]{\fnm{#2} \sur{#3}}}%
  \stepcounter{paper@authors}%
  \expandafter\gdef\csname paper@si@\arabic{paper@authors}\endcsname{#2 #3\textsuperscript{#1}}}
\newcommand{\papercorrespondingauthor}[4]{
  \g@addto@macro\paper@mainauthors{\author*[#1]{\fnm{#2} \sur{#3}}\email{#4}}%
  \stepcounter{paper@authors}%
  \expandafter\gdef\csname paper@si@\arabic{paper@authors}\endcsname{#2 #3\textsuperscript{#1,*}}%
  \gdef\correspondingname{#2 #3}\gdef\correspondingemail{#4}\gdef\paper@corraffil{#1}}
\newcommand{\paperaffil}[6]{
  \g@addto@macro\paper@affils{\paper@affil{#1}{#2}{#3}{#4}{#5}{#6}}}
\newcommand{\makemaintitleblock}{%
  \title{\papertitle}%
  \paper@mainauthors
  \def\paper@affil##1##2##3##4##5##6{%
    \ifnum##1=\paper@corraffil\relax
      \affil*[##1]{\orgdiv{##2}, \orgname{##3}, \orgaddress{\city{##4}, \state{##5}, \country{##6}}}%
    \else
      \affil[##1]{\orgdiv{##2}, \orgname{##3}, \orgaddress{\city{##4}, \state{##5}, \country{##6}}}%
    \fi}%
  \paper@affils}
\newcommand{\paper@siauthorlist}{%
  \@tempcnta=\z@
  \loop\advance\@tempcnta\@ne
    \ifnum\@tempcnta>\@ne\ifnum\@tempcnta=\value{paper@authors}\ and \else, \fi\fi
    \csname paper@si@\the\@tempcnta\endcsname
  \ifnum\@tempcnta<\value{paper@authors}\repeat}
\newcommand{\makesititle}{%
  \thispagestyle{empty}%
  \vspace*{40mm}%
  \begin{center}
  {\large\bfseries Supplementary Information\par}
  \vspace{10pt}
  {\Large\bfseries \papertitle\par}
  \vspace{16pt}
  {\paper@siauthorlist\par}
  \vspace{6pt}
  {\small\def\paper@affil##1##2##3##4##5##6{\textsuperscript{##1}##2, ##3, ##4, ##5, ##6\par}\paper@affils}
  \vspace{12pt}
  {\textsuperscript{*}Corresponding author: \correspondingname\ (\correspondingemail)\par}
  \end{center}
  \vspace{20pt}}
\makeatother

\makeatletter
\newcommand{\siformat}{%
  \renewcommand{\tablename}{Supplementary Table}%
  \renewcommand{\theequation}{S\arabic{equation}}%
  \renewcommand{\theHequation}{S\arabic{equation}}%
  \renewcommand{\theHtable}{S\arabic{table}}%
  \renewcommand{\contentsname}{Contents}%
  \renewcommand{\refname}{Supplementary References}%
  \renewcommand{\bibname}{Supplementary References}%
  \renewcommand{\listtablename}{Supplementary Tables}%
  \def\LT@makecaption##1##2##3{\LT@mcol\LT@cols c{\hbox to\z@{\hss\parbox[t]\LTcapwidth{\@tablecaption{##2}{##3}\vskip\belowcaptionskip}\hss}}}}
\makeatother

\makeatletter
\newcommand*{\addFileDependency}[1]{\typeout{(#1)}\@addtofilelist{#1}\IfFileExists{#1}{}{\typeout{No file #1.}}}
\makeatother

\def\papertitle{Self-sustaining small modular reactor deployment remains challenging despite surging US data center demand}

\paperauthor{1,2}{Honglin}{Li}
\paperauthor{3}{Jie}{Zhang}
\paperauthor{4}{Qiwei}{Zhang}
\paperauthor{1}{Hongyu}{Wu}
\paperauthor{5}{Fangxing}{Li}
\papercorrespondingauthor{1}{Buxin}{She}{bshe@ksu.edu}

\paperaffil{1}{Department of Electrical and Computer Engineering}{Kansas State University}{Manhattan}{KS}{USA}
\paperaffil{2}{Department of Civil and Environmental Engineering}{Princeton University}{Princeton}{NJ}{USA}
\paperaffil{3}{Department of Mechanical Engineering}{The University of Texas at Dallas}{Richardson}{TX}{USA}
\paperaffil{4}{Department of Electrical Engineering}{The University of Texas at San Antonio}{San Antonio}{TX}{USA}
\paperaffil{5}{Department of Electrical Engineering and Computer Science}{The University of Tennessee}{Knoxville}{TN}{USA}
\usepackage{bibunits}
\defaultbibliographystyle{sn-nature}
\defaultbibliography{references}
\hypersetup{pdftitle={\papertitle}}
\makeatletter
\let\combined@newlabel\newlabel
\def\newlabel#1#2{\combined@newlabel{#1}{#2}\combined@newlabel{main-#1}{#2}\combined@newlabel{si-#1}{#2}}
\makeatother
\begin{document}
\renewcommand{\bibliography}[1]{\putbib[#1]}
\renewcommand{\floatpagefraction}{0.5}
\makemaintitleblock
\begin{bibunit}

\newcommand{\JZ}[1]{{{\textcolor{blue}{\textbf{JZ: }}}{\textcolor{red}{\textbf{#1}}}}}

\newcommand{\HL}[1]{%
    \begingroup
    \color{orange}\bfseries
    {\color{purple}HL: }%
    #1\par
    \endgroup
}

\definecolor{BuxinGreen}{RGB}{0,120,100}
\newcommand{\BS}[1]{{\textcolor{BuxinGreen}{\textbf{BS: #1}}}}

\abstract{Small modular reactors (SMRs) need a steady sequence of orders to become cheaper, but high first-plant costs make such a sequence difficult to start. Whether surging data center demand can start this sequence and make deployment self-sustaining is unclear. Our model links data center projects and reactor sites to procurement schedules and learning across 47 cost items. We find no orders at buyers' baseline prices despite sufficient demand and land. Serving all candidate load would cut new-plant cost by only 15\%, and even unlimited experience would leave SMRs uncompetitive at those prices. Additional revenue can enable first orders, but most of this load arrives before SMRs can deliver and reopens only at contract renewal. Extending tax credits through these renewals raises orders tenfold, yet orders stop when credits expire. Under favorable learning, orders in most paths resume at renewal after early support ends and later decline. Translating surging demand into self-sustaining SMR deployment will depend on broader cost learning, procurement matched to reactor lead times and support aligned with contract renewals.}
\maketitle

Conventional light-water reactors reached capacities exceeding one gigawatt (GW) as developers pursued economies of scale. Small modular reactors (SMRs) are instead expected to lower costs through standardized designs, factory fabrication, multi-unit sites and learning from repeated construction of the same design\cite{NEA2021,Locatelli2014,mignacca2020}. Energy system planning studies often represent this learning as a cost reduction of about 10\% with each doubling of cumulative experience\cite{aboujaoude2024,nrelatb2024}. Developers need a steady sequence of orders to accumulate this experience, but high first-plant costs make such a sequence difficult to start. The first plants typically rely on public support, and deployment becomes self-sustaining when later plants can attract buyers without it. Even a first round of orders has proved hard to secure. In 2024, the US Department of Energy identified a committed order book of five to ten deployments of one design as an initial step toward commercial liftoff, but it reported no such commitments\cite{doe2024liftoff}. The 462-megawatt (MW) project planned as the first NuScale plant had already been canceled in 2023 after too few utilities committed to buying its electricity at a target price of 89 US dollars (USD) per megawatt-hour (MWh)\cite{WNN2023CFPP,UAMPS2023}.

Rapid growth in US data center electricity demand\cite{smith2026} has raised concerns about electricity shortages\cite{nerc2025ltra} and could provide the buyers needed for such an order book. Data center loads can be large and geographically concentrated. To secure firm, low-carbon power, several major operators have signed nuclear procurement agreements or issued solicitations, and some cover multiple SMRs of a single design\cite{google2024kairos,Meta2024RFP,WNN2024Amazon}. If this demand produced repeated orders, the resulting experience could make later plants cheap enough to attract buyers without public support. Yet prospective load becomes an SMR order only if a reactor can serve it at the right place and time.

Turning demand growth into self-sustaining deployment involves two hurdles. Initial orders need buyer premiums, carbon pricing or public support to offset high first-plant costs. Later orders must continue after public support ends, which depends on how far plant costs fall with experience and on when buyers sign contracts. Both planning studies and nuclear cost studies that separate factory and site learning apply learning to most of the plant cost\cite{aboujaoude2024,nrelatb2024,stewart2022,vanatta2025}. Yet when part of a technology's cost does not fall with experience, the technology as a whole learns more slowly, and its learning rate declines as the other parts become cheaper\cite{ferioli2009}. Timing has received less attention, although large cost reductions may come too late if buyers have already contracted for power. Recent models of SMR deployment and policy assume that demand is available whenever reactors become profitable\cite{vanatta2025,garrouste2026}. Siting studies identify feasible reactor locations without linking them to buyers' procurement schedules\cite{geo_belles2012,omitaomu2022}. Public support is also temporary, and the US investment tax credit (ITC) for new nuclear plants phases out in 2034 and 2035\cite{irs48e}. It remains unclear whether demand growth can make SMR deployment self-sustaining when cost learning, contract timing and the end of public support are considered together.

\begin{figure}[p]
\figblock{%
\makebox[\linewidth][c]{\includegraphics[width=180mm]{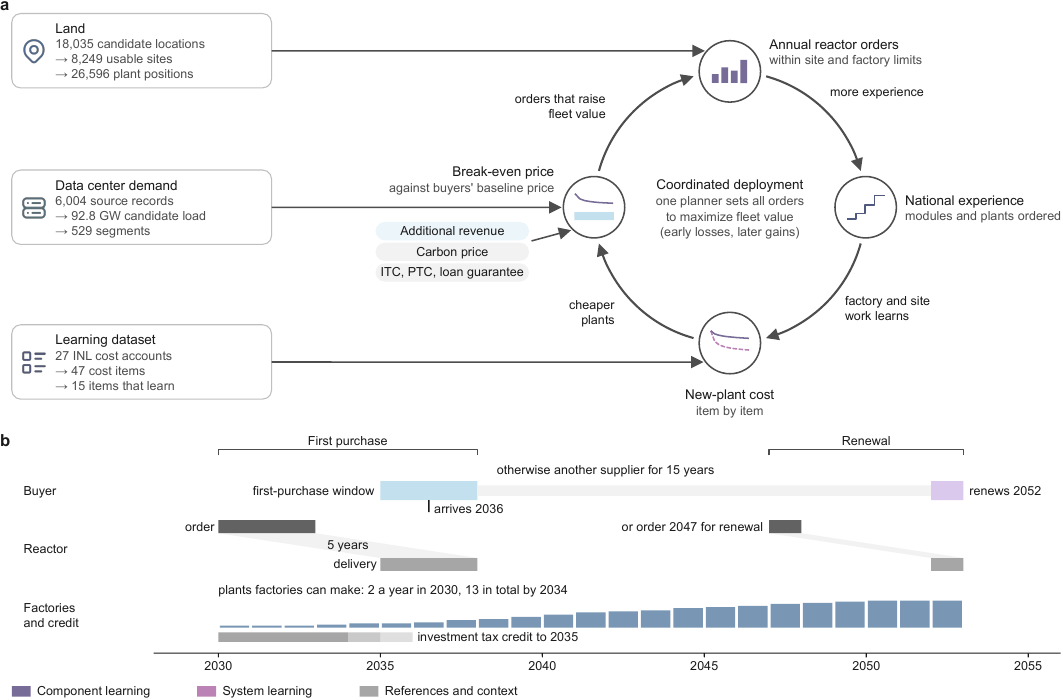}}
\caption{\textbf{Study framework and the timing of electricity procurement.} \textbf{a}, Three national datasets feed an annual deployment model for 2030--2060, with counts shown at each step. A central planner coordinates reactor orders to maximize their combined lifetime value. Each order adds to national experience, which lowers the cost of later plants item by item and with it the break-even electricity price. The model compares this price with each buyer's baseline price, and additional revenue, carbon pricing and public support affect whether an order is viable. \textbf{b}, Illustrative procurement and delivery timeline for a data center entering operation in 2036. To serve its initial electricity contract, an SMR must be ordered in 2030--2032 and delivered in 2035--2037. Otherwise, the buyer signs with an alternative supplier for 15 years after its window closes and returns at renewal in 2052. The lower rows show annual factory production capacity and the reference investment tax credit, with darker shading for higher credit rates. The colors used here for component and system learning are used again in later figures that compare the two representations. INL, Idaho National Laboratory; ITC, investment tax credit; PTC, production tax credit.}
\label{fig:framework}
}
\end{figure}

We address this question with an annual model of SMR deployment across the contiguous United States from 2030 to 2060 (Fig.~\ref{fig:framework}). The model links announced data center projects to candidate reactor sites and buyers' procurement schedules, and a central planner coordinates orders to maximize their combined value. This coordination favors SMRs by letting gains from later plants offset losses on early ones. We compile learning evidence for 47 items in the Idaho National Laboratory (INL) cost structure\cite{aboujaoude2024} and compare two representations of learning. Under component learning, factory and site items follow their own learning rates and the remaining items keep their first-plant costs. Under system learning, a single rate applies to most plant cost, as in planning studies. We identify what a first order requires and test whether later orders continue and pay for themselves after public support ends. We find that the planner places no orders at buyers' baseline prices, although data center demand and candidate sites are sufficient. Serving all candidate load would lower new-plant cost by 15\% under component learning, whereas system learning would lower it by nearly half. Additional revenue can make first orders viable, but most initial procurement opportunities close before reactors can deliver power. Much of the candidate load opens to SMRs only at contract renewal. When the ITC is extended through these renewals, orders rise until the credit expires and then stop. Under system learning, orders resume at contract renewal after support ends in 2035 and persist only with later demand growth. Our results suggest that surging demand alone is unlikely to make SMR deployment self-sustaining and that its effect on later orders depends on how much of the plant cost falls with experience.

\section*{Results}

\subsection*{Sufficient demand and land do not translate into orders}

\begin{figure}[p]
\figblock{%
\makebox[\linewidth][c]{\includegraphics[width=180mm]{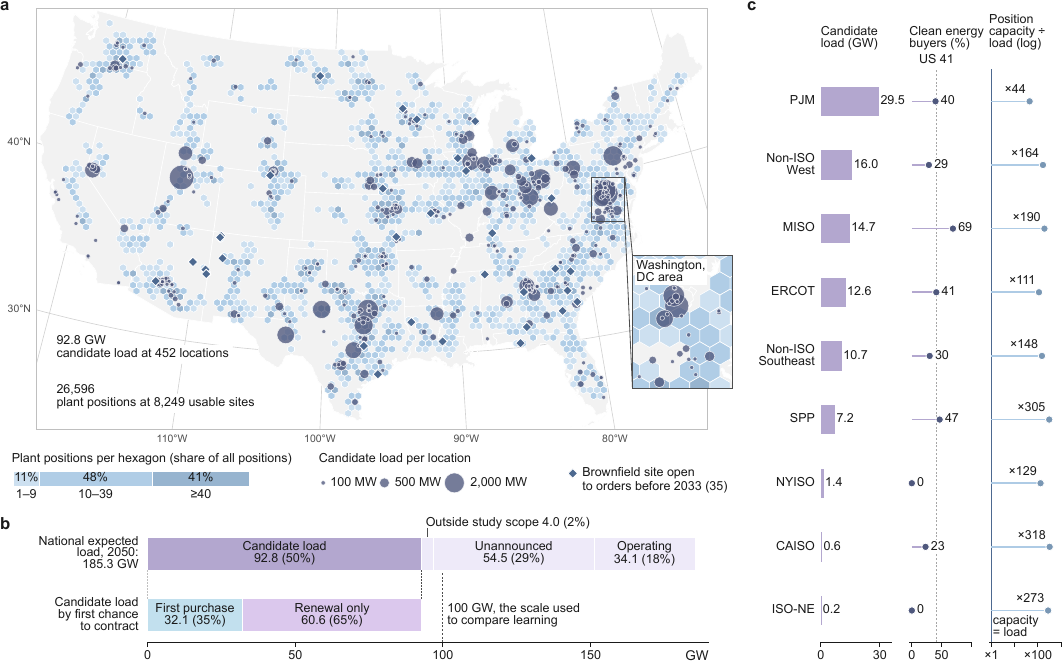}}
\caption{\textbf{Data center demand and potential reactor sites in the contiguous United States.} \textbf{a}, Locations of candidate data center load and available reactor plant positions. Plant positions are aggregated in hexagons about 47\,km across, and demand locations below 88\,MW share the smallest symbol. Diamonds mark the 35 brownfield sites at existing nuclear and coal facilities that open to orders before 2033. The Washington, DC inset is enlarged threefold, and the maps use an Albers equal-area projection with graticules at 10\textdegree{} intervals. \textbf{b}, Expected national data center load in 2050 and candidate load grouped by earliest procurement opportunity. Percentages give shares within each bar, and the dashed line marks 100\,GW. The lower bar leaves out 6.9\,MW of candidate load that no plant position can reach, and totals may differ slightly owing to rounding. \textbf{c}, Candidate load by region, with the share held by clean energy buyers (hyperscale operators) and the ratio of available reactor capacity (plant positions $\times$ 0.462\,GW) to candidate load. ISO, independent system operator or regional transmission organization; Non-ISO, regions outside organized wholesale markets; PJM, PJM Interconnection; MISO, Midcontinent Independent System Operator; ERCOT, Electric Reliability Council of Texas; SPP, Southwest Power Pool; NYISO, New York Independent System Operator; CAISO, California Independent System Operator; ISO-NE, ISO New England.}
\label{fig:orderbook}
}
\end{figure}

For each year from 2030 to 2060, the model determines how many SMR plants to order, where to build them and which data centers they would serve. Factory capacity, site readiness and buyers' purchase windows constrain these choices (Fig.~\ref{fig:framework}a; Methods). Announced projects account for 92.8\,GW of the 185.3\,GW of US data center demand projected for 2050 (Fig.~\ref{fig:orderbook}a,b). Their locations and expected in-service dates are known, and we treat this load as the candidate load (Supplementary Note~\ref{si-note:demand}). Supplying all candidate load would require about 100\,GW of reactor capacity at 93\% availability, or 216 plants of six 77-MW modules.

Land suitable for reactors far exceeds what this market needs. National exclusion layers leave 8,249 usable sites among 18,035 candidate points. Together, these sites offer 26,596 plant positions, each of which can hold one plant of six 77-MW modules (Fig.~\ref{fig:orderbook}a, Extended Data Fig.~\ref{ed:siting} and Supplementary Note~\ref{si-note:siting}). Even in PJM Interconnection, which has the largest candidate load, available plant capacity is 43.8 times that load, and the ratio is higher in every other region shown (Fig.~\ref{fig:orderbook}c and Extended Data Fig.~\ref{ed:regions}a). Halving the number of plant positions or increasing it 100-fold changes optimized deployment by no more than one plant (Supplementary Note~\ref{si-note:results}).

Our reference case assumes mid-range first-plant costs, component learning, a 7\% real cost of capital, 20-year contracts, the reference ITC\cite{irs48e} and coordinated deployment. Under these assumptions, no reactor is ordered at buyers' baseline prices, which we set at the wholesale price plus the delivery and capacity charges that each buyer would otherwise pay. We treat hyperscale operators, which hold 41\% of candidate load, as clean energy buyers and add 15\,USD per MWh for clean supply to their baseline price (Fig.~\ref{fig:orderbook}c). To find how much more a first order needs, we let every reactor contract earn the same additional revenue per MWh above the baseline price, whether it comes from buyers, public support or another source. The smallest amount that leads to an order, which we call the entry level, is 85.5\,USD per MWh (Fig.~\ref{fig:learning}d). That is more than the baseline price of most candidate load (Fig.~\ref{fig:learning}a), so the main barrier to a first order is the price of reactor electricity.

\subsection*{Component learning leaves a persistent price gap}

\begin{figure}[p]
\figblock{%
\makebox[\linewidth][c]{\includegraphics[width=180mm]{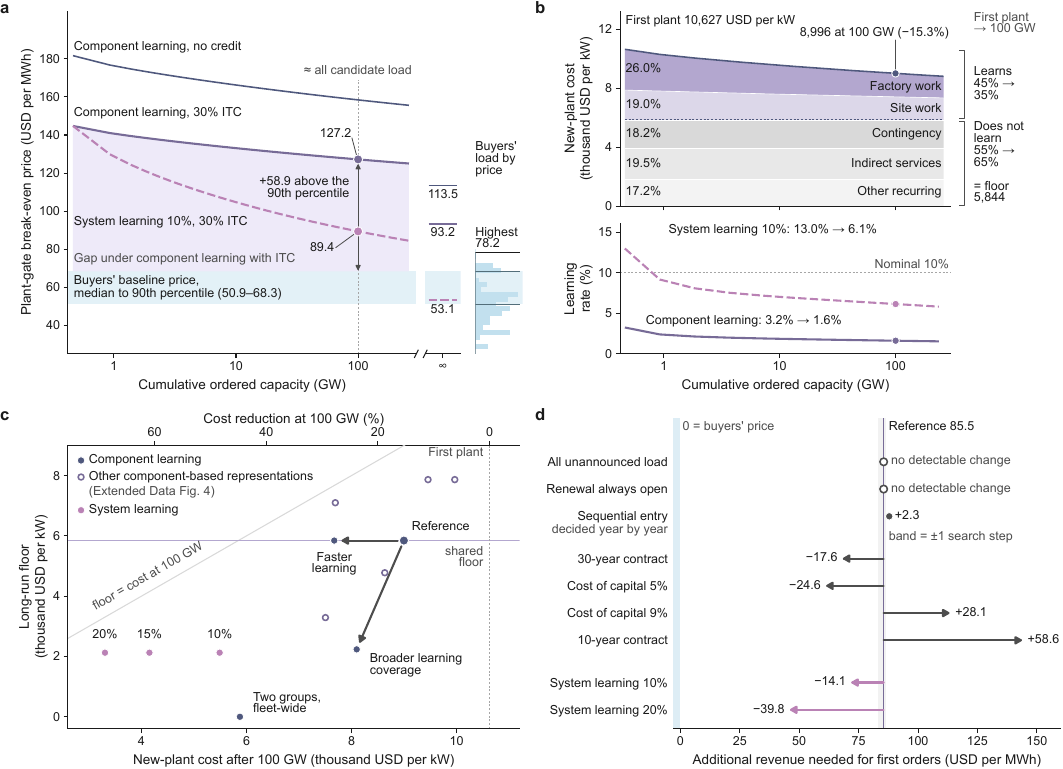}}
\caption{\textbf{Reactor cost trajectories and the revenue gap to first orders.} \textbf{a}, Plant-gate break-even electricity prices at the mid-range first-plant cost with a 7\% real cost of capital and 20-year contracts, compared with buyers' load-weighted baseline prices. Baseline prices include delivery and capacity charges and the value of clean electricity, which plant-gate prices exclude. The vertical line marks 100\,GW, about the capacity needed to supply all candidate load, and the $\infty$ column gives the price that each curve approaches with unlimited experience. The histogram shows candidate load by baseline price in 2.5\,USD per MWh bins. \textbf{b}, New-plant cost composition under component learning (top) and the whole-plant learning rate that results (bottom), defined as the percentage cost reduction per doubling of cumulative experience. Band labels give shares of first-plant cost, and totals may differ owing to rounding. Under system learning, a 10\% rate per doubling of cumulative modules applies to 80\% of first-plant cost. Because experience is counted in modules, the implied whole-plant rate starts above the nominal 10\% and then declines as the non-learning 20\% share grows. \textbf{c}, New-plant cost after 100\,GW of orders and the long-run cost floor under each learning representation. Arrows show how faster learning and broader coverage move the reference case. Faster learning doubles factory rates and triples site rates, whereas broader coverage lets contingencies scale with learned costs and indirect services decline with experience. Points on the diagonal would have no cost left to learn beyond 100\,GW. \textbf{d}, Changes in the additional revenue needed for a first order when assumptions are varied one at a time from the reference case. The changes are calculated from the upper bounds of the search intervals and may differ by 0.1 from differences between the rounded values shown. ITC, investment tax credit; USD, United States dollars.}
\label{fig:learning}
}
\end{figure}

To see how far repeated orders could lower this price, we compare buyers' baseline prices with the plant-gate break-even price of SMRs (Fig.~\ref{fig:learning}a; Methods). This is the constant contract price at which a plant ordered at a given point in the national sequence has a net present value of zero. Buyers' load-weighted baseline price is 50.9\,USD per MWh at the median and 68.3\,USD per MWh at the 90th percentile. Without tax credits, the first SMR plant needs 181.7\,USD per MWh to break even, and a new plant would still need 158.4\,USD per MWh after 100\,GW of cumulative orders. Even with unlimited experience, the break-even price remains 113.5\,USD per MWh without credits and 93.2\,USD per MWh with a 30\% ITC, and both lie above the 90th-percentile baseline price. Under component learning, no growth in demand can close this gap.

This gap reflects the limited share of plant cost that falls with experience. We apply learning rates of 2--8\% per doubling to 15 of the 47 items in our dataset (Supplementary Note~\ref{si-note:learning}). Factory work accounts for 26.0\% of first-plant cost and site work for another 19.0\% (Fig.~\ref{fig:learning}b). The remaining 55.0\% does not fall with cumulative orders and comprises contingencies for project-specific risks, indirect services (such as construction management) and recurring expenses (such as site materials and licensing). These costs are set separately for each project or by market prices, so we hold them constant (Methods). As factory and site costs fall, these fixed items form a growing share of new-plant cost, which lowers the whole-plant learning rate from 3.2\% for the first plant to 1.6\% near 100\,GW. Over that range, new-plant cost declines by 15.3\%, from 10,627 to 8,996\,USD per kilowatt (kW).

The system learning common in planning models gives a much larger reduction. It applies a single rate of 10\% per doubling of cumulative modules to 80\% of first-plant cost and cuts new-plant cost by 48.4\% over the same 100\,GW (Supplementary Note~\ref{si-note:metrics}). Compared with component learning, it uses a higher rate on nearly twice as much of the plant's cost. With a 30\% ITC, the break-even price after 100\,GW is 127.2\,USD per MWh under component learning and 89.4\,USD per MWh under system learning. That difference closes about two-thirds of the remaining gap to the 90th-percentile baseline price.

Faster learning and broader coverage affect different parts of the cost curve (Fig.~\ref{fig:learning}c). When factory rates double and site rates triple, new-plant cost after 100\,GW falls to 7,670\,USD per kW, but the long-run cost floor remains at 5,844\,USD per kW. Under broader coverage, contingencies scale with learned costs and indirect services decline with experience. The floor then drops to 2,236\,USD per kW, although the reduction within 100\,GW is 23.8\%. None of the component learning variants reaches the 48.4\% reduction under system learning (Extended Data Fig.~\ref{ed:learning} and Supplementary Note~\ref{si-note:metrics}).

With learning this limited, savings on later plants do little to pay for the first ones (Fig.~\ref{fig:learning}d). Coordination lowers the entry level by 2.3\,USD per MWh relative to sequential entry, in which each year's orders must pay for themselves. Adding all unannounced data center load leaves the entry level unchanged. Under low first-plant costs and 20\% system learning, coordination lowers it by 29.3\,USD per MWh (Extended Data Fig.~\ref{ed:perspectives}a).

First-plant costs, learning, financing and contract duration matter much more (Fig.~\ref{fig:learning}d and Extended Data Fig.~\ref{ed:heatmap}). When first-plant cost is scaled from 0.75 to 1.5 times the mid-range value, the entry level rises from 57.4 to 139.5\,USD per MWh. At the mid-range first-plant cost, 20\% system learning lowers it to 45.7\,USD per MWh. If buyers' alternatives are priced at retail tariffs instead of wholesale-based baseline prices, the entry level falls to about 15\,USD per MWh (Extended Data Fig.~\ref{ed:single}). Our reference uses wholesale-based prices because grid-connected buyers would keep paying some of the network costs in retail tariffs even with reactor supply.

\subsection*{Most candidate load arrives before reactors can serve it}

Bridging the price gap may enable a first order, but later orders must coincide with buyers' procurement decisions. We assume a data center can contract with an SMR only if the reactor starts delivering no more than one year before or after its load enters service. A plant takes at least five years from order to delivery, and longer where grid connection is slower. For a data center opening in 2036, reactors must be ordered in 2030--2032 (Fig.~\ref{fig:framework}b). Otherwise, the buyer contracts with another supplier for 15 years after its purchase window closes and can procure from an SMR when that contract comes up for renewal (Methods).

\begin{figure}[p]
\figblock{%
\makebox[\linewidth][c]{\includegraphics[width=180mm]{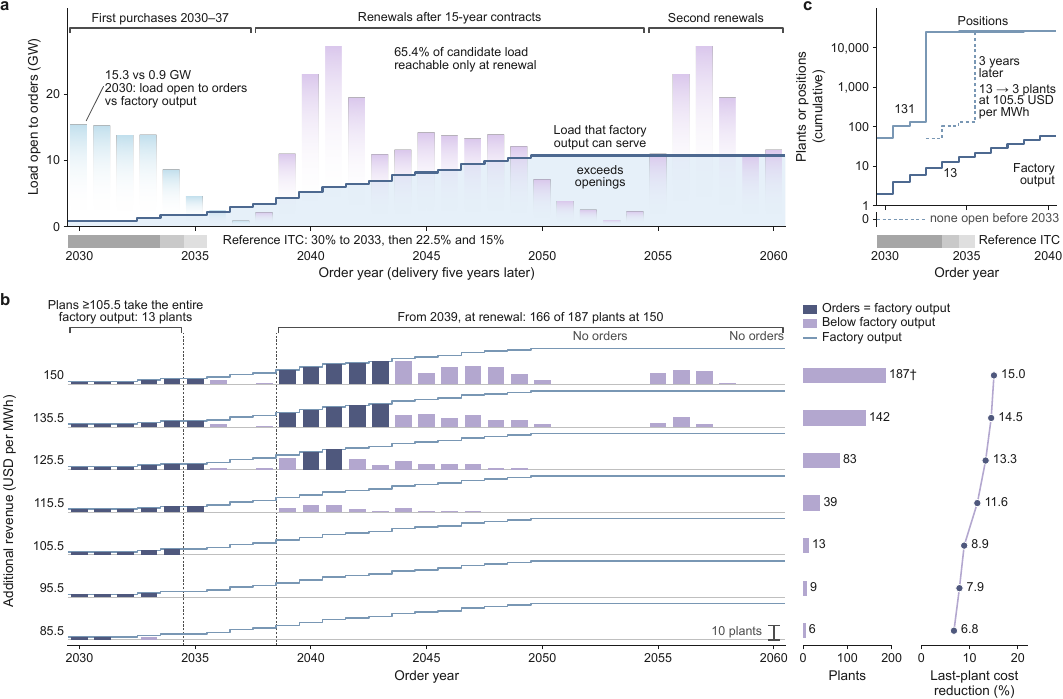}}
\caption{\textbf{Procurement timing, manufacturing capacity and optimized reactor orders.} \textbf{a}, Candidate load open to new reactor contracts in each order year, compared with the load that annual factory output could supply. A demand segment may appear in several years, so summing the bars would count some segments more than once. The strip below the axis shows the reference ITC. \textbf{b}, Annual orders in plans optimized at additional revenue levels from the entry level of 85.5\,USD per MWh up to 150\,USD per MWh. All plans use reference case assumptions, and the rows share one bar scale. Dotted vertical lines mark the end of 2034 and the start of 2039. No orders appear in 2059--2060 despite remaining procurement opportunities, and this may partly reflect the finite model horizon. Columns on the right give total plant orders and the percentage reduction in the last plant's cost relative to the first. The plan marked \dag\ reached the solver time limit with an optimality gap of 0.2\%. \textbf{c}, Cumulative reactor plant positions available for orders and cumulative factory output on a logarithmic scale, with the reference ITC below the axis. The dashed line shows site availability delayed by three years. ITC, investment tax credit; USD, United States dollars.}
\label{fig:clocks}
}
\end{figure}

The first wave of data center demand arrives too early for reactors to serve it. By 2033, 55.8\,GW of the 92.8\,GW candidate load has entered service (Extended Data Fig.~\ref{ed:demand}a), whereas reactors ordered in 2030 cannot deliver until 2035. Demand open to an initial SMR contract peaks at 15.3\,GW in the 2030 order year, when the factory capacity we specify covers two plants. By 2037, that demand has fallen to 0.8\,GW, while annual factory capacity has risen to seven plants and the reference ITC has phased out (Fig.~\ref{fig:clocks}a). In all, 65.4\% of candidate load opens to SMRs only at contract renewal, and plants to serve it can be ordered mostly from 2039 onward (Figs.~\ref{fig:orderbook}b and~\ref{fig:clocks}a).

Coordinated plans at two levels of additional revenue show how this mismatch shapes deployment (Fig.~\ref{fig:clocks}b). We set these levels at 105.5\,USD per MWh (20\,USD per MWh above the entry level) and 150\,USD per MWh (the highest level tested) and reuse them in later comparisons. At 105.5\,USD per MWh, the model uses all factory output to order 13 plants by 2034 and stops ordering once the ITC falls to 15\% in 2035. At 150\,USD per MWh, it orders 187 plants over the study period, including 13 before 2035 and 166 from 2039 onward for buyers returning at contract renewal. By 2040, 7.9\,GW of this capacity is in operation (Extended Data Fig.~\ref{ed:paths}).

Although total orders differ 14-fold between the two plans, the last plant costs 8.9\% less than the first in the smaller plan and 15.0\% less in the larger one (Fig.~\ref{fig:clocks}b). In the 187-plant plan, new-plant cost falls by 10.2\% through 2038, and the 166 later orders contribute about a third of the total reduction (Supplementary Note~\ref{si-note:results}). Each successive doubling of experience takes more plants, and the whole-plant learning rate continues to fall.

We allow earlier site preparation at existing nuclear and coal facilities, so 35 brownfield sites can hold 131 plants before 2033, which is about ten times factory output through 2034 (Figs.~\ref{fig:orderbook}a and~\ref{fig:clocks}c). Delaying all sites by three years leaves no plant positions available before 2033 and moves the opening of the main group of new sites from 2033 to 2036, after the reference ITC has expired. Orders at 105.5\,USD per MWh then fall from 13 to 3. Faster manufacturing growth (40\% a year with a doubled national ceiling) raises orders at 105.5\,USD per MWh to 17 plants and moves the average order year at 150\,USD per MWh about three years earlier (Extended Data Fig.~\ref{ed:manufacturing}). Under reference siting, factory capacity and the credit period constrain early deployment.

\subsection*{Support and demand raise orders but learning decides whether they last}

\begin{figure}[p]
\figblock{%
\makebox[\linewidth][c]{\includegraphics[width=180mm]{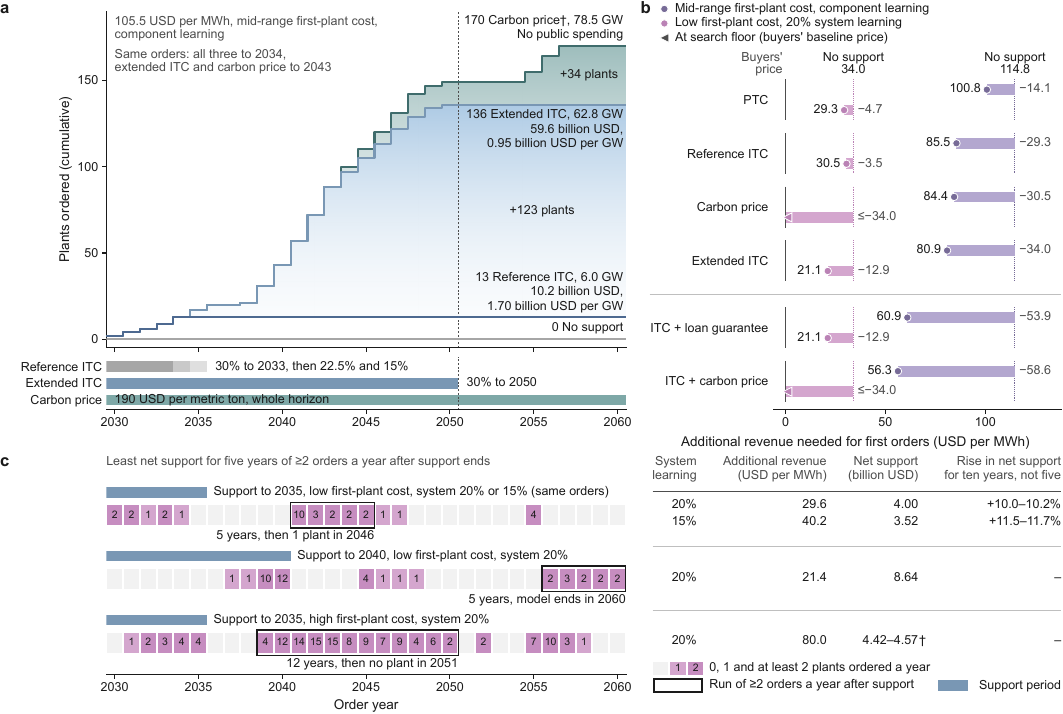}}
\caption{\textbf{How policy duration affects entry, deployment and subsequent orders.} \textbf{a}, Cumulative plant orders under four policies at 105.5\,USD per MWh of additional revenue, with mid-range first-plant costs and component learning. The carbon price case applies 190\,USD per metric ton of carbon dioxide (2020 dollars) without an ITC. Labels report plant counts, the associated capacity and public support as a 2030 present value, both in total and per GW. Public support counts tax credits only and excludes the additional revenue, which is the same in every case (Supplementary Table~\ref{si-tab:fiscal}). The plan marked \dag\ reached the solver time limit (0.8\% optimality gap). \textbf{b}, Additional revenue needed for a first order under each policy and its reduction relative to the case without support, for mid-range first-plant costs with component learning and for low first-plant costs with 20\% system learning. The loan guarantee lowers the cost of capital by two percentage points for orders through 2035. Values are the upper bounds of the search intervals, and reductions are differences between those bounds. \textbf{c}, Minimum net public support for four favorable deployment paths, two of which share the top row. Net support is the present value of flexible early support minus what is recovered later (Methods). Three paths use additional revenue 5\,USD per MWh above their continuity thresholds, and the high-cost path uses 80.0\,USD per MWh (Supplementary Note~\ref{si-note:results}). At some point after support ends, each path must place at least two orders per year for five consecutive years. Every annual batch ordered after support ends must have nonnegative lifetime value, and additional revenue remains in effect after support ends. For the high-cost path, net support ranges from the solver bound to the value of the best plan found (3.4\% optimality gap, \dag). The last column shows how much net support rises when ten consecutive years of orders are required instead of five, and dashes mark cases not solved. ITC, investment tax credit; PTC, production tax credit; USD, United States dollars.}
\label{fig:policy}
}
\end{figure}

Support works best when it lasts until buyers return at contract renewal. We compare the reference ITC with a carbon price on emissions from buyers' alternative supply. This carbon price is 190\,USD per metric ton of carbon dioxide (2020 dollars)\cite{epa2023scc} and applies without the ITC. The two policies each lower the entry level by about 30\,USD per MWh (Fig.~\ref{fig:policy}b). Yet at 105.5\,USD per MWh of additional revenue, the model orders 13 plants under the ITC and 170 under the carbon price (Fig.~\ref{fig:policy}a). The ITC phases out in 2034--2035, before most buyers return at contract renewal. The carbon price still applies when they return and keeps raising the cost of their alternative supply. Extending a 30\% ITC to 2050 raises orders tenfold to 136 plants, and annual orders match those under the carbon price through 2043. When the extended credit expires, orders stop.

\begin{figure}[p]
\figblock{%
\makebox[\linewidth][c]{\includegraphics[width=180mm]{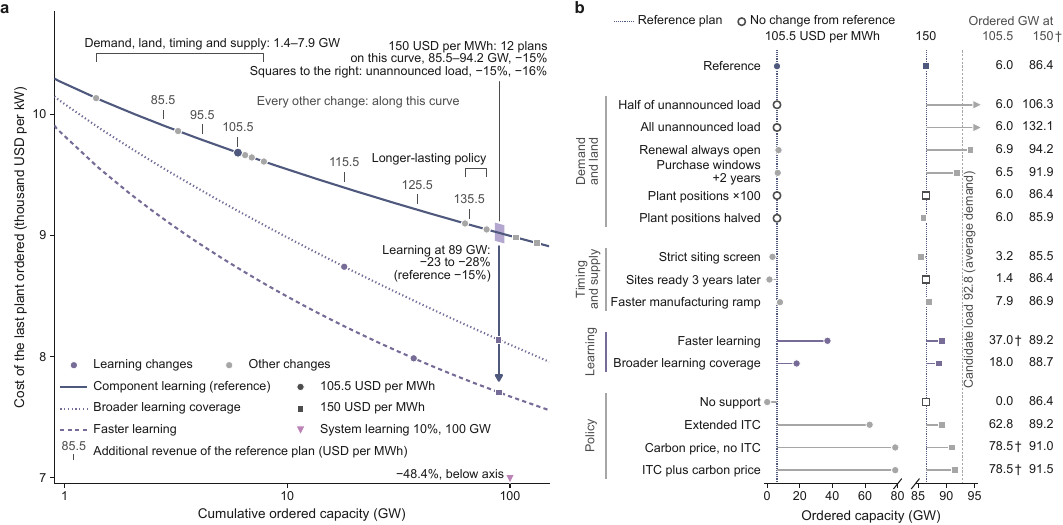}}
\caption{\textbf{Factors that increase orders versus factors that change the learning curve.} \textbf{a}, Cost of the last plant ordered against cumulative ordered capacity for three component learning representations, with markers for plans at 105.5 and 150\,USD per MWh of additional revenue. The reference plan at 105.5\,USD per MWh overlaps the plans with altered plant position availability or added unannounced load. The shaded marker near 89\,GW stands for 12 plans at 150\,USD per MWh on the reference learning curve, and the two squares to its right add half or all of the unannounced data center load excluded from the candidate load. Percentages show cost reductions relative to the first-plant value of 10,627\,USD per kW. \textbf{b}, Ordered capacity across scenarios at 105.5 and 150\,USD per MWh, with the right-hand window enlarged by a factor of 3.5 and scenarios grouped as in Supplementary Table~\ref{si-tab:single}. Triangles at the right edge of the 150\,USD per MWh window mark plans beyond the axis. Longer purchase windows move each window's closing date two years later, and strict siting applies all exclusion layers and removes brownfield sites. Faster manufacturing lets factory output grow by 40\% a year and doubles the national manufacturing limit. The extended ITC stays at 30\% through 2050, and the carbon price scenario matches Fig.~\ref{fig:policy}. Ordered capacity is nameplate capacity, whereas candidate load is average power demand. Plans marked \dag\ reached the solver time limit with optimality gaps of no more than 1.6\%, compared with 0.1\% for the other plans. All plans assume the mid-range first-plant cost and, unless stated otherwise, the reference ITC. ITC, investment tax credit; USD, United States dollars.}
\label{fig:levers}
}
\end{figure}

Longer support and higher demand raise orders without making later plants much cheaper. Under either the extended ITC or the carbon price, the last plant ordered at 105.5\,USD per MWh costs about 15\% less than the first (Fig.~\ref{fig:levers}a). Including all unannounced data center load raises candidate load from 92.8 to 146.8\,GW, but orders at 105.5\,USD per MWh stay at 13 plants. At 150\,USD per MWh, orders rise from 187 to 286 plants (Fig.~\ref{fig:levers}b), and the last plant costs 15.9\% less than the first instead of 15.0\%. Support and demand move plans along the same cost curve, and only changes in learning lower the curve itself (Fig.~\ref{fig:levers}a).

Flexible early support lets us test whether deployment becomes self-sustaining once public support ends. It replaces the reference ITC and covers losses on batches ordered through a specified end year, while additional revenue stays in place afterward. A path passes this test if every batch ordered after support expires has nonnegative lifetime value and orders later reach at least two plants per year for five consecutive years (Methods). We call the smallest additional revenue that meets these conditions the continuity threshold. When support ends in 2035 at mid-range first-plant costs, the threshold is 110.2\,USD per MWh under component learning and 41.0\,USD per MWh under 20\% system learning (Extended Data Fig.~\ref{ed:continuity}). Under component learning, this threshold is about 25\,USD per MWh more than a first order needs with the reference ITC. Neither threshold changes with the added unannounced load (Supplementary Note~\ref{si-note:results}).

We trace orders along four favorable paths that combine system learning with low or high first-plant costs under minimum net public support (Fig.~\ref{fig:policy}c). In the three paths whose support ends in 2035, all supported orders are placed by that year. Orders then resume in 2039 or 2041 for buyers returning at contract renewal. These resumed orders meet the five-year condition and later fall below two plants per year. In the two low-cost paths, the remaining renewal load would not pay for further plants. In the high-cost path, orders stop when little renewal load is left and return with the next renewals. The added unannounced load keeps orders going almost to the end of the period in two of these three paths, because the extra orders make later plants cheaper and more renewal load profitable (Supplementary Table~\ref{si-tab:unannounced}). A five-year run of orders shows that deployment can restart after support ends, but whether it lasts depends on later demand.

\section*{Discussion}

More data center demand gives SMRs a larger market, but under component learning it brings self-sustaining deployment no closer. When we add all unannounced data center load, orders at 150\,USD per MWh rise by about half and the last plant becomes about 1\% cheaper (Fig.~\ref{fig:levers}), yet the continuity thresholds do not move (Supplementary Note~\ref{si-note:results}). Demand reduces costs through experience, and under component learning that experience lowers only the cost of factory and site work, which form less than half of first-plant cost. Under system learning, a single rate covers most of the plant cost, and the same added load keeps orders going in two of the three favorable paths where support ends in 2035. Demand growth and broad cost learning work as complements. Demand supplies the experience, and broad learning turns it into lower costs across most of the plant.

Under component learning, the whole-plant learning rate falls from 3.2\% to 1.6\% over the first 100\,GW. This trajectory is similar to the phased rates used by the US Energy Information Administration\cite{eia2026emm} but well below the 9.5\% in INL's cost meta-analysis and the Annual Technology Baseline\cite{aboujaoude2024,nrelatb2024}. Studies that separate factory and site learning often extend that learning to most plant costs\cite{stewart2022,vanatta2025}, whereas much of the cost in our dataset does not fall with experience (Supplementary Note~\ref{si-note:lit}). This large fixed share is consistent with the historical importance of indirect and site costs in nuclear construction\cite{EashGates2020,Buongiorno2019}. Energy system models that apply a single learning rate to most of an SMR's cost may overstate how quickly the technology becomes competitive. Under the 10\% system learning used in planning studies, the additional revenue that keeps orders going after support ends is about a third lower than under component learning (Extended Data Fig.~\ref{ed:continuity}). Support designed on such projections could end before later plants can attract buyers without it. Modelers should report which parts of the cost each rate covers, represent when buyers sign supply contracts and test whether deployment becomes self-sustaining once support ends.

Developers and manufacturers can lower costs in two complementary ways. Faster learning in factory and site work brings savings sooner and cuts costs more than broader coverage until cumulative capacity reaches several thousand gigawatts, which is far beyond the data center market (Supplementary Note~\ref{si-note:metrics}). Broader coverage instead lowers the long-run cost floor, which decides whether later plants can ever compete without support. If about two-thirds of the costs that now stay fixed also fell with experience, that floor would drop by about 60\% (Fig.~\ref{fig:learning}c). Developers could broaden coverage by reusing engineering work across projects, certifying a design once and making site construction predictable enough to need smaller risk allowances.

For policymakers, how long support lasts can matter more for total orders than how generous it is. Buyers holding about two-thirds of candidate load can procure from SMRs only at contract renewal, and plants to serve them can be ordered largely from 2039 onward. A credit that phases out in 2034 and 2035 reaches the few plants factories can supply before then. Support still in place when these buyers return reaches a much larger market, which argues for timing support to buyers' procurement cycles. Yet orders under an extended credit stop when it expires, so support should also be judged by whether orders continue once it ends. Such support moves deployment along the same cost curve (Fig.~\ref{fig:levers}), whereas policies that reduce project-specific risk and engineering effort could lower the curve itself.

Our conclusions depend most on the share of cost that learns, and this share is also the least certain. No SMR has yet been built in series, so most of our item-level learning rates come from comparable industries such as submarine and aircraft manufacturing. Across the learning representations and first-plant costs we test, the additional revenue needed for orders to continue after support ends in 2035 ranges from about 25 to more than 150\,USD per MWh (Extended Data Fig.~\ref{ed:continuity}). Uncertainty in learning moves the price at which deployment becomes self-sustaining, yet in every case this price lies above what buyers would otherwise pay. Several other choices favor SMRs, such as letting a single planner coordinate all orders and keeping additional revenue in place after support ends. Without them, the price needed for self-sustaining deployment would be higher still. Item-level cost records from the first SMR builds would show which of our learning cases comes closest.

In summary, surging data center demand can supply the buyers for a first round of supported SMR orders, but demand alone is unlikely to make deployment self-sustaining. Repeated orders lower only part of the plant cost, and most of the candidate load arrives before reactors can deliver and reopens only at contract renewal. Overcoming these limits will depend on broader cost learning, procurement matched to reactor lead times and support aligned with contract renewals. None of these conditions is specific to data centers, so they apply to SMRs in other markets as well. Whether the data center boom leaves behind a self-sustaining SMR industry will rest more on SMR costs and lead times than on the size of the boom.

\section*{Methods}
\subsection*{Study design}
We integrated three nationwide datasets on data center electricity demand, potential reactor sites and component-level learning into an annual optimization model of reactor orders across the contiguous United States. The model allows orders from 2030 to 2060 and follows each plant's cash flows over its operating life. Following INL's technical and cost assessment\cite{aboujaoude2024}, we consider a pressurized-water reactor design with six 77-MW modules, so each order is one 462-MW plant. Construction starts in the order year and takes five years, after which the plant operates for 30 years at 93\% availability. We hold this design constant to isolate the effects of market conditions, learning and policy. Costs are expressed in 2024 US dollars and discounted to 2030. Supplementary Notes~\ref{si-note:learning}--\ref{si-note:params} describe the datasets and economic assumptions, and Supplementary Note~\ref{si-note:model} gives the full model formulation.

The model has five linked parts (Fig.~\ref{fig:framework}a). The learning dataset sets the construction cost of each new module from cumulative national orders. The demand inventory turns data center records into candidate demand segments, each with an arrival year, a delivery region and a baseline electricity price. The siting screen supplies the plant positions in each region and the first year in which each position can accept an order. A cash flow module then values every possible plant order and contract over the plant's life, and a mixed-integer linear program chooses the annual orders and contracts that maximize the combined value of all orders. By solving the model repeatedly across levels of additional revenue, we find the revenue needed for a first order (the entry level) and for orders that continue after support ends (the continuity threshold).

\subsection*{Learning dataset and cost model}
We disaggregated the 27 accounts in the INL capital cost structure\cite{aboujaoude2024} into 47 items and classified each as factory work, site work or project-specific expenditure. Where INL's six-module estimate lacked an item-level breakdown, we used the proportions of its twelve-module estimates. We then scaled the factory items so that factory work makes up 26.0\% of first-plant cost, which is the share implied by the manufacturing relationship of Vanatta et al.\cite{vanatta2025} (Supplementary Note~\ref{si-note:learning}). Factory items learn with cumulative module orders and site items with cumulative plant orders. Of the 47 items, 15 are subject to learning, 31 keep their initial costs and one has no cost for the design considered. We assigned learning rates item by item. For ten items, we adopted rates from the closest activities with published evidence, including submarine and boiler manufacturing, repetitive construction and aircraft production\cite{schank2011,gao2019,yeh2007,rubin2015,ugulu2018,pellegrino2012,benkard1999}, and for the remaining five we selected rates within the ranges these analogs suggest. Costs that are set separately for each project or by market prices keep their first-plant values. They include contingencies, field supervision, licensing, site materials and the front end of the fuel supply. Contingencies are project-specific risk allowances, so they stay fixed in the reference case, and a separate sensitivity lets them vary with the costs of other items. Supplementary Note~\ref{si-note:learning} documents each item's treatment, learning rate and supporting evidence, and Supplementary Data~1 provides the full dataset.

We follow the component learning model developed at Oak Ridge National Laboratory\cite{harrison2014}, in which the construction cost per kW of module \(\nu\) is
\begin{equation}
 C_\nu=C_{\mathrm{fixed}}+\sum_{g\in\{\mathrm{factory},\mathrm{site}\}}\kappa_g\sum_{k\in\mathcal K_g}\chi_k E_g(\nu)^{\beta_k},
 \qquad \beta_k=\log_2(1-\lambda_k),\label{eq:component}
\end{equation}
where \(\chi_k\) is the first-plant allocation to item \(k\), \(\lambda_k\) its learning rate and \(C_{\mathrm{fixed}}\) the combined cost of non-learning items. Factory experience accumulates with modules (\(E_{\mathrm{factory}}(\nu)=\nu\)), whereas site experience accumulates with plants (\(E_{\mathrm{site}}(\nu)=\lceil\nu/6\rceil\)) and is shared nationally. The normalization factors \(\kappa_g\), defined in Supplementary Note~\ref{si-note:model}, make each group's mean first-plant cost match its initial allocation. The first-plant cost of 10,627\,USD per kW is the INL early-commercial estimate of 10,000\,USD per kW in 2022 dollars, converted to 2024 dollars\cite{aboujaoude2024,bea2026}. Low- and high-cost scenarios scale all capital costs by 0.75 and 1.5, respectively, and a further very low-cost sensitivity uses 0.6. A newly ordered plant costs the mean of its six modules, \(\bar C_p=\tfrac16\sum_{\nu=6p-5}^{6p}C_\nu\), and we describe the resulting whole-plant cost curve with the forward learning rate and the average learning rate relative to the first plant:
\begin{equation}
 \mathcal L_{\mathrm{forward}}(p)=1-\frac{\bar C_{2p}}{\bar C_p},\qquad
 \mathcal L_{\mathrm{average}}(p)=1-\left(\frac{\bar C_p}{\bar C_1}\right)^{1/\log_2 p}\quad(p>1).\label{eq:effective}
\end{equation}
The forward rate is the cost-weighted average of the reductions in individual items,
\begin{equation}
 \mathcal L_{\mathrm{forward}}(p)=\sum_{k}\frac{\bar C_{k,p}}{\bar C_p}\left(1-\frac{\bar C_{k,2p}}{\bar C_{k,p}}\right),\label{eq:weighted}
\end{equation}
where \(\bar C_{k,p}\) is the contribution of item \(k\) to \(\bar C_p\) and the sum covers all items with positive cost. Non-learning items contribute no reduction, and their weight grows as the learning items become cheaper. The whole-plant rate therefore declines with experience even though each item's rate is constant, and with unlimited experience equation~\eqref{eq:component} converges to the non-learning cost floor \(C_{\mathrm{fixed}}\). The main text uses the forward rate, and Supplementary Note~\ref{si-note:metrics} reports both measures. Results at 100\,GW refer to plant 217, the first plant that brings cumulative orders above 100\,GW.

In the system learning representation, equation~\eqref{eq:component} is replaced by
\begin{equation}
 C_\nu=\bar C_1\left[0.2+0.8\,\frac{\nu^{\beta^{\mathrm{sys}}}}{\tfrac16\sum_{\nu'=1}^{6}(\nu')^{\beta^{\mathrm{sys}}}}\right],\qquad \beta^{\mathrm{sys}}=\log_2(1-\lambda^{\mathrm{sys}}).\label{eq:system}
\end{equation}
A single rate \(\lambda^{\mathrm{sys}}\) of 10\%, 15\% or 20\% per doubling of modules thus applies to 80\% of first-plant cost, and the remaining 20\% forms a fixed floor. The average over the first six modules in the denominator keeps the first plant's mean cost at \(\bar C_1\). A rate of about 10\% follows common planning practice\cite{aboujaoude2024,nrelatb2024}, whereas the 80\% learning share and module-based experience are our choices (Supplementary Note~\ref{si-note:lit}). Supplementary Note~\ref{si-note:metrics} also reports the system learning rate needed to reach target break-even prices.

All learning sensitivity cases keep the same first-plant cost and vary the learning rates, the set of items that learn or the definition of cumulative experience. The faster-learning case doubles factory rates and triples site rates. The broader-coverage case lets the four contingency accounts scale with the learned costs of all other items and gives the indirect service accounts 3\% learning per doubling of plants. Extended Data Figs.~\ref{ed:heatmap} and~\ref{ed:continuity} also use two further cases. The case with high-end component rates assigns each learning item a high-end rate (5--15\% for factory items and 8--13.3\% for site items) and lets site materials learn at 2\% per doubling of plants. The first-plant premium case follows INL\cite{aboujaoude2024} in treating 43.9\% of each otherwise fixed cost as a premium that falls by 9.5\% per doubling of modules. Supplementary Note~\ref{si-note:metrics} defines these and the remaining representations, which include slower learning, two alternative measures of site experience and two-group learning at 16\% and 5\%\cite{vanatta2025}.

\subsection*{Data center demand inventory}
We built the demand inventory from two sources. The first is a national database of operating and announced facilities, which we harmonized from Cleanview, Epoch AI, Compute Atlas, Server Country, Aterio and operator disclosures\cite{cleanview2026,epoch2026,computeatlas2026,servercountry2026,aterio2026}. The second is the IM3 Open Source Data Center Atlas of the Pacific Northwest National Laboratory, which maps existing facilities, buildings and campuses\cite{mongird2026}. We linked records first through explicit cross-source identifiers and then through unique spatial matches within 300\,m that agreed on operator and campus, keeping unmatched facilities and leaving ambiguous matches unresolved. The national record sets project status and capacity, while Atlas records add facilities missing from the national database and fill missing capacities. Their building footprints also let us estimate the capacity of Atlas facilities without reported values (Supplementary Note~\ref{si-note:demand}). The electricity demand of each facility is its reported information technology capacity \(K_f\) multiplied by the occupancy \(o_f\), utilization \(u_f\) and power usage effectiveness \(e_f\) of its operating category (Supplementary Note~\ref{si-note:demand}). We weight future load by its probability of realization \(w_f\), which is 0.90 for projects under construction, 0.50 for planned projects and 0.25 for any project or campus of at least 2,000\,MW. A three-year commissioning ramp converts in-service dates into annual mean demand, so the expected load of announced project \(f\) in year \(y\) is
\begin{equation}
 L_{fy}=w_f\,h\bigl(y-y^{\mathrm{in}}_f\bigr)\,K_f\,o_f\,u_f\,e_f,\label{eq:load}
\end{equation}
where \(y^{\mathrm{in}}_f\) is the in-service year and the ramp \(h\) equals 1/6, 1/2 and 5/6 in the first three years of operation and 1 thereafter. We align national totals with the Lawrence Berkeley National Laboratory baseline and the subsequent growth projected by the US Energy Information Administration\cite{smith2026,eia2026}. If announced projects exceed the demand left on this national trajectory once operating load is accounted for, we defer the uncertain projects with the latest start dates one year at a time, and projects deferred beyond 2050 contribute no load. Unannounced load is the part of this trajectory that operating and announced load do not cover, and we allocate it to states and balancing authorities (Supplementary Note~\ref{si-note:demand}).

We group located records into 1,184 load clusters, each confined to about 100\,km and to one balancing authority, state and electricity price series (Supplementary Note~\ref{si-note:demand}). A reactor contract needs load for its whole term, so we treat only lasting increases in demand as contracting opportunities. For each load cluster \(c\), the persistent load in year \(y\) is the lowest expected load in that year or any later year, and the annual increment \(I_{cy}\) is its rise over the previous year:
\begin{equation}
 \hat L_{cy}=\min_{y'\ge y}\sum_{f\in c}L_{fy'},\qquad I_{cy}=\hat L_{cy}-\hat L_{c,y-1}\quad(y\ge2027).\label{eq:increment}
\end{equation}
We then aggregate these increments by delivery region, buyer class, arrival year and initial grid price before price indexing and clean energy value, which we bin in steps of 10\,USD per MWh. Each aggregate forms a demand segment \(s\) with candidate load \(D_s\) and arrival year \(a_s\). The 34 delivery regions comprise seven organized wholesale markets and 27 balancing authorities outside them (Supplementary Note~\ref{si-note:siting}). Hyperscale operators form the clean energy buyer class. After we exclude segments smaller than 0.5\,MW, existing operating load and unannounced demand, the dataset contains 529 segments totaling 92.8\,GW of candidate load (Supplementary Note~\ref{si-note:demand} and Supplementary Data~2).

\subsection*{National siting screen and site readiness}
We screened a national 90-m equal-area grid with layers for land cover, protected areas, population, residential proximity, terrain slope, flooding, seismic and other hazards, water availability, airspace constraints, and proximity to transmission and demand\cite{omitaomu2022,geo_nlcd2025,geo_padus41,geo_nfhl,geo_nshm2023,geo_faa}. An eligible patch of contiguous land must contain a compact core large enough for a six-module plant, and each 26-ha plant footprint that fits within that core provides one plant position, up to four per site. We assessed existing nuclear and coal facilities separately as brownfield candidates\cite{geo_eia8602024,geo_omitaomu2024}. Across all screens, including the brownfield candidates, we identified 18,035 candidate points. Under the reference screen, 9,597 of these points fall within 8,249 land units that can accommodate at least one plant, and keeping one point per land unit gives 8,249 usable sites with 26,596 potential plant positions (Supplementary Note~\ref{si-note:siting}). The strict screen enforces every exclusion layer, removes states that restrict new nuclear development and drops the brownfield exemptions. It leaves 1,982 new sites and 5,343 positions, all available for orders from 2033.

We assume that site preparation begins in year \(t^{\mathrm{prep}}_k\), which is 2028 for existing nuclear sites, 2029 for retired coal sites, 2030 for retiring coal sites and 2031 for new sites. The earliest order year of site \(k\) then adds a two-year lead time for site development and a delay \(d_k\) of zero, two or six years set by state restrictions on new nuclear development, so that \(t^{\mathrm{open}}_k=t^{\mathrm{prep}}_k+2+d_k\). Retiring coal sites cannot be used before they retire. In total, 35 brownfield sites provide 131 plant positions before 2033. Most new sites become available in 2033, and smaller groups follow in 2035 and 2039. Grid-connected plants serve buyers within the same delivery region, whereas private wire plants can serve eligible loads within 15\,km, and the eligible pairs of sites and loads form 100 private wire pools. Summing the positions of sites open by year \(t\) gives the cumulative limits used in the optimization, \(Z^{\mathrm{reg}}_{rt}\) for delivery region \(r\) and \(Z^{\mathrm{pool}}_{wt}\) for private wire pool \(w\). The interval between ordering and first delivery is the longer of the five-year construction period and the region-specific interconnection lead time, which we estimate from completed generation projects\cite{geo_queuedup2026}.

\subsection*{Prices, contracts and cash flows}
We derived each buyer's baseline electricity price from system operator price records\cite{caiso2024prices,ercot2024prices,isone2024prices,miso2024prices,nyiso2024prices,pjm2024prices,spp2024prices}, and for buyers outside organized markets we use prices at a neighboring market hub. After 2025, grid prices follow the national commercial electricity price index of the Annual Energy Outlook\cite{eia2026} and stay constant after 2050 (Supplementary Note~\ref{si-note:params}). The grid component of the baseline price, \(\pi^{\mathrm{grid}}_{sy}\), comprises regional wholesale electricity prices and delivery and capacity charges\cite{pjm2026capacity,isonecapacity,kavulla2025}, and clean energy buyers add a clean energy value \(\pi^{\mathrm{clean}}_s\) of 15\,USD per MWh. From 2034 (\(y^{\mathrm{alt}}\)), competing clean supply priced \(\pi^{\mathrm{alt}}=25\)\,USD per MWh above the grid price caps the baseline. A carbon price \(\tau\) applies to emission intensities of 0.35 metric tons of CO\(_2\) per MWh for grid supply (\(\varepsilon^{\mathrm{grid}}\)) and 0.05 for competing clean supply (\(\varepsilon^{\mathrm{alt}}\)). The baseline price of segment \(s\) in year \(y\) is then
\begin{equation}
 \pi^0_{sy}=\begin{cases}\pi^{\mathrm{grid}}_{sy}+\pi^{\mathrm{clean}}_s+\tau\varepsilon^{\mathrm{grid}}, & y<y^{\mathrm{alt}},\\[2pt]
 \min\bigl\{\pi^{\mathrm{grid}}_{sy}+\pi^{\mathrm{clean}}_s+\tau\varepsilon^{\mathrm{grid}},\;\pi^{\mathrm{grid}}_{sy}+\pi^{\mathrm{alt}}+\tau\varepsilon^{\mathrm{alt}}\bigr\}, & y\ge y^{\mathrm{alt}}.\end{cases}\label{eq:baseline}
\end{equation}
We define additional revenue (\(\Delta\)) as the income per MWh that a reactor receives during its contract above the buyer's baseline price, whatever its source, so the contract price is \(\pi^{\mathrm{ctr}}_{sy}=\pi^0_{sy}+\Delta\). This parameter measures the revenue that orders require rather than buyers' willingness to pay. Two price variants use industrial retail prices\cite{eia8612024} instead, one only outside organized wholesale markets and the other for all buyers.

For a demand segment arriving in year \(a_s\), the initial purchase window allows deliveries from \(a_s-1\) through \(a_s+1\). We assume that a segment without reactor supply commits to an alternative for 15 years from the close of this window, so its next purchase opportunity begins 16 years after arrival and recurs every 16 years. Sensitivity tests shorten this commitment to 5 or 10 years, lengthen it to 20 years, make it permanent or keep renewal open in every later year (Supplementary Table~\ref{si-tab:params}). Under the reference rule, reactor delivery to segment \(s\) can begin in the years
\begin{equation}
 \mathcal Y_s=\{a_s-1,\,a_s,\,a_s+1\}\cup\bigcup_{q\ge1}\{a_s+16q,\,a_s+16q+1\}.\label{eq:windows}
\end{equation}
A plant ordered in year \(t\) begins delivery in \(y^{\mathrm{del}}=t+\max\{5,\lceil H^{\mathrm{ic}}\rceil\}\), where \(H^{\mathrm{ic}}\) is the interconnection lead time of its region and delivery mode. A contract with segment \(s\) is feasible when \(y^{\mathrm{del}}\in\mathcal Y_s\) and the plant's delivery region or private wire pool can reach the segment. The contract starts once both the plant and the load are available and runs for 20 years in the reference case, and each segment's load can be assigned only once across delivery years and modes.

After a contract expires, the plant earns a post-contract price equal to 80\% of the regional wholesale price including capacity value, adjusted where a carbon price changes the cost of the buyer's alternative supply. Merchant output earns the regional load-weighted post-contract price. Cash flows include delivery, connection and standby costs and are discounted at a real cost of capital of 7\%. Construction cost is paid in five equal shares at the start of successive construction years and the investment tax credit (ITC) is received at completion, so the capital cost factor for orders in year \(t\) is
\begin{equation}
 \alpha_t=(1+\rho_0)^{-(t-2030)}\left[\frac{1-(1+\rho_t)^{-5}}{5\left(1-(1+\rho_t)^{-1}\right)}-\frac{\iota_t}{(1+\rho_t)^{5}}\right],\label{eq:capital}
\end{equation}
where \(\rho_0\) is the 7\% base discount rate, \(\rho_t\) the cost of capital of orders in year \(t\) and \(\iota_t\) their ITC rate. Operating cash flows are received at the end of each year. For a contract option \(j\) that links an order option \(i\) placed in year \(t\) to segment \(s\), the discounted lifetime contribution per average MW of contracted load is
\begin{equation}
 A_j=\sum_{y=y^{\mathrm{del}}_i}^{y^{\mathrm{ret}}_i-1}\frac{8760\,m_{jy}-1000\,C^{\mathrm{sb}}_{jy}}{(1+\rho_0)^{t-2030}(1+\rho_t)^{y-t+1}},\label{eq:contribution}
\end{equation}
where \(y^{\mathrm{ret}}_i\) is the retirement year. The margin \(m_{jy}\) is the contract price during the contract, or the post-contract price afterward, plus any production tax credit (PTC) and minus variable operation and maintenance, fuel and delivery costs. The standby charge \(C^{\mathrm{sb}}_{jy}\) pays for reserve capacity during the contract. The merchant contribution \(B_i\) follows the same sum at the merchant price without delivery or standby charges, and the fixed expenditure \(F_i\) comprises connection costs and fixed operation and maintenance. Supplementary Note~\ref{si-note:model} defines these terms in full, including sales before a buyer's load arrives.

The plant-gate break-even prices in Fig.~\ref{fig:learning}a use the same financing assumptions but exclude delivery, connection and standby costs. The break-even price of plant \(p\) is the constant contract price \(\pi^{\mathrm{BE}}_p\) that solves
\begin{equation}
 \sum_{\ell=1}^{30}\frac{8.76\,\eta\,\left(\pi_\ell-C^{\mathrm{var}}\right)-C^{\mathrm{FOM}}}{(1+\rho_0)^{5+\ell}}=\alpha_{2030}\,\bar C_p,\label{eq:breakeven}
\end{equation}
where \(\ell\) counts operating years and the price \(\pi_\ell\) equals \(\pi^{\mathrm{BE}}_p\) during the 20 contract years and 44\,USD per MWh in the remaining ten. Here \(\eta\) is availability, \(C^{\mathrm{var}}\) the variable operation, maintenance and fuel cost per MWh and \(C^{\mathrm{FOM}}\) the fixed operation and maintenance cost per kW-year, both taken from INL (Supplementary Table~\ref{si-tab:params}), and \(\alpha_{2030}\) includes the ITC rate considered.

The reference ITC provides 30\% for orders through 2033, then 22.5\% in 2034 and 15\% in 2035\cite{irs48e}, whereas the extended ITC stays at 30\% through 2050. The carbon price case uses the 2023 estimate of the US Environmental Protection Agency\cite{epa2023scc} and charges 190\,USD per metric ton of CO\(_2\) in 2020 dollars (226.2\,USD in 2024 dollars) on emissions from each buyer's alternative supply. In a separate policy case, the PTC replaces the ITC and pays 31.0\,USD per MWh in 2026 dollars (29.0\,USD in 2024 dollars)\cite{bea2026,irs2026ptc} for ten years after plant completion. Orders placed in 2030--2033 receive the full PTC, those in 2034 and 2035 receive 75\% and 50\%, respectively, and later orders receive none. Public support in Fig.~\ref{fig:policy}a is the present value in 2030 of tax credit payments (Supplementary Table~\ref{si-tab:fiscal}). The loan guarantee case keeps the reference ITC and lowers \(\rho_t\) by two percentage points for orders through 2035. Supplementary Note~\ref{si-note:params} gives the remaining financing assumptions.

\subsection*{Optimization model and decision perspectives}
The optimization chooses integer plant orders \(n_i\) for order options \(i\), each defined by order year \(t_i\), delivery region \(r_i\) and delivery mode, together with contracted load \(X_j\) for contract options \(j\) and merchant output \(U_i\). Annual manufacturing capacity, available plant positions and segment-specific demand constrain these decisions. Cumulative module orders \(N_t\) and annual factory output satisfy
\begin{equation}
 N_t=N_{t-1}+6\sum_{i:t_i=t}n_i,\qquad 6\sum_{i:t_i=t}n_i\le\bar n_t=\min\left\{\left\lfloor12(1.2)^{t-2030}\right\rfloor,\left\lfloor Q^{\mathrm{cap}}_t/77\right\rfloor\right\}.\label{eq:manufacturing}
\end{equation}
Manufacturing thus starts at 12 modules per year and can grow by 20\% annually, up to a national capacity ceiling \(Q^{\mathrm{cap}}_t\) interpolated linearly between 1.5\,GW per year in 2030, 3\,GW in 2035, 6\,GW in 2040 and 12\,GW in 2050. This allows two plants a year in 2030--2032, three in 2033, four in 2034 and seven in 2037. Sales, demand and plant positions are constrained by
\begin{equation}
\begin{aligned}
 &0.2\,Q^{\mathrm{avg}}n_i\le\sum_{j:i(j)=i}X_j/\varphi_j+U_i\le Q^{\mathrm{avg}}n_i,\quad U_i\le0.25\sum_{j:i(j)=i}X_j/\varphi_j,\\
 &\sum_{j:s(j)=s}X_j\le D_s,\quad \sum_{j:s(j)=s,\,w_{i(j)}=w}X_j\le D_{sw},\\
 &\sum_{i:r_i=r,\,t_i\le t}n_i\le Z^{\mathrm{reg}}_{rt},\quad \sum_{i:w_i=w,\,t_i\le t}n_i\le Z^{\mathrm{pool}}_{wt},
\end{aligned}\label{eq:physical}
\end{equation}
where \(Q^{\mathrm{avg}}=429.7\)\,MW is the average output of one plant, \(\varphi_j\) the fraction of generation delivered under contract \(j\) and \(D_{sw}\) the part of segment \(s\) reachable within private wire pool \(w\). At least 20\% of each plant's available output must therefore be sold under contract or as merchant output, merchant output cannot exceed 20\% of sold output, and private wire plants cannot sell merchant output. Because the demand limits apply across all delivery years and modes, the same load cannot be contracted again at renewal. The value of orders placed in year \(t\) is
\begin{equation}
 V_t=\sum_{j:\,t_{i(j)}=t}A_jX_j+\sum_{i:\,t_i=t}\left(B_iU_i-F_in_i\right)-\alpha_t\left\{\widetilde G(N_t)-\widetilde G(N_{t-1})\right\},\label{eq:npv}
\end{equation}
where \(A_j\) and \(B_i\) are discounted lifetime net operating cash flows per unit of contracted load and merchant generation, respectively; \(F_i\) is the net fixed expenditure per plant; and \(\widetilde G\) is a piecewise-linear approximation of the cumulative construction cost of the first \(N\) modules, \(G(N)=1000\,Q^{\mathrm{mod}}\sum_{\nu=1}^{N}C_\nu\) with \(Q^{\mathrm{mod}}=77\)\,MW, in which binary variables fill the cost intervals in order (Supplementary Note~\ref{si-note:model}). Each annual batch therefore pays the costs of its modules' positions in the national order sequence. Under coordinated deployment, the objective is to maximize \(\sum_{t=2030}^{2060}V_t\), which lets gains from later plants offset early losses. Under sequential entry, earlier decisions are fixed and new plants are ordered in year \(t\) only if they do not reduce that year's batch value. The model adds one plant at a time and reoptimizes that year's sales after each addition. This decision rule ignores the learning benefits that those plants might bring to later orders.

\subsection*{Entry and continuity criteria}
Under coordinated deployment, a first entry is a plan whose total value \(\sum_tV_t\) exceeds 20 million USD, whereas sequential entry requires at least one plant order. We find the additional revenue that triggers first orders (the entry level) by bisection over 0--150\,USD per MWh, to a resolution of 1.17\,USD per MWh. Each interval runs from the last infeasible to the first feasible value, and figures report its upper bound. To test whether deployment becomes self-sustaining, we use a continuity criterion. Deployment is continuous if it reaches at least two plant orders per year over five consecutive years after early support expires and every annual batch ordered after that expiry has nonnegative lifetime value. For the continuity threshold, we replace the reference ITC with unconstrained flexible early support for batches ordered up to a specified end year \(t^{\mathrm{sup}}\) and find the lowest additional revenue at which a qualifying period occurs. This period of \(H^{\mathrm{q}}\) consecutive years must start after \(t^{\mathrm{sup}}\) and end by 2060. With a binary indicator \(\psi_\omega\) selecting its first year \(\omega\) from the admissible set \(\Omega\), the continuity conditions are
\begin{equation}
 \sum_{\omega\in\Omega}\psi_\omega=1,\qquad
 \sum_{i:t_i=t}n_i\ge2\sum_{\omega\in\Omega:\,\omega\le t<\omega+H^{\mathrm{q}}}\psi_\omega\quad\forall t,\qquad
 V_t\ge0\quad\forall t>t^{\mathrm{sup}}.\label{eq:continuity}
\end{equation}
At each level of additional revenue, the minimum-support analysis finds the least net public support consistent with continuity. It first minimizes the total deficit of batches ordered after support expires, which is zero for every reported path, and then maximizes total plan value at that minimum. Net support is the resulting shortfall in total plan value,
\begin{equation}
 M^{\mathrm{net}}=\max\Bigl\{0,-\sum_tV_t\Bigr\}.\label{eq:support}
\end{equation}
This net amount equals early support minus later recovery, which is the positive lifetime value of other batches in the same plan, most of them ordered after support expires (Supplementary Note~\ref{si-note:model}). Additional revenue and general policies stay in effect after early support ends. The reference test uses \(H^{\mathrm{q}}=5\), and matched sensitivity cases extend the continuity period to ten years. The paths in Fig.~\ref{fig:policy}c use additional revenue 5\,USD per MWh above the upper bound of their continuity thresholds. The exception is the high-cost path, which uses 80.0\,USD per MWh, 6.2\,USD per MWh above its bound (Supplementary Note~\ref{si-note:results}).

\subsection*{Reference case and sensitivity tests}
The reference case combines the mid-range first-plant cost, component learning, a 7\% real cost of capital, 20-year contracts, the reference ITC, coordinated deployment, the reference siting screen and the wholesale-based baseline price. Unless otherwise noted, each sensitivity changes one assumption at a time. When renewal is always open, buyers committed to other suppliers can accept reactor deliveries in any year from their first renewal date onward, not only within discrete renewal windows. Extending purchase windows by two years moves the closing date of both initial and renewal windows later without changing their start dates or the renewal cycle. Plant position sensitivities scale the cumulative positions available for orders in each region and private wire pool by 100 or 0.5 and leave site locations and opening years unchanged. Siting sensitivities use the strict screen described above or shift the earliest order year of every site three years earlier or later. The faster manufacturing ramp allows 40\% annual growth in output and doubles the national ceiling to 3, 6, 12 and 24\,GW per year in 2030, 2035, 2040 and 2050, respectively. Demand sensitivities add half or all of the unannounced load excluded from the reference case, and we apply them to the entry level, the plans at 105.5 and 150\,USD per MWh, the continuity thresholds and the minimum-support paths. Financing sensitivities set contract length to 10 or 30 years and the real cost of capital to 5\% or 9\%. Other cases use retail prices for all buyers or only outside organized markets, delay the arrival of competing clean supply from 2034 to 2040 or 2045, or adopt sequential entry. Supplementary Table~\ref{si-tab:params} lists the remaining sensitivities and their labels in Extended Data Fig.~\ref{ed:single}.

\subsection*{Numerical solution and software}
We implemented the models in Python with gurobipy and solved them with Gurobi 13.0.3\cite{gurobi2026}, running each optimization on a single thread and solving independent cases in parallel processes. The target relative optimality gap was 0.1\% for coordinated deployment and minimum-support analyses and 0.0001\% for sequential entry, with time limits of 120--4,800\,s. The figures mark deployment solutions that reached the time limit, and their final gaps did not exceed 1.6\%. The high-cost minimum-support case stopped at a 3.4\% gap, so we report both its feasible support value and the solver bound. Six of the eight minimum-support solves with added unannounced load stopped at gaps of 2.5--34\%, and we report the best plan found for each (Supplementary Note~\ref{si-note:results}). The piecewise-linear approximation of whole-plant cost has relative errors below 0.01\% for cumulative costs and 0.5\% for individual plant cost increments. Supplementary Note~\ref{si-note:numerics} reports solution status by group of cases.

\section*{Data availability}
Source Data for Figs.~\ref{fig:framework}--\ref{fig:levers} and Extended Data Figs.~\ref{ed:demand}--\ref{ed:continuity} accompany this paper. Supplementary Data~1 provides the component learning dataset, Supplementary Data~2 the candidate demand segments with their baseline electricity prices, and Supplementary Data~3 the model parameters. The model inputs behind all reported results, the component cost and learning rate workbooks and the outputs of every optimization run are available at \url{https://github.com/Henryutd2021/smr-datacenter-deployment} and will be archived in Zenodo with a persistent identifier upon publication. Publicly available input datasets are cited in the Methods and Supplementary Notes~\ref{si-note:demand}--\ref{si-note:params}, and the repository records their sources, versions and checksums. Facility-level records from commercial data center inventories are subject to licensing restrictions and cannot be redistributed, but they may be obtained under the applicable licenses from the providers listed in Supplementary Note~\ref{si-note:demand}. Supplementary Data~2 and the repository include the demand inputs derived from these records in aggregated form.

\section*{Code availability}
The code used in this study is available at \url{https://github.com/Henryutd2021/smr-datacenter-deployment} under the MIT license. It builds the demand, siting and price inputs, solves the optimization model, defines and runs every reported case, post-processes the results and draws the figures from the Source Data. The optimization requires a Gurobi license, which is free for academic use. A versioned release of the repository will be archived in Zenodo with a persistent identifier upon publication.

\bibliography{references}


\section*{Funding}
This research was supported by Secure Energy Initiative and faculty start-up funds from Kansas State University.

\section*{Author contributions}
H.L. conceived the study, developed the methodology and the deployment model, compiled and curated the data, wrote the software, carried out the analysis and validation, prepared the figures and wrote the original draft. J.Z. contributed to the methodology through discussions and to writing, reviewing and editing the manuscript. Q.Z. validated the data and reviewed the manuscript. H.W. and F.L. reviewed and edited the manuscript. B.S. contributed to the methodology through discussions, acquired funding, supervised the work and contributed to writing, reviewing and editing the manuscript. All authors approved the final manuscript.

\section*{Competing interests}
The authors declare no competing interests.

\section*{Additional information}
Supplementary information is available for this paper. Correspondence and requests for materials should be addressed to \correspondingname.

\clearpage
\begin{edfigure}
\figblock{%
\makebox[\linewidth][c]{\includegraphics[width=180mm]{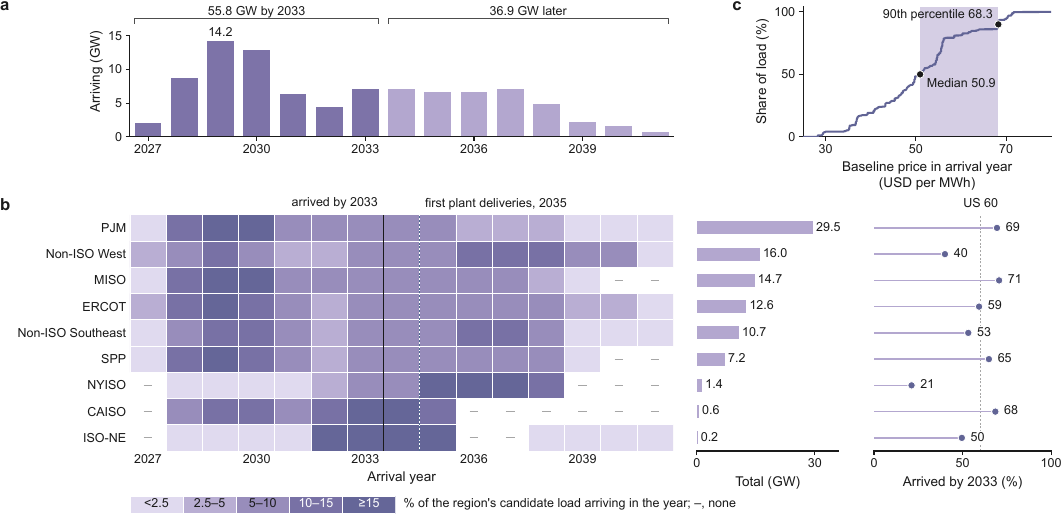}}
\caption{\textbf{Candidate data center load.} \textbf{a}, Candidate load in the contiguous United States (92.8\,GW) by arrival year, with darker bars for load arriving by 2033. \textbf{b}, Annual distribution of candidate load within each region (purple shading), aligned by year with \textbf{a}. A solid line separates arrivals by 2033 from later ones, and a white dashed line marks 2035, when the first plants begin delivering electricity. Bars give each region's total candidate load, and dots compare the share arriving by 2033 with the national share of 60\% (gray dashed line). \textbf{c}, Load-weighted cumulative distribution of segment-level baseline electricity prices in the year of arrival (2030 for earlier arrivals). Baseline prices include wholesale electricity, delivery and capacity charges and any clean energy value, and the light-purple band spans the median to the 90th percentile. ISO, independent system operator or regional transmission organization; Non-ISO, regions outside organized wholesale markets; PJM, PJM Interconnection; MISO, Midcontinent Independent System Operator; ERCOT, Electric Reliability Council of Texas; SPP, Southwest Power Pool; NYISO, New York Independent System Operator; CAISO, California Independent System Operator; ISO-NE, ISO New England; USD, United States dollars.}
\label{ed:demand}
}
\end{edfigure}
\clearpage
\begin{edfigure}
\figblock{%
\makebox[\linewidth][c]{\includegraphics[width=180mm]{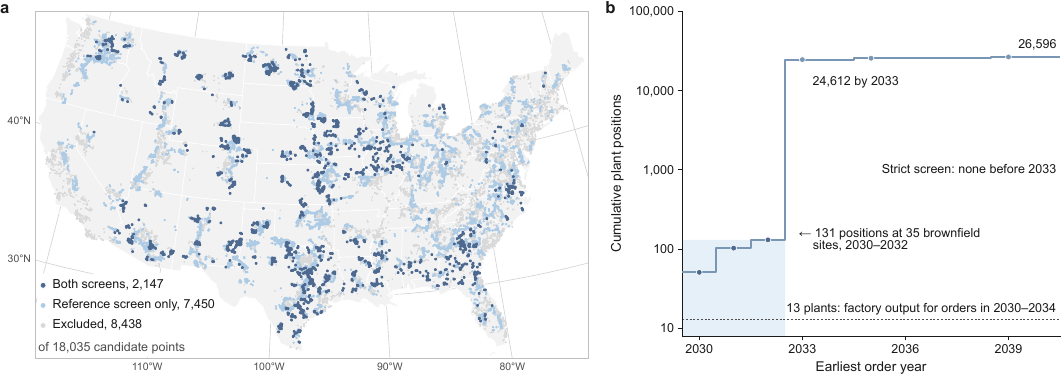}}
\caption{\textbf{National siting screen.} \textbf{a}, Candidate points retained under the reference and strict screens across the contiguous United States (Albers equal-area projection; 10\textdegree\ graticule). The strict screen is nested within the reference screen, and a point is retained if its land unit can accommodate at least one plant. \textbf{b}, Cumulative plant positions available for orders under the reference screen (logarithmic scale), grouped by earliest order year. Blue shading marks brownfield positions that open in 2030--2032, and the dashed line shows how many plants factories can supply for orders in 2030--2034. Supplementary Note~\ref{si-note:siting} details the datasets, exclusion thresholds and sources, with the counts at each step.}
\label{ed:siting}
}
\end{edfigure}
\clearpage
\begin{edfigure}
\figblock{%
\makebox[\linewidth][c]{\includegraphics[width=180mm]{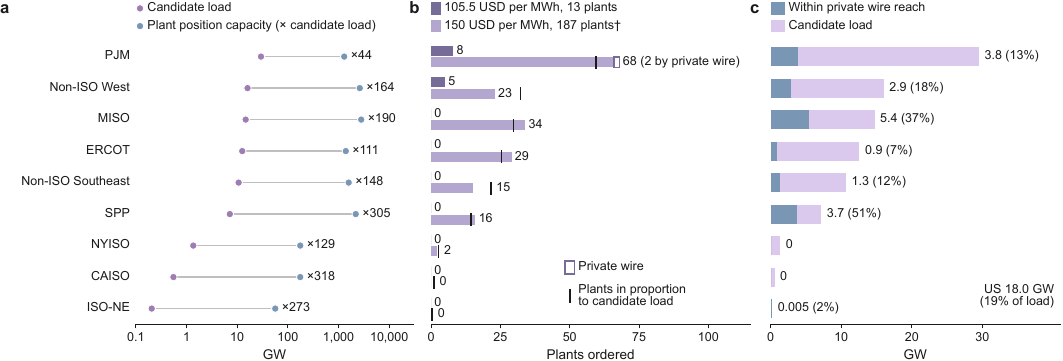}}
\caption{\textbf{Regional demand, plant positions and orders.} \textbf{a}, Candidate load and the capacity available at potential plant positions in each region (logarithmic scale), with labels giving plant position capacity relative to candidate load. \textbf{b}, Regional plant orders at 105.5 and 150\,USD per MWh of additional revenue, with mid-range first-plant cost, component learning and the reference investment tax credit. Outlined segments mark private wire plants, and black ticks show the allocation if the 187 plants ordered at 150\,USD per MWh were distributed in proportion to regional candidate load. The solution marked \dag\ reached the solver time limit with a 0.2\% optimality gap. \textbf{c}, Candidate load that private wire can reach, relative to the regional total. Labels give this load in GW and, in parentheses, its share of the regional total. CAISO, California Independent System Operator; ERCOT, Electric Reliability Council of Texas; ISO, independent system operator or regional transmission organization; ISO-NE, ISO New England; MISO, Midcontinent Independent System Operator; Non-ISO, regions outside organized wholesale markets; NYISO, New York Independent System Operator; PJM, PJM Interconnection; SPP, Southwest Power Pool; USD, United States dollars.}
\label{ed:regions}
}
\end{edfigure}
\clearpage
\begin{edfigure}
\figblock{%
\makebox[\linewidth][c]{\includegraphics[width=180mm]{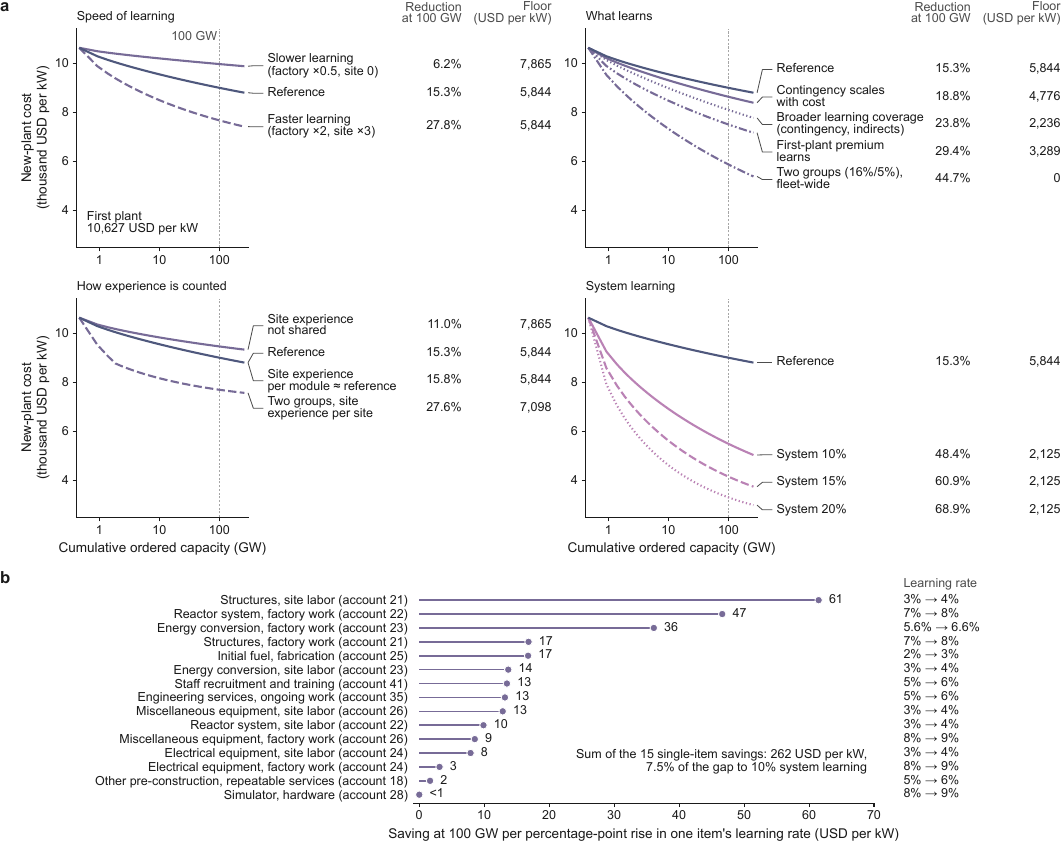}}
\caption{\textbf{Learning representations and cost items.} \textbf{a}, New-plant cost against cumulative ordered capacity for nine alternative component-based representations (purple) and for system learning at 10\%, 15\% and 20\% per doubling of modules applied to 80\% of first-plant cost (pink). Every curve starts at the same mid-range first-plant cost, and each panel repeats the reference component curve (dark purple). Dashed lines mark faster learning, which doubles factory rates and triples site rates, and dotted lines mark broader learning coverage. The two-group cases apply 16\% learning to factory costs and 5\% to all other costs. In the fleet-wide two-group case all costs are assumed to learn, so its zero floor is a mathematical limit. Counting site experience by module differs from the reference by no more than 56\,USD per kW across the range, so it is listed but not plotted. Columns report the reduction relative to the first plant at 100\,GW and the long-run cost floor with unlimited experience (USD per kW), and vertical gray dotted lines mark 100\,GW. \textbf{b}, Reduction in new-plant cost at 100\,GW when the learning rate of a single cost item rises by one percentage point and all other rates stay unchanged. The 15 learning items are labeled by account, with their rates before and after the increase. USD, United States dollars.}
\label{ed:learning}
}
\end{edfigure}
\clearpage
\begin{edfigure}
\figblock{%
\makebox[\linewidth][c]{\includegraphics[width=180mm]{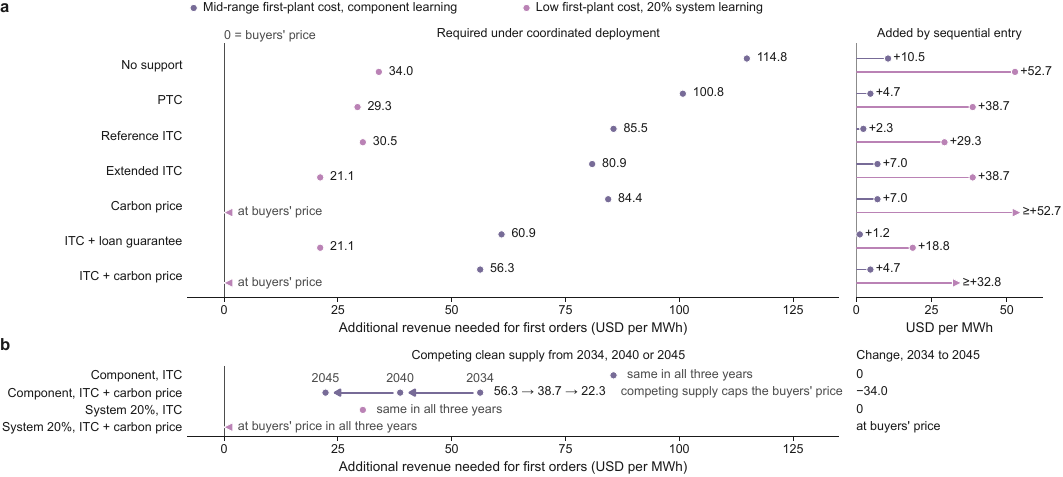}}
\caption{\textbf{Coordination and competing clean supply.} \textbf{a}, Additional revenue required for first orders under coordinated deployment (left) and how much more sequential entry requires (right), for mid-range first-plant cost with component learning (purple) and low first-plant cost with 20\% system learning (pink). Coordination optimizes orders across years and lets profits from later, cheaper plants offset losses on early ones. Sequential entry instead takes earlier commitments as given, evaluates each year on its own and accepts a plant only if it does not reduce that year's value. Left-pointing triangles mark entry at the buyer's baseline price, which is the lower bound of the search, and right-pointing triangles (\(\geq\)) give lower bounds on the extra requirement under sequential entry. \textbf{b}, Entry levels under coordinated deployment when competing clean supply becomes available in 2034 (the reference, also shown in \textbf{a} and Fig.~\ref{fig:policy}b), 2040 or 2045. Both cost and learning cases from \textbf{a} are evaluated with the reference investment tax credit (ITC) alone and with a carbon price. Competing supply is priced 25\,USD per MWh above grid electricity and caps buyers' baseline prices once it is available. Values are the upper bounds of the bisection intervals. PTC, production tax credit; USD, United States dollars.}
\label{ed:perspectives}
}
\end{edfigure}
\clearpage
\begin{edfigure}
\figblock{%
\makebox[\linewidth][c]{\includegraphics[width=180mm]{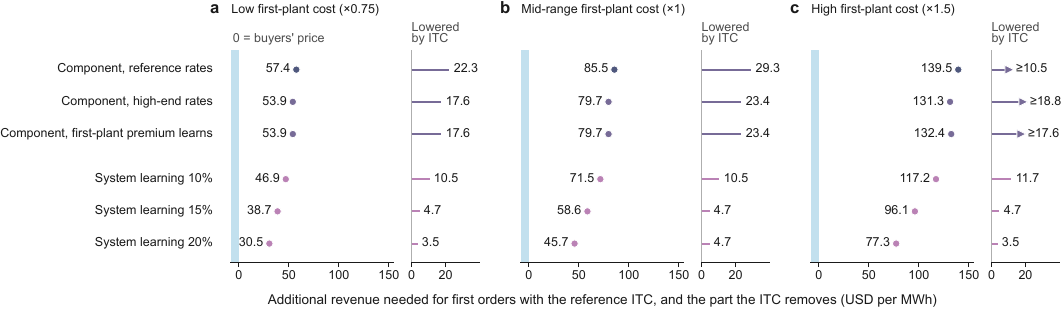}}
\caption{\textbf{Revenue required for first orders across first-plant costs and learning representations.} Upper bounds of the additional-revenue intervals at which first orders become feasible under coordinated deployment, for low (\textbf{a}), mid-range (\textbf{b}) and high (\textbf{c}) first-plant costs, which scale all capital costs by 0.75, 1 and 1.5, respectively. Dots mark entry levels with the reference investment tax credit (ITC) on a shared axis of 0--150\,USD per MWh, and the pale strip at zero additional revenue marks the buyers' baseline price, which is the search floor. Purple symbols show component learning (dark purple for the reference rates) and pink symbols system learning. High-end component rates give each learning item a high-end rate and also let site materials learn (Methods). Stems show how much the ITC lowers the required revenue, measured as the entry level without the ITC minus the entry level with it. When the entry level without the ITC exceeds the search ceiling of 150\,USD per MWh, this reduction is a lower bound (triangles, \(\geq\)). USD, United States dollars.}
\label{ed:heatmap}
}
\end{edfigure}
\clearpage
\begin{edfigure}
\figblock{%
\makebox[\linewidth][c]{\includegraphics[width=180mm]{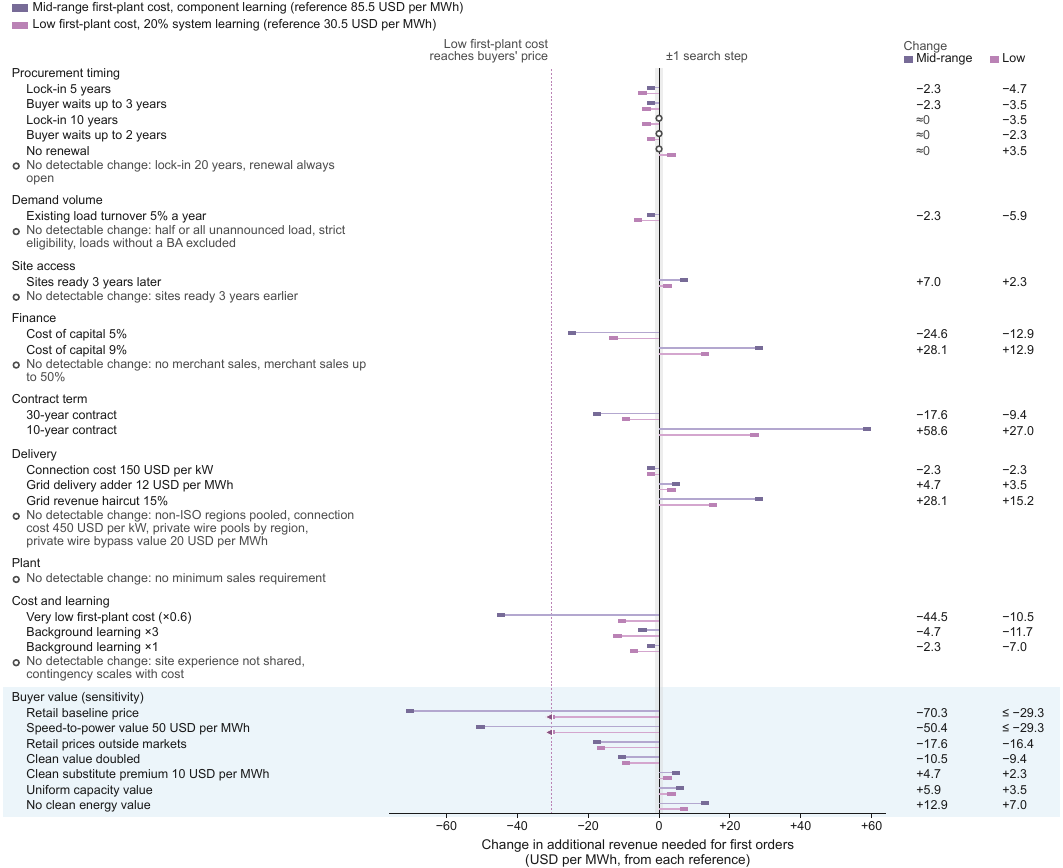}}
\caption{\textbf{Effects of individual assumptions on the revenue required for first orders.} Changes in the entry level relative to each background's reference case. One background combines mid-range first-plant cost with component learning (upper, purple; reference 85.5\,USD per MWh) and the other low first-plant cost with 20\% system learning (lower, pink; reference 30.5\,USD per MWh), both with the reference investment tax credit and coordinated deployment. Each bar spans the range of changes consistent with the two bisection intervals and is joined to zero by a thin line. The numbers give differences between the intervals' upper bounds, as in Fig.~\ref{fig:learning}d. Effects within one bisection step on either side of the reference interval count as undetectable (gray band; open gray circles at zero and \(\approx\)0), and changes undetectable in both backgrounds are grouped under one symbol. Where the low-cost entry level reaches the search floor of zero additional revenue (the buyer's baseline price, dashed pink line), the reported effect is the upper bound of the change interval (triangles, \(\leq\)). Background learning \(\times\)1 and \(\times\)3 add one or three modules of the same design built for other markets for each module ordered to serve data centers. These extra modules add experience but are not counted as model orders. Unshared site experience and contingency that scales with cost affect only component learning, so these cases were evaluated only in the mid-range background. Supplementary Table~\ref{si-tab:params} in Supplementary Note~\ref{si-note:params} defines the remaining labels. BA, balancing authority; ISO, independent system operator or regional transmission organization; non-ISO, regions outside organized wholesale markets; USD, United States dollars.}
\label{ed:single}
}
\end{edfigure}
\clearpage
\begin{edfigure}
\figblock{%
\makebox[\linewidth][c]{\includegraphics[width=180mm]{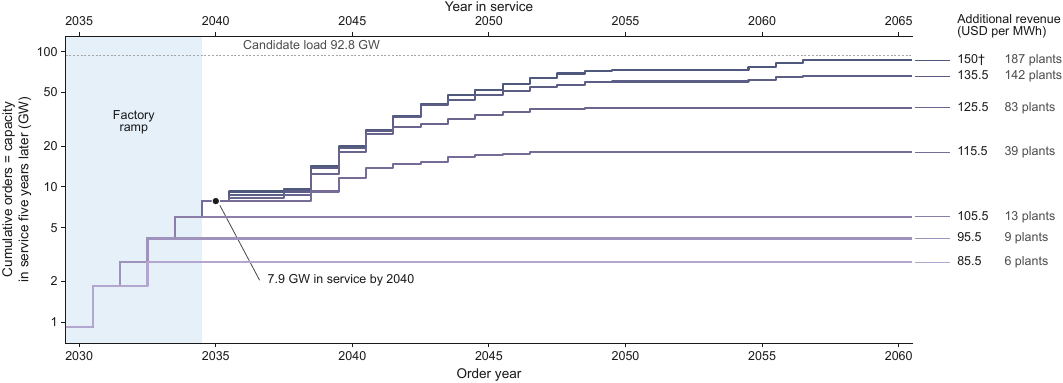}}
\caption{\textbf{Optimized deployment paths across revenue levels.} Cumulative plant orders on a logarithmic scale against order year (lower axis) for plans optimized at additional revenue from the entry level of 85.5\,USD per MWh (lightest purple) to 150\,USD per MWh (darkest purple). Construction takes five years, so the same paths also show cumulative completed capacity by year on the upper axis. Blue shading marks the 2030--2034 factory ramp, when no more than 13 plants can be supplied, and the dot marks capacity in operation in 2040 under the plans from 115.5\,USD per MWh. Right-hand labels give additional revenue and final plant orders. The dashed line marks the 92.8\,GW of candidate load. This is average demand, whereas plant orders are shown as nameplate capacity, so the two are not directly comparable. All scenarios assume mid-range first-plant cost, component learning and the reference investment tax credit, and the solution marked \dag\ reached the time limit with a 0.2\% optimality gap. USD, United States dollars.}
\label{ed:paths}
}
\end{edfigure}
\clearpage
\begin{edfigure}
\figblock{%
\makebox[\linewidth][c]{\includegraphics[width=180mm]{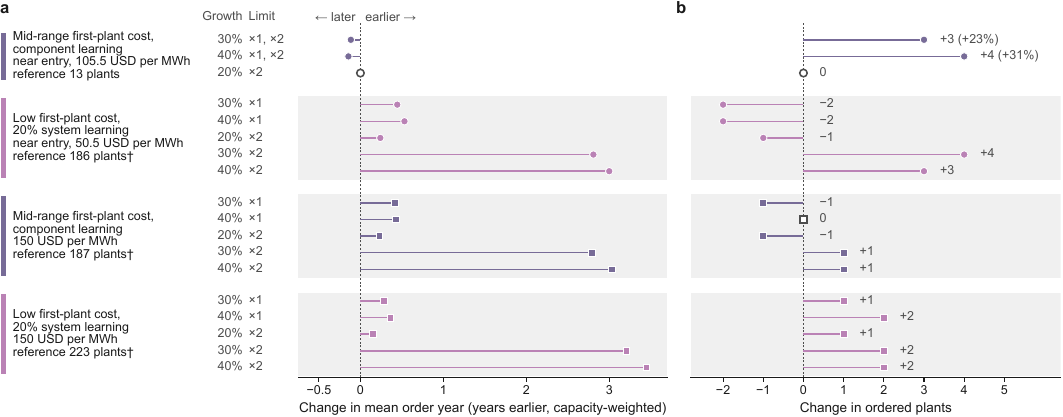}}
\caption{\textbf{Effects of faster manufacturing ramps.} Manufacturing variants applied to four reference deployment plans in two backgrounds, mid-range first-plant cost with component learning (purple) and low first-plant cost with 20\% system learning (pink). Circles show plans 20\,USD per MWh above each background's entry level, and squares show plans at 150\,USD per MWh of additional revenue. Each row sets annual factory growth (20\%, 30\% or 40\%) and the national manufacturing ceiling (\(\times\)1, reference; \(\times\)2, doubled; \(\times\)1, \(\times\)2, identical results under either ceiling). The zero lines are the reference ramps (20\% annual growth under the original ceiling), and open gray markers indicate no change. \textbf{a}, How many years earlier the capacity-weighted mean order year falls, with negative values for slightly later orders. \textbf{b}, Change in total plant orders in whole plants, with percentages added for the 13-plant plan, where one plant is 7.7\% of orders. Shaded groups (\dag) are time-limited solver solutions, so differences of one or two plants in these groups compare the best feasible plans found rather than proven optima. USD, United States dollars.}
\label{ed:manufacturing}
}
\end{edfigure}
\clearpage
\begin{edfigure}
\figblock{%
\makebox[\linewidth][c]{\includegraphics[width=180mm]{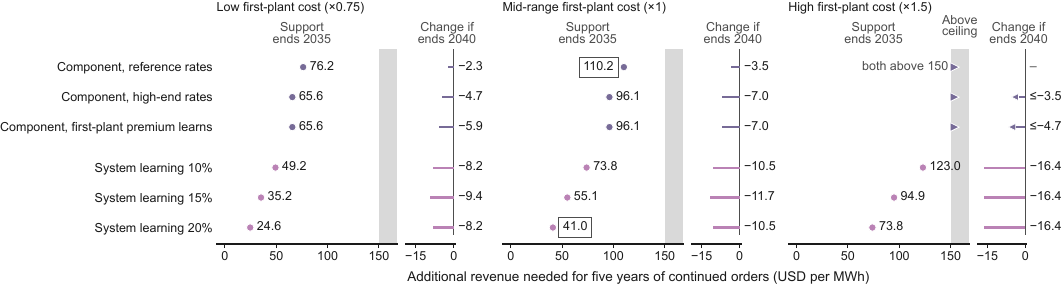}}
\caption{\textbf{Revenue required to sustain orders after support expires.} Upper bounds of the continuity threshold intervals when flexible early support ends in 2035 (dots, labeled values), with continuity defined as at least two plant orders a year over five consecutive years after support ends. Stems from zero show the change when support ends in 2040 instead. Column pairs separate first-plant costs and rows separate learning representations, with component learning in purple and system learning in pink. Low and high first-plant costs scale all capital costs by 0.75 and 1.5, respectively. High-end component rates use the upper bound of each item's assumed range and also let site materials learn (Methods). Every batch ordered after support expires must have nonnegative lifetime value, and the qualifying five-year period can start in any later year. Right-pointing triangles in the light-gray region beyond 150\,USD per MWh mark thresholds above the search ceiling. If only the 2035 threshold exceeds the ceiling, the change is bounded above by the 2040 threshold minus 150 (left-pointing triangles, \(\leq\)), and a dash means that both exceed it. These thresholds assume flexible early support until it expires, so they are not directly comparable with entry levels calculated under the reference ITC. ITC, investment tax credit; USD, United States dollars.}
\label{ed:continuity}
}
\end{edfigure}

\end{bibunit}
\clearpage
\renewcommand{\floatpagefraction}{0.8}
\setcounter{table}{0}\setcounter{equation}{0}\setcounter{figure}{0}
\renewcommand{\thepage}{S\arabic{page}}\setcounter{page}{1}
\siformat
\makeatletter
\let\combined@natlinkstart\hyper@natlinkstart
\def\hyper@natlinkstart#1{\combined@natlinkstart{si.#1}}
\def\hyper@natlinkbreak#1#2{\hyper@linkend#1\hyper@linkstart{cite}{cite.si.#2}}
\def\hyper@natanchorstart#1{\Hy@raisedlink{\hyper@anchorstart{cite.si.#1}}}
\makeatother
\begin{bibunit}
\makesititle
\noindent This Supplementary Information documents the component learning dataset and the alternative learning representations, the data center demand inventory, the national siting screen, the economic and policy inputs, and the optimization formulation. It also presents supplementary results, reports the numerical accuracy of all cases and compares our learning assumptions with those of previous studies. Figures without a qualifier refer to the main text, and Extended Data figures are identified explicitly. Supplementary Data~1--3 contain the item-level learning data, the demand segments and the model parameters, respectively.
\clearpage

\tableofcontents
\listoftables
\clearpage

\suppnote{Learning dataset}{note:learning}

\subsection*{Cost structure and first-plant cost}
Our reference small modular reactor (SMR) is a pressurized-water design with six 77-megawatt (MW) modules. We organize its capital cost by the 27 accounts of the Idaho National Laboratory (INL) assessment\cite{aboujaoude2024}. The account weights come from INL's mature-plant estimate for a six-module design. That estimate reports indirect services only in aggregate, so we split the total across accounts 31, 32, 35 and 36 using the proportions in INL's mature-plant workbook for the twelve-module NuScale design. We chose that design because it is the only SMR estimate in the workbook with an itemized breakdown. For direct cost accounts 21--24 and 26, we used INL's twelve-module first-plant estimate to separate factory work, site labor and site materials. Where an account combined repeatable activities with purchased materials, project-specific services or allowances, we divided it further into separate items. We then applied the manufacturing relationship developed by Vanatta et al.\cite{vanatta2025}, which implies that factory work makes up 26.0\% of first-plant cost for a 77-MW module. To reach this share without changing any account total, we multiplied the factory components of the direct cost accounts by a common factor. This factor raises the factory share from the 24.8\% implied by the original INL breakdown. The INL estimate thus sets the distribution of factory work across accounts, while the Vanatta relationship sets its overall share. We set first-plant cost at 10,627 US dollars (USD) per kilowatt (kW) in 2024 dollars, as discussed in Supplementary Note~\ref{note:lit}. This value is INL's estimate of 10,000\,USD per kW in 2022 dollars, converted with the gross domestic product price deflator of the US Bureau of Economic Analysis\cite{bea2026}.

\subsection*{Classification and experience measures}
We sorted the 47 cost items into three groups by the activities that determine their costs. Factory items come from repeated module manufacturing and learn with cumulative modules ordered across the United States. Site items cover the installation, site preparation and training that recur at successive plants. We assume that site experience transfers between locations, so these items learn with cumulative national plant orders. All remaining items keep their first-plant costs. They include purchased site materials; the market-priced front end of the first fuel load (uranium, conversion and enrichment); land, licensing, permits, studies and reports; project-specific engineering and management; field supervision and indirect services; contingencies; insurance and taxes; and the initial decommissioning trust contribution. In all, 15 of the 47 items learn, 31 remain fixed and one (advanced fuel manufacturing) has no cost under the reference design.

\subsection*{Learning rates and evidence grades}
We assigned each item an evidence grade that records how its learning treatment was determined. Direct observation (grade B) would require a cost series from repeated SMR manufacturing for the same activity and cost boundary, but none is available because SMRs have not yet been produced in series. Analog transfer (grade A) instead assigns the learning rate observed for the closest comparable activity. For factory production of structures, reactor systems and miscellaneous equipment, we took rates of 7--8\% per doubling from submarine manufacturing and utility boiler capital costs\cite{schank2011,gao2019,yeh2007}. The 5.6\% rate for energy conversion equipment comes from boilers and power generation technologies, including gas turbines\cite{yeh2007,rubin2015}. For site labor we used 3\% from productivity gains in repetitive construction\cite{ugulu2018,pellegrino2012}, and for recruitment and training 5\% from aircraft production labor\cite{benkard1999}. For electrical equipment manufacturing (8\%), simulator hardware (8\%), fuel fabrication (2\%), ongoing engineering (5\%) and repeatable pre-construction services (5\%), we selected values within the ranges of the same manufacturing and construction analogs (grade A$^{*}$). Cost formation classification (grade C) assigns no learning to expenditures that are set independently for each project or determined by market prices. All 15 learning items therefore rest on analog transfer, and the remaining 32 items receive grade C.

Supplementary Table~\ref{tab:learning} summarizes these choices by cost account, together with the item-specific rates of the sensitivity with high-end component rates in Supplementary Note~\ref{note:metrics}. That sensitivity gives each item a high-end rate and also lets site materials learn at 2\% per doubling of plants. Supplementary Data~1 provides each item's allocation, calibrated first-plant contribution, learning rate, experience measure, evidence grade, rationale and sources. The normalization in equation~\eqref{eq:kappa} preserves each group's allocated mean cost across the first plant's six modules. Where items within a group have different learning rates, their calibrated contributions under this normalization differ slightly from their initial allocations. These calibrated contributions, rather than the unadjusted allocations, determine the aggregate whole-plant learning rate.

\subsection*{Composition of first-plant cost}
The learning factory items contribute 2,762\,USD per kW, or 26.0\% of first-plant cost, and the learning site items contribute 2,021\,USD per kW, or 19.0\%. The remaining 55.0\% is not subject to learning. It consists of contingencies (accounts 19, 29, 49 and 59; 1,939\,USD per kW, or 18.2\%), indirect services (accounts 31, 32 and 36 plus the project-specific portion of account 35; 2,077\,USD per kW, or 19.5\%) and other recurring costs (1,828\,USD per kW, or 17.2\%). The other recurring costs comprise site materials (7.7\%); the front end of the first fuel load (3.7\%); permits, licensing, studies and reports (4.1\%); and other items (1.6\%). The other items cover land; site-specific work and one-time administration in account 18; project-specific simulator costs; staff housing; insurance; taxes; and decommissioning. The decommissioning items represent the initial trust contribution rather than physical dismantling work, and none of them is assumed to learn. Shares may not sum exactly because of rounding.

\begingroup\footnotesize\setlength{\tabcolsep}{3pt}
\begin{longtable}{@{}>{\raggedright\arraybackslash}p{0.23\textwidth}r>{\raggedright\arraybackslash}p{0.37\textwidth}>{\raggedright\arraybackslash}p{0.09\textwidth}>{\raggedright\arraybackslash}p{0.15\textwidth}@{}}
\caption[Learning treatment of the 27 INL cost accounts]{\textbf{Learning treatment of the 27 INL cost accounts.} Share is each account's calibrated contribution to first-plant cost (10,627\,USD per kW), and totals may differ because of rounding. For each constituent item, the treatment column gives its share of first-plant cost (\%) and its learning rate (\% per doubling). Experience is counted in cumulative national module orders (m) or plant orders (p), and ``none'' marks costs held at first-plant levels. High-end rates are the item-specific rates of the sensitivity with high-end component rates (\% per doubling, in the same order as the treatment column), which also lets site materials learn with cumulative plant orders; -- marks an item with no cost. Evidence grades are A (analog transfer from cited studies), A$^{*}$ (author-assigned rate within the range of manufacturing or construction analogs) and C (cost formation classification). No item has grade B, which would require direct observation of serial SMR production. Supplementary Data~1 gives values at full precision. INL, Idaho National Laboratory; USD, United States dollars.}\label{tab:learning}\\
\toprule
Account & Share (\%) & Treatment: share at rate & High-end rates & Evidence\\
\midrule\endfirsthead
\multicolumn{5}{@{}l}{Supplementary Table~\thetable\ (continued)}\\
\toprule
Account & Share (\%) & Treatment: share at rate & High-end rates & Evidence\\
\midrule\endhead
\bottomrule\endfoot
\multicolumn{5}{@{}l}{\emph{Pre-construction costs}}\\
11 Land and land rights & 0.0 & None & 0 & C\\
12 Site permits & 0.2 & None & 0 & C\\
13 Plant licensing & 2.9 & None & 0 & C\\
14 Plant permits & 0.3 & None & 0 & C\\
15 Plant studies & 0.5 & None & 0 & C\\
16 Plant reports & 0.2 & None & 0 & C\\
18 Other pre-construction costs & 1.0 & Repeatable services 0.3 at 5.0 (p); site-specific scope 0.4 and one-time administration 0.2, none & 13.3; 0; 0 & A$^{*}$; C\\
19 Contingency on pre-construction costs & 0.7 & None & 0 & C\\
\addlinespace
\multicolumn{5}{@{}l}{\emph{Direct costs}}\\
21 Structures and improvements & 19.4 & Factory work 3.4 at 7.0 (m); site labor 9.5 at 3.0 (p); site materials 6.6, none & 14.0; 8.0; 2.0 & A\cite{schank2011,gao2019,yeh2007}; A\cite{ugulu2018,pellegrino2012}; C\\
22 Reactor system & 11.0 & Factory work 9.4 at 7.0 (m); site labor 1.5 at 3.0 (p); site materials 0.1, none & 14.0; 8.0; 2.0 & A\cite{schank2011,gao2019,yeh2007}; A\cite{ugulu2018,pellegrino2012}; C\\
23 Energy conversion system & 8.6 & Factory work 6.3 at 5.6 (m); site labor 2.1 at 3.0 (p); site materials 0.2, none & 12.0; 8.0; 2.0 & A\cite{yeh2007,rubin2015}; A\cite{ugulu2018,pellegrino2012}; C\\
24 Electrical equipment & 2.4 & Factory work 0.7 at 8.0 (m); site labor 1.2 at 3.0 (p); site materials 0.5, none & 15.0; 8.0; 2.0 & A$^{*}$; A\cite{ugulu2018,pellegrino2012}; C\\
25 Initial fuel inventory & 5.8 & Fabrication 2.1 at 2.0 (m); market-priced front end 3.7, none; advanced fuel manufacturing, no cost & 5.0; 0; -- & A$^{*}$; C\\
26 Miscellaneous equipment & 4.3 & Factory work 1.9 at 8.0 (m); site labor 2.0 at 3.0 (p); site materials 0.4, none & 15.0; 8.0; 2.0 & A\cite{gao2019,yeh2007}; A\cite{ugulu2018,pellegrino2012}; C\\
28 Simulator & 0.0 & Hardware 0.0 at 8.0 (m); project-specific allocation 0.0, none & 15.0; 0 & A$^{*}$; C\\
29 Contingency on direct costs & 12.8 & None & 0 & C\\
\addlinespace
\multicolumn{5}{@{}l}{\emph{Indirect services}}\\
31 Factory and field indirect costs & 7.3 & None & 0 & C\\
32 Factory and construction supervision & 8.1 & None & 0 & C\\
35 Engineering services & 4.3 & Ongoing engineering 2.2 at 5.0 (m); project-specific allocation 2.1, none & 10.0; 0 & A$^{*}$; C\\
36 Project and construction management & 2.0 & None & 0 & C\\
\addlinespace
\multicolumn{5}{@{}l}{\emph{Training and staff}}\\
41 Staff recruitment and training & 2.4 & Whole account 2.4 at 5.0 (p) & 10.0 & A\cite{benkard1999}\\
42 Staff housing & 0.3 & None & 0 & C\\
49 Contingency on training costs & 1.2 & None & 0 & C\\
\addlinespace
\multicolumn{5}{@{}l}{\emph{Supplementary costs}}\\
51 Taxes & 0.0 & None & 0 & C\\
52 Insurance & 0.4 & None & 0 & C\\
54 Decommissioning & 0.2 & Five trust contribution subdivisions, none & 0 & C\\
59 Supplementary contingencies & 3.6 & None & 0 & C\\
\end{longtable}
\endgroup
\suppnote{Learning metrics and alternative representations}{note:metrics}

\subsection*{Whole-plant learning rates}
For plant \(p\) in the national ordering sequence, \(\bar C_p\) is the construction cost per kW averaged across its six modules. We describe the resulting whole-plant cost curve with two learning measures defined in Methods equation~\eqref{main-eq:effective}. The forward learning rate measures the cost reduction from a further doubling of cumulative experience, whereas the average learning rate relative to the first plant is the constant rate that would reproduce the modeled cost at plant \(p\). Neither measure equals the learning rate of an individual cost item, which applies only to that item's cost contribution and its own experience measure. The forward rate is instead a cost-weighted average of the item reductions, as in the component learning model of ref.~\cite{harrison2014} (Methods equation~\eqref{main-eq:weighted}). Non-learning items add no reduction but take a growing share of total cost as the learning items become cheaper, so the aggregate rate declines with experience.

Under reference component learning, the forward rate falls from 3.2\% at the first plant to 1.6\% near 100 gigawatts (GW), and the average rate over this interval is 2.1\%. Here and throughout, results at 100\,GW refer to plant 217, which is the first plant to take cumulative orders above 100\,GW (to 100.3\,GW). Its new-plant cost of 8,996\,USD per kW is 15.3\% below the first-plant value. The long-run cost floor is 5,844\,USD per kW, so plant 217 has achieved 34.1\% of the total reduction available between first-plant cost and that floor.

\subsection*{Alternative representations}
The alternative representations vary the learning rates, the cost items covered by learning or the measure of accumulated experience. They all keep the same first-plant cost (Supplementary Table~\ref{tab:representations}), so their cost trajectories can be compared directly (Extended Data Fig.~\ref{main-ed:learning}).
\begin{itemize}
\item Slower and faster learning: The slower case halves every factory item learning rate and removes site learning, whereas the faster case doubles factory rates and triples site rates. Each case applies one multiplier to all items in a group, so it tests the overall magnitude of the rates transferred from analogous activities.
\item High-end component rates: Each learning item receives a high-end rate, and site materials also learn at 2\% per doubling of plants. Supplementary Table~\ref{tab:learning} and Supplementary Data~1 give the high-end rate of each item.
\item Contingency scales with cost: We model the four contingency accounts as a constant proportion of the learned costs of all other items instead of holding them at their first-plant values.
\item Broader learning coverage: This case scales contingency with cost and also lets indirect services learn at 3\% per doubling of plants. These services, which comprise accounts 31, 32 and 36 and the project-specific portion of account 35, make up 19.5\% of first-plant cost.
\item First-plant premium learns: We treat a fraction \(1-1/1.7814=43.9\%\) of the cost of each otherwise non-learning item other than decommissioning as a removable first-plant premium. This premium declines at the INL learning rate of 9.5\% per doubling of modules\cite{aboujaoude2024}. The factor 1.7814 is the ratio between INL's first-plant and six-module mature-plant cost estimates (both in 2022 dollars).
\item Alternative site experience measures: One case counts site experience by modules instead of plants. The other assumes that site experience does not transfer between plants, so site item costs stay at their first-plant values.
\item Two-group learning (16\%/5\%): We replace the item-specific rates with 16\% learning per doubling of modules for factory costs and 5\% per doubling of plants for all remaining costs, so the entire plant cost is subject to learning\cite{vanatta2025}. Site experience accumulates nationally in the fleet-wide version, whereas the per-site version caps it at four plants because one site holds at most four plants.
\item System learning: A uniform rate of 10\%, 15\% or 20\% per doubling of modules applies to 80\% of first-plant cost, and the remaining 20\% (2,125\,USD per kW) forms a fixed floor (Methods equation~\eqref{main-eq:system}).
\end{itemize}

\begin{table}[htbp]
\centering\footnotesize\setlength{\tabcolsep}{4pt}
\caption[Learning representations at a common first-plant cost]{\textbf{Learning representations at a common first-plant cost.} Columns give the new-plant cost at 100\,GW (plant 217), its percentage reduction from the common first-plant cost of 10,627\,USD per kW and the long-run cost floor under unlimited experience. All costs are in 2024 USD per kW. USD, United States dollars.}\label{tab:representations}
\begin{tabularx}{\textwidth}{@{}Xrrr@{}}
\toprule
Representation & Cost at 100\,GW & Reduction (\%) & Floor\\
\midrule
\multicolumn{4}{@{}l}{\emph{Component-based}}\\
Component learning (reference) & 8,996 & 15.3 & 5,844\\
Slower learning (factory \(\times\)0.5, no site learning) & 9,964 & 6.2 & 7,865\\
Faster learning (factory \(\times\)2, site \(\times\)3) & 7,670 & 27.8 & 5,844\\
High-end component rates & 7,638 & 28.1 & 5,023\\
Contingency scales with cost & 8,632 & 18.8 & 4,776\\
Broader learning coverage & 8,097 & 23.8 & 2,236\\
First-plant premium learns at 9.5\% & 7,502 & 29.4 & 3,289\\
Site experience counted per module & 8,946 & 15.8 & 5,844\\
Site experience not transferred between plants & 9,455 & 11.0 & 7,865\\
Two-group learning (16\%/5\%), per site & 7,691 & 27.6 & 7,098\\
Two-group learning (16\%/5\%), fleet-wide & 5,874 & 44.7 & 0\\
\addlinespace
\multicolumn{4}{@{}l}{\emph{System learning on 80\% of first-plant cost}}\\
System learning, 10\% & 5,489 & 48.4 & 2,125\\
System learning, 15\% & 4,151 & 60.9 & 2,125\\
System learning, 20\% & 3,305 & 68.9 & 2,125\\
\bottomrule
\end{tabularx}
\end{table}

Across the eleven component-based representations in Supplementary Table~\ref{tab:representations}, cost reductions at 100\,GW range from 6.2\% to 44.7\%, but none reaches the 48.4\% reduction under 10\% system learning. The largest component-based reduction occurs when the two-group rates apply to all plant costs and site experience is pooled nationally. If site experience is instead capped at four plants, this reduction falls from 44.7\% to 27.6\%. The 16\%/5\% rates come from Vanatta et al.\cite{vanatta2025}, but our fleet-wide case counts experience nationally instead of assuming same-site production and parallel construction.

Faster item-level learning gives a lower cost at 100\,GW than broader learning coverage (7,670 versus 8,097\,USD per kW) but leaves the long-run cost floor unchanged. Broader coverage instead lowers the floor to 2,236\,USD per kW, although it gives the lower plant cost only beyond about 7,400\,GW of cumulative capacity. At this floor, the plant-gate break-even price without credits is 62.1\,USD per megawatt-hour (MWh), compared with 113.5\,USD per MWh at the reference floor.

When the learning rate of a single item rises by one percentage point, the saving at 100\,GW is largest for structural site labor, followed by reactor system and energy conversion manufacturing (Extended Data Fig.~\ref{main-ed:learning}b). Summed over the 15 items, these one-point increases save 262\,USD per kW at 100\,GW, which is 7.5\% of the gap of 3,508\,USD per kW between reference component learning and 10\% system learning.

\subsection*{System learning rate needed for a target price}
We also solved for the system learning rate at which the plant-gate break-even price of a plant ordered at a specified cumulative capacity equals a target electricity price. Learning again applies to 80\% of first-plant cost with a 20\% fixed floor, and break-even prices are calculated as in Fig.~\ref{main-fig:learning}a and Supplementary Note~\ref{note:params}. To reach 85\,USD per MWh at 100\,GW, the required system learning rate is 16.6\% without an investment tax credit (ITC) and 11.3\% with a 30\% credit. For a plant ordered at 10\,GW, the corresponding rates are 25.0\% and 17.4\% (Supplementary Table~\ref{tab:requiredrate}). Under reference financing without the ITC, a target of 60\,USD per MWh cannot be reached at any learning rate, because the fixed cost floor alone yields a break-even price of 60.5\,USD per MWh.

\begin{table}[htbp]
\centering\footnotesize
\caption[System learning rate needed to reach a target break-even price at 10 and 100\,GW]{\textbf{System learning rate required to reach target plant-gate break-even prices at 10 and 100\,GW.} Rates are percentages per doubling of modules for the plant ordered at each cumulative capacity. Learning applies to 80\% of the common first-plant cost (10,627\,USD per kW), and the other 20\% remains fixed. Reference financing assumes a 7\% real cost of capital, a 20-year contract and subsequent sales at 44\,USD per MWh, whereas the alternative assumes a 5\% real cost of capital and a 30-year contract. ``Credit'' indicates a 30\% investment tax credit. The final row reports the break-even price implied by the floor alone, which is the same at both capacities. n.r., target cannot be reached; 0.0, target met without learning; USD, United States dollars.}\label{tab:requiredrate}
\begin{tabular}{@{}lrrrr@{}}
\toprule
 & \multicolumn{2}{c}{7\%, 20-year contract} & \multicolumn{2}{c}{5\%, 30-year contract}\\
\cmidrule(lr){2-3}\cmidrule(lr){4-5}
Target price (USD per MWh) & No credit & Credit & No credit & Credit\\
\midrule
\multicolumn{5}{@{}l}{\emph{Plant ordered at 100\,GW}}\\
60 & n.r. & 25.3 & 22.6 & 15.5\\
85 & 16.6 & 11.3 & 9.4 & 4.7\\
100 & 11.9 & 7.3 & 5.5 & 1.1\\
115 & 8.7 & 4.4 & 2.5 & 0.0\\
130 & 6.1 & 2.0 & 0.1 & 0.0\\
\addlinespace
\multicolumn{5}{@{}l}{\emph{Plant ordered at 10\,GW}}\\
60 & n.r. & 36.9 & 33.4 & 23.5\\
85 & 25.0 & 17.4 & 14.6 & 7.5\\
100 & 18.4 & 11.5 & 8.6 & 1.7\\
115 & 13.5 & 6.9 & 4.0 & 0.0\\
130 & 9.7 & 3.2 & 0.2 & 0.0\\
\addlinespace
Price at the floor (USD per MWh) & 60.5 & 53.1 & 51.9 & 46.8\\
\bottomrule
\end{tabular}
\end{table}
\suppnote{Demand inventory and candidate load}{note:demand}

\subsection*{National demand path}
We divide national data center electricity demand into operating facilities, residual unannounced demand and announced projects, and we weight the announced projects by their expected realization. Estimates from Lawrence Berkeley National Laboratory anchor facility electricity use through 2030\cite{smith2026}. After that year, we follow growth in the server energy series of the US Energy Information Administration's Annual Energy Outlook\cite{eia2026}. We interpolate the path log-linearly between anchor years and hold it constant after 2050. This national path sets expected total demand in each year and reaches 185.3\,GW by 2050 (Supplementary Table~\ref{tab:demand}). The facility inventory then places this demand geographically and identifies its prospective buyers.

\begin{table}[htbp]
\centering\footnotesize
\caption[From national data center load to candidate load]{\textbf{From national data center electricity demand to candidate load.} All quantities are average electricity load in GW, and totals may differ because of rounding. A segment is ``reachable'' if at least one usable site in its delivery region can supply it within the relevant purchase window.}\label{tab:demand}
\begin{tabularx}{\textwidth}{@{}Xr@{}}
\toprule
Quantity & GW\\
\midrule
Expected national load in 2050 & 185.3\\
\quad Operating load & 34.1\\
\quad Unannounced load & 54.5\\
\quad Outside the study scope (location, eligibility and size filters) & 4.0\\
Candidate load & 92.8\\
\quad Clean energy buyers / other buyers & 38.3 / 54.5\\
\quad Arriving 2027--2033 / 2034--2041 & 55.8 / 36.9\\
\quad Reachable in the first-purchase window / only at renewal & 32.1 / 60.6\\
\quad In a region with no usable site & \(<\)0.01\\
\bottomrule
\end{tabularx}
\end{table}

\subsection*{Source reconciliation}
Of the 6,004 records in the source inventory, 4,530 come from a national database that we harmonized from Cleanview, Epoch AI, Compute Atlas, Server Country, Aterio and operator disclosures\cite{cleanview2026,epoch2026,computeatlas2026,servercountry2026,aterio2026}. The other 1,474 come from the IM3 Open Source Data Center Atlas of the Pacific Northwest National Laboratory, which maps existing facilities as building and campus polygons\cite{mongird2026}. We linked records first through explicit cross-source identifiers. The remaining records were merged only when a unique candidate match lay within 300\,m and agreed on the operator and campus, and ambiguous matches were left unresolved. The national record set project status and capacity, while linked Atlas records filled missing capacities and added utility and balancing authority information. We kept unmatched facilities, so Atlas facilities without a national match entered the inventory as separate facilities, almost all of which are operating. When such a facility had no reported capacity, we estimated it from its mapped building area and the median power density of Atlas buildings with known capacity in the same operator class. For campuses, we applied the typical building coverage of mapped campuses to the campus land area, and facilities without a mapped area received the median capacity of their operator class.

After reconciliation, the inventory holds 4,999 records, of which 2,202 are operating facilities, 2,785 are announced projects and 12 have unknown or on-hold status. Of the announced projects, 2,754 have usable coordinates, but 499 of these lack usable capacity data. We did not impute capacity for announced projects, so those projects remain in the geographic inventory without contributing demand. We then assigned every located US record, whether operating or announced, to a location unit. Records share a unit only if they fall in the same 50-km spatial cluster and have matching known utility, balancing authority and electricity price series. The 4,955 geolocated records (2,189 operating, 2,754 announced and 12 other) form 2,659 such units, of which 2,481 contain a single record. For unannounced demand, we added 89 regional units, which are split within each state by balancing authority and bring the total to 2,748 units. These regional units hold the national residual (expected demand minus operating and announced load), which we divide among states in proportion to the number of networks at each state's best-connected interconnection facility in PeeringDB\cite{geo_peeringdb}. Within each state, we divide it among balancing authorities in proportion to inventory load. We then grouped units within 100\,km that shared a balancing authority and, where identified, a utility. Isolated units with sustained load below 50\,MW count toward national demand but cannot contract with reactors, and the same holds for facility units in Alaska and Hawaii. Within each group, members that differ in state, electricity price or buyer class remain separate load clusters. These steps yield 1,184 model load clusters. Candidate load is restricted to positive load increments in the contiguous United States and excludes cryptocurrency facilities as well as the units that cannot contract with reactors.

\subsection*{Capacity, realization and commissioning}
We calculated facility electricity load by multiplying reported information technology capacity by the occupancy, utilization and power usage effectiveness of the facility's operating category (Supplementary Table~\ref{tab:loadconversion}). Where no operating category is identified, we use the wholesale colocation factors. Hyperscale and accelerator-focused hyperscale operators form the clean energy buyer class and receive the clean energy value specified in Supplementary Note~\ref{note:params}, whereas all other operators belong to the other-buyer class.

\begin{table}[htbp]
\centering\footnotesize
\caption[Conversion of information technology capacity to facility load]{\textbf{Converting information technology capacity to facility electricity load.} Facility load is the product of reported information technology capacity and the category-specific factors shown, all of which are modeling assumptions. PUE, power usage effectiveness.}\label{tab:loadconversion}
\begin{tabular}{@{}lrrrr@{}}
\toprule
Operating category & Occupancy & Utilization & PUE & Product\\
\midrule
Accelerator-focused hyperscale & 0.90 & 0.70 & 1.15 & 0.725\\
Other hyperscale & 0.90 & 0.65 & 1.15 & 0.673\\
Wholesale colocation & 0.90 & 0.55 & 1.35 & 0.668\\
Retail colocation & 0.80 & 0.50 & 1.50 & 0.600\\
Enterprise and public & 0.60 & 0.35 & 1.65 & 0.347\\
\bottomrule
\end{tabular}
\end{table}

The realization weights for announced projects are 0.90 for those under construction, 0.50 for planned projects and 0.25 for any project or campus of at least 2,000\,MW, irrespective of status. We assume that projects under construction enter service no earlier than 2027 and planned projects no earlier than 2028, and where the date is missing we use 2028 and 2030, respectively. Each facility ramps up linearly over three years from January of its in-service year, so its annual mean load is one-sixth, one-half and five-sixths of full demand in those years and full demand thereafter. We scale operating load once to the 2026 national total and then examine the years in sequence. Whenever the expected load of announced projects exceeds the space left on the national trajectory after operating facilities, we defer one uncertain project by one year, recalculate its ramp and repeat the check. That project is the one with the latest start year, and ties go to the project with the largest expected load in the year under examination. Deferral has no upper limit, and projects deferred beyond 2050 contribute no demand.

\subsection*{Demand segments}
To avoid treating temporary load peaks as contracting opportunities, we identify increments in demand that persist. For each load cluster and year, we take the minimum projected load over that year and all later years, and the annual increment is the rise in this minimum from the preceding year, starting in 2027. We aggregate these increments by delivery region, buyer class, arrival year and initial grid price, which we bin in steps of 10\,USD per MWh before price indexing and clean energy value. We then remove groups smaller than 0.5\,MW, and the reference market also excludes existing operating load and unannounced demand. This procedure yields 529 demand segments that represent 92.8\,GW across 34 delivery regions, which comprise seven organized wholesale markets and 27 balancing authorities outside those markets. Clean energy buyers account for 38.3\,GW of this load and other buyers for 54.5\,GW. Of the two demand sensitivities that change which load may contract, the unannounced-load cases let half or all of the persistent increments of the regional residual units enter candidate load. The strict-eligibility case keeps only load groups that have a usable delivery path and sustain enough load. Their expected load must stay at or above 100\,MW (groups of several facilities) or 150\,MW (single facilities) for five consecutive years between 2035 and 2050. Supplementary Data~2 reports each segment's load, delivery region, buyer class, arrival year and baseline price. A segment may have several opportunities to contract, initially and again at renewals, but its load can be allocated only once.

Each first-purchase window runs from one year before to one year after arrival, but the earliest reactor delivery is in 2035. None of the 55.8\,GW arriving by 2033 is therefore among the 32.1\,GW reachable in its first-purchase window. Buyers arriving in 2034 can still accept delivery in 2035, but another 4.8\,GW of later-arriving load also misses its first-purchase window because no regional site opens in time. In all, 65.4\% of candidate load becomes accessible only at contract renewal.
\suppnote{National siting screen}{note:siting}

\subsection*{Data sources}
The siting analysis covers the contiguous United States and draws on established approaches to nuclear siting and land availability\cite{geo_belles2012,omitaomu2022,geo_omitaomu2024,geo_lopez2023,vernon2023}. It uses the spatial datasets listed in Supplementary Table~\ref{tab:geosources}. In the reference screen, each hazard or land use layer either excludes cells or is kept as a flag.

\begingroup\footnotesize\setlength{\tabcolsep}{4pt}
\begin{longtable}{@{}>{\raggedright\arraybackslash}p{0.30\textwidth}>{\raggedright\arraybackslash}p{0.66\textwidth}@{}}
\caption[Spatial data used in the siting screen]{\textbf{Spatial datasets used in the national siting screen.} Years indicate the vintage of each source.}\label{tab:geosources}\\
\toprule
Data & Content and use\\
\midrule\endfirsthead
\multicolumn{2}{@{}l}{Supplementary Table~\thetable\ (continued)}\\
\toprule
Data & Content and use\\
\midrule\endhead
\bottomrule\endfoot
Land cover and protected land\cite{geo_nlcd2025,geo_padus41} & Annual National Land Cover Database (2024) and Protected Areas Database of the United States (2025). Land cover fractions and protection classes identify water, wetlands, developed land and protected areas.\\
Administrative geography and population\cite{geo_tiger2024,geo_censusblocks2020,geo_urban2020,geo_gazetteer2024,geo_state2023} & Census boundaries and transport corridors (2024), census block and urban area populations (2020), gazetteer (2024) and state boundaries (2023); used for population screening and regional assignment.\\
Terrain and ground hazards\cite{geo_3dep,geo_nshm2023,geo_qfaults,geo_landslide2024} & One-arc-second elevation, the 2023 national seismic hazard model, Quaternary fault mapping and landslide susceptibility (2024); used to assess slope, peak ground acceleration, proximity to faults and susceptible subcells.\\
Floods and dams\cite{geo_nfhl,geo_nid} & National flood hazard maps and dam inventory (2026); used to identify mapped flood zones and high- or significant-hazard dams. Areas lacking flood maps are flagged.\\
Wetlands, habitat and heritage\cite{geo_nwi,geo_crithab,geo_nrhp} & National Wetlands Inventory, designated and proposed critical habitat, and listed historic places (2026).\\
Cooling water and transport\cite{geo_nhd,geo_waterway,geo_faa} & Hydrographic network with mean annual flows, navigable waterways and airport facilities (2026).\\
Electrical and pipeline infrastructure\cite{geo_hifldtx,geo_hifldsubs,geo_hifldpipes} & Transmission lines, substations and four pipeline categories; used to assess corridor exclusions and distance to transmission rated at least 230\,kV.\\
Industrial facilities and air quality\cite{geo_frs,geo_greenbook} & Industrial facility registry and eight air quality designation layers (2026); used to screen proximity to industrial hazards and flag nonattainment areas.\\
Structures and generation\cite{geo_structures,geo_wind,geo_solar} & Building footprints (2023--2025), wind turbines and utility-scale solar arrays (2026); used to identify occupied cells, nearby residences and existing generation.\\
Other ground and fire indicators\cite{geo_karst,geo_vs30,geo_mines,geo_wildfire} & Karst (2014), near-surface shear-wave velocity, underground coal mines and wildfire hazard potential (2023). Mapped mines trigger exclusion; other layers are flags in the reference screen.\\
Brownfield sites\cite{geo_eia8602024} & Generator inventory (2024) identifying operating nuclear plants, retired coal plants and coal plants with announced retirement plans.\\
Delivery regions\cite{geo_hifldterritory,eia8612024,geo_isoregions} & Retail service territories, utility and balancing authority assignments (2024), and organized market boundaries.\\
Energy communities and communications\cite{geo_energycommunity,geo_peeringdb} & Energy community designations (2024) and interconnection facilities (2026); recorded as flags only.\\
Data center locations\cite{mongird2026} & IM3 Open Source Data Center Atlas, Pacific Northwest National Laboratory (2026); facility locations and building footprints.\\
Generation interconnection\cite{geo_queuedup2026} & Queue records through 2025. Completed projects entering queues from 2015 onward provide regional estimates of interconnection lead times.\\
\end{longtable}
\endgroup

\subsection*{Grid and exclusion rules}
We resampled all spatial layers onto a common 90-m grid in the Albers equal-area projection (standard parallels 29.5\(^{\circ}\) and 45.5\(^{\circ}\) north; central meridian 96\(^{\circ}\) west; latitude of origin 23\(^{\circ}\) north). Each 90-m cell covers 0.0081\,km\(^{2}\), and we calculated the area fractions within it from the underlying 30-m land cover cells. Census block populations were aggregated with circular kernels on a 450-m grid and then sampled onto the 90-m grid. We measured distances from cell centers to the cells intersected by the relevant feature. Supplementary Table~\ref{tab:exclusions} lists the reference exclusions, with overlapping rules merged. We set their thresholds using Nuclear Regulatory Commission siting guidance\cite{geo_nrc2024}, the OR-SAGE criteria of Oak Ridge National Laboratory\cite{geo_belles2012} and airport notification requirements\cite{geo_faa77}, and we apply the airport rules as circular buffers. We flagged missing observations as unknown rather than treating them as exclusions.

\begingroup\footnotesize\setlength{\tabcolsep}{4pt}
\begin{longtable}{@{}>{\raggedright\arraybackslash}p{0.22\textwidth}>{\raggedright\arraybackslash}p{0.74\textwidth}@{}}
\caption[Exclusions of the reference siting screen]{\textbf{Exclusion criteria under the reference siting screen.} Area fractions are measured within each 90-m grid cell. Peak ground acceleration is reported in multiples of standard gravity.}\label{tab:exclusions}\\
\toprule
Group & A cell is excluded if\\
\midrule\endfirsthead
\multicolumn{2}{@{}l}{Supplementary Table~\thetable\ (continued)}\\
\toprule
Group & A cell is excluded if\\
\midrule\endhead
\bottomrule\endfoot
Water and land cover & Open water or snow and ice occupy at least 50\% of the cell; land cover wetlands occupy at least 10\% or mapped inventory wetlands at least 50\%; or developed land occupies at least 25\%.\\
Protected land & Protection classes 1--3, strictly protected designations, easements, national forests or military land occupy at least 50\%; or the cell falls within a military area, designated or proposed critical habitat, or a listed historic site.\\
Terrain and geology & Mean slope exceeds 10\%; at least 41 of its 81 10-m subcells are susceptible to landslides; peak ground acceleration is at least 0.3; a fault with historic or latest Quaternary movement (about the past 15,000 years) lies within 5\,km; or mapped underground coal mines underlie the cell.\\
Floods and dams & At least 50\% of the cell lies in a special flood hazard area, or a high- or significant-hazard dam is within 1\,km.\\
Population & Population density exceeds 500 people per square mile (193 per km\(^{2}\)) within a circular area of radius 2, 10 or 32\,km; or an urban area with at least 25,000 residents lies within 8\,km.\\
Structures and generation & The cell contains a building or solar array, a residence is within 250\,m, or a wind turbine is within 300\,m.\\
Corridors and industry & The cell intersects a primary road, railway or transmission line; a pipeline lies within 200\,m; or a refinery lies within 1.6\,km.\\
Aviation & An airport with a runway longer than 975\,m lies within 8.0\,km, another airport within 3.0\,km, or a heliport within 1.5\,km.\\
\end{longtable}
\endgroup

We also applied setback distances that depend on fault length to the same mapped faults, calculating each fault's length by summing its mapped traces with movement within about the past 15,000 years. Faults up to 1.6, 8.0, 16.1, 32.2 and 64.4\,km long were assigned setbacks of 0.40, 0.80, 1.21, 1.61 and 2.41\,km, respectively, and longer faults received 3.22\,km. Even the largest setback falls within the separate 5-km fault exclusion, so it removes no additional land. The reference screen keeps cooling water proximity, karst, soft ground, wildfire hazard, proximity to other industrial facilities, air quality designations, residences within 823\,m, energy community status and communications infrastructure as flags.

\subsection*{Candidate sites and brownfield sites}
We formed candidate land units from contiguous eligible cells using eight-neighbor connectivity. A six-module plant has a nominal footprint of 26\,ha, and a land patch qualifies only if it contains at least one wholly eligible square of six by six grid cells (540\,m across, or 29.2\,ha). We call the area covered by such squares the patch's compact core. A candidate patch must also lie within 25\,km of a transmission line rated at least 230\,kV and within 150\,km of a load cluster. We ranked the qualifying patches by proximity to demand, transmission and water, and by area. For each load cluster, we then selected up to 15 candidate points in different 10-km lattice cells and up to five more within 25\,km of the cluster. Each 26-ha footprint that fits within a compact core provides one six-module plant position, and a site can hold up to four of them.

Brownfield candidates are operating nuclear facilities of at least 1\,MW, retired coal plants of at least 50\,MW and coal plants of that size scheduled to retire\cite{geo_eia8602024}. These sites already contain generating infrastructure, so we relaxed the exclusions for developed land, buildings, residences, dams, the plant's own transmission corridor and its helipad. We retained a brownfield candidate only if it passes the remaining exclusions and has enough eligible land for a compact core.

We repeated the selection under the reference screen, the strict screen and three less restrictive screens. One of the less restrictive screens applies only physical and legal exclusions such as open water, wetlands and built-up or protected land. A second adds moderate slope, population density and land use screens to these, and a third adds the same moderate screens while also excluding the seven states with statewide preconditions on new nuclear plants. We pooled the points selected under all these screens with 268 brownfield candidates, which gives 18,035 candidate points (17,767 new-site and 268 brownfield points). Several candidate points may occupy the same land unit, which is either a connected patch under the reference screen or the land associated with a brownfield plant. Under the reference exclusions, 7,603 of the points fall on ineligible land. The remaining 10,432 points (10,397 new-site and 35 brownfield) occupy 9,073 land units, but 824 of these units lack room for a plant. The other 8,249 units contain 9,597 points (9,562 new-site and 35 brownfield). With one representative point per unit, the reference screen gives 8,249 usable sites and 26,596 plant positions. Of these sites, 8,214 are new sites and 35 are brownfield sites (16 nuclear, 14 retired coal and 5 retiring coal).

\subsection*{Site readiness}
We assume that site preparation begins in 2028 at operating nuclear sites, 2029 at retired coal sites, 2030 at retiring coal sites and 2031 at new sites. A site's earliest order year adds a two-year site development lead time and a state-level delay to this start, and retiring coal sites must also wait for the plant to retire. The state delay is zero, two or six years, depending on each state's restrictions on new nuclear generation as they stood in 2026. California, Connecticut, Maine, Massachusetts, Oregon, Rhode Island and Vermont set statewide preconditions such as legislative approval, a referendum or a waste disposal requirement, and these seven states receive a six-year delay. Delaware, Minnesota and New York, whose restrictions apply to a coastal zone, a certificate-of-need route or one utility's service area, receive two years. Other states receive no delay, including Illinois, New Jersey and Wyoming, which lifted earlier restrictions between 2022 and 2026. In the resulting schedule (Supplementary Table~\ref{tab:readiness}), 35 sites with 131 plant positions become available before 2033, and most usable sites (7,501, or 90.9\%) open in 2033. A three-year delay in site readiness moves every date in the table by three years, so this main group of new sites opens in 2036, after the reference ITC has expired.

\begin{table}[htbp]
\centering\footnotesize
\caption[Site readiness schedule of the reference siting screen]{\textbf{Site readiness under the reference siting screen.} Number of usable sites by type and by the earliest year in which a plant can be ordered, together with the associated plant positions. Each usable site can accommodate up to four plant positions.}\label{tab:readiness}
\begin{tabular}{@{}lrrrrr@{}}
\toprule
Earliest order year & Nuclear & Retired coal & Retiring coal & New sites & Plant positions\\
\midrule
2030 & 14 & 0 & 0 & 0 & 51\\
2031 & 0 & 14 & 0 & 0 & 52\\
2032 & 2 & 0 & 5 & 0 & 28\\
2033 & 0 & 0 & 0 & 7,501 & 24,481\\
2035 & 0 & 0 & 0 & 389 & 986\\
2039 & 0 & 0 & 0 & 324 & 998\\
\midrule
Total & 16 & 14 & 5 & 8,214 & 26,596\\
\bottomrule
\end{tabular}
\end{table}

\subsection*{Strict siting screen}
The strict screen turns the hazard and land use flags of the reference screen into exclusions and applies the most restrictive threshold in each rule family. Beyond the reference exclusions, it removes tribal land, all federal- and state-managed land, land within 1.6\,km of military facilities, states with statewide or partial restrictions on new nuclear development and air quality nonattainment areas. It also removes land within 2\,km of reporting industrial facilities, within 8\,km of chemical, explosives or gas facilities, within 1.6\,km of petroleum terminals and within 16\,km of large airports or urban areas. Further exclusions cover cells with any landslide-susceptible subcell, land within 25\,km of an active fault, karst, soft ground (shear-wave velocity in the upper 30\,m below 240\,m\,s\(^{-1}\)), low-lying coastal land and areas of very high wildfire hazard. The screen also excludes land that lacks flood mapping or a suitable cooling water source within 32\,km, and land within 823\,m of a residence. No brownfield candidate passes these criteria, and the screen retains 2,147 candidate points that are all eligible under the reference screen as well. These points form 1,982 usable new sites with 5,343 plant positions, and all of these sites open for orders in 2033. For this smaller set of sites, we recalculated the regional interconnection lead times.

\subsection*{Regional delivery}
We assigned sites and load clusters to 34 delivery regions using retail service territories and utility and balancing authority mappings, with organized market boundaries as a fallback. These regions comprise seven organized wholesale markets and 27 balancing authorities outside them. When we could not resolve the balancing authority of a load outside organized markets, we assigned the load to the candidate authority with the most usable sites in its state, or in the country if its state had none. PJM Interconnection contains 31.8\% of candidate load but 12.5\% of usable sites, whereas the Midcontinent Independent System Operator and Southwest Power Pool together contain 23.6\% of load and 39.0\% of sites. Extended Data Fig.~\ref{main-ed:regions}a compares regional load with plant position capacity. Private wire delivery is permitted where an eligible connection of no more than 15\,km links a usable site to a load cluster. These links form 100 private wire pools that contain 18.0\,GW of candidate load.

Electricity delivery can begin only after both construction and regional interconnection are complete. We estimated interconnection lead times from the Queued Up dataset\cite{geo_queuedup2026}, using projects that entered a queue in 2015 or later and reached operation with both dates recorded. Within each source region, we pooled their durations across generation technologies (Supplementary Table~\ref{tab:queue}). Grid-connected projects use the full regional median, and private wire connections use half of it. Where no empirical estimate is available, as in ISO New England, we assume four years for grid connection and two years for private wire. Each site-to-load link inherits the lead time of the load's source region. We then took the median across grid links for each model delivery region and the median across eligible private wire links for each private wire pool. These delivery region lead times may differ from the source region medians.

\begin{table}[htbp]
\centering\footnotesize
\caption[Interconnection lead times of completed generation projects]{\textbf{Interconnection lead times for completed generation projects.} Median time from queue entry to commercial operation for projects that entered queues in 2015 or later, grouped by source region before assignment to model delivery regions. CAISO, California Independent System Operator; ERCOT, Electric Reliability Council of Texas; ISO, independent system operator or regional transmission organization; ISO-NE, ISO New England; MISO, Midcontinent Independent System Operator; NYISO, New York Independent System Operator; PJM, PJM Interconnection; SPP, Southwest Power Pool; --, no qualifying completed projects in the dataset.}\label{tab:queue}
\begin{tabular}{@{}lrr@{}}
\toprule
Source region & Projects & Median (years)\\
\midrule
CAISO & 60 & 7.0\\
ERCOT & 351 & 3.5\\
ISO-NE & -- & --\\
MISO & 140 & 4.0\\
NYISO & 20 & 4.4\\
PJM & 401 & 4.5\\
SPP & 100 & 4.7\\
Southeast & 185 & 3.9\\
West & 76 & 2.5\\
\bottomrule
\end{tabular}
\end{table}
\suppnote{Prices, finance and policy parameters}{note:params}

\subsection*{Additional revenue}
We define additional revenue (\(\Delta\)) as the income received per MWh of contracted reactor output above the buyer's baseline electricity price during the contract term. This income may come from a buyer premium, a public payment or another source. We use the variable to measure the revenue that orders require, not to predict a particular payment mechanism. Additional revenue applies only to contracted production, not to merchant output or to sales after the contract ends. The entry level is the smallest \(\Delta\) that satisfies the entry criterion in Supplementary Note~\ref{note:model}, whereas other analyses hold \(\Delta\) fixed, for example at 105.5 or 150\,USD per MWh.

\subsection*{Baseline electricity price}
A buyer's baseline electricity price represents the cost of obtaining non-reactor supply. We build its grid component from regional 2024 day-ahead wholesale prices published by system operators\cite{caiso2024prices,ercot2024prices,isone2024prices,miso2024prices,nyiso2024prices,pjm2024prices,spp2024prices} and add delivery charges and capacity value. Outside organized wholesale markets, we use prices at a neighboring market hub. We fill missing wholesale prices first from the same price series and then from delivery region, broader region and national values. We convert capacity auction outcomes to USD per MWh using a load factor of 0.9, which gives 13.8\,USD per MWh for PJM Interconnection and 4.1\,USD per MWh for ISO New England\cite{pjm2026capacity,isonecapacity}. We assume zero capacity value in other organized markets and 6.3\,USD per MWh outside them. Delivery charges are 8.0\,USD per MWh everywhere except in the Electric Reliability Council of Texas, where they are 8.2\,USD per MWh\cite{kavulla2025}. Grid prices stay at their 2024 values through 2025 and are then adjusted with the national real commercial electricity price index from the Annual Energy Outlook\cite{eia2026}. This series ends in 2050, so prices remain at their 2050 levels thereafter.

For clean energy buyers (hyperscale operators), we add a clean energy value of 15\,USD per MWh to the baseline grid price. Competing clean supply enters in 2034 at 25\,USD per MWh above the grid price, and from that year we set the buyer's baseline at the lower of two costs. The cost of grid supply includes its carbon charge and any clean energy value, whereas the cost of competing clean supply includes its own carbon charge. Carbon pricing uses emissions intensities of 0.35 metric tons of CO\(_2\) per MWh for grid supply and 0.05 for competing clean supply. Without a carbon price, candidate load has a load-weighted median baseline price of 50.9\,USD per MWh and a 90th percentile of 68.3\,USD per MWh in its arrival year (2030 for earlier arrivals). We calculate these statistics directly from the prices and demand weights in Supplementary Data~2.

\subsection*{Choice of buyer price}
All reported thresholds depend on the electricity price against which buyers assess a reactor contract. Retail tariffs recover network and supply costs, and grid-connected buyers would keep paying some of these costs even if a reactor supplied their electricity, so our reference uses a wholesale-based baseline. We also examine two alternatives, one of which keeps wholesale-based prices within organized markets but uses industrial retail prices elsewhere (retail prices outside markets). The other alternative, which we call the retail case, uses industrial retail prices for every buyer, calculated as industrial revenue divided by sales in Form EIA-861\cite{eia8612024}. Under mid-range first-plant cost, component learning and the reference ITC, the entry level lies between 84.4 and 85.5\,USD per MWh with the reference baseline, between 66.8 and 68.0 with retail prices outside markets and between 14.1 and 15.2 with the retail baseline. For low first-plant cost with 20\% system learning, the corresponding intervals are 29.3--30.5, 12.9--14.1 and zero (Extended Data Fig.~\ref{main-ed:single}). First orders in the retail case therefore need about 15\,USD per MWh above retail tariffs, rather than about 85\,USD per MWh above the wholesale-based reference price.

\subsection*{Policy instruments}
The order year is the year construction begins. In the policy cases described in Methods, both the ITC and the production tax credit (PTC) apply by order year. The reference ITC schedule follows an assumed eligibility calendar for the clean electricity investment credit\cite{irs48e}, and the plant receives the credit when it enters operation. We convert the Internal Revenue Service's 2026 PTC rate\cite{irs2026ptc} and all other values reported in other dollar years with the US Bureau of Economic Analysis gross domestic product deflator\cite{bea2026}. The carbon charge on emissions from the buyer's alternative supply raises the buyer's baseline price and adds avoided carbon costs to the value of merchant and post-contract reactor sales. We count no public expenditure for the carbon price.

\subsection*{Break-even prices and fuel}
Methods equation~\eqref{main-eq:breakeven} defines the plant-gate break-even prices in Fig.~\ref{main-fig:learning}a, which use the operation, maintenance and fuel costs in Supplementary Table~\ref{tab:params} and exclude grid connection and delivery charges. The alternative financing case combines a 5\% real cost of capital with a 30-year contract, so no post-contract operating period remains.

\subsection*{Parameter list}
Supplementary Table~\ref{tab:params} compiles the economic, market and policy parameters with their sources or modeling basis and the associated single-factor sensitivities, and Supplementary Data~3 provides the values at full precision. Extended Data Fig.~\ref{main-ed:single} reports the change in the entry level under each single-factor sensitivity. Supplementary Table~\ref{tab:loadconversion} describes how reported information technology capacity is converted to electricity load, and Supplementary Note~\ref{note:siting} details site readiness. The learning assumptions are documented in Supplementary Notes~\ref{note:learning} and~\ref{note:metrics}.

\begingroup\footnotesize\setlength{\tabcolsep}{3pt}
\begin{longtable}{@{}>{\raggedright\arraybackslash}p{0.29\textwidth}>{\raggedright\arraybackslash}p{0.24\textwidth}>{\raggedright\arraybackslash}p{0.17\textwidth}>{\raggedright\arraybackslash}p{0.24\textwidth}@{}}
\caption[Economic, market and policy parameters]{\textbf{Economic, market and policy parameters.} Monetary values are in 2024 USD unless otherwise stated. The basis column identifies literature or data sources, and ``Assumption'' denotes a modeling choice. Sensitivities vary one parameter at a time except where explicitly noted, and ``Fixed'' indicates no variation. Where the labels used in figures differ from the table terminology, they are given in parentheses and refer to Extended Data Fig.~\ref{main-ed:single} unless another figure is specified. BEA, Bureau of Economic Analysis; EIA, US Energy Information Administration; EPA, Environmental Protection Agency; ERCOT, Electric Reliability Council of Texas; INL, Idaho National Laboratory; IRS, Internal Revenue Service; ISO-NE, ISO New England (ISO, independent system operator or regional transmission organization); ITC, investment tax credit; O\&M, operation and maintenance; PJM, PJM Interconnection; PTC, production tax credit; US, United States; USD, United States dollars.}\label{tab:params}\\
\toprule
Parameter & Value & Basis & Sensitivity\\
\midrule\endfirsthead
\multicolumn{4}{@{}l}{Supplementary Table~\thetable\ (continued)}\\
\toprule
Parameter & Value & Basis & Sensitivity\\
\midrule\endhead
\bottomrule\endfoot
\multicolumn{4}{@{}l}{\emph{Plant and horizon}}\\
Plant design & Six 77-MW modules (462\,MW) & INL\cite{aboujaoude2024} & Fixed\\
Availability & 0.93 & Assumption & Fixed\\
Construction period & 5 years & Assumption & Fixed\\
Operating life & 30 years & Assumption & Fixed\\
Order years & 2030--2060 & Assumption & Fixed\\
Price horizon & Index to 2050, constant thereafter & Assumption & Fixed\\
Currency and valuation & 2024 dollars, discounted to 2030; 2022 to 2024 factor 1.063; 2.3\% a year beyond observed deflators & BEA\cite{bea2026}; assumption & Fixed\\
\addlinespace
\multicolumn{4}{@{}l}{\emph{Costs}}\\
First-plant cost & 10,627\,USD per kW & INL, 10,000 in 2022 dollars\cite{aboujaoude2024} & Low \(\times\)0.75, high \(\times\)1.5, very low \(\times\)0.6\\
Fixed O\&M & 144.5\,USD per kW-year & INL cross-design median\cite{aboujaoude2024} & Fixed\\
Variable O\&M & 2.8\,USD per MWh & INL\cite{aboujaoude2024} & Fixed\\
Fuel & 11.7\,USD per MWh & INL\cite{aboujaoude2024} & Fixed\\
External experience & None & Assumption & Equal to 1 or 3 times domestic orders (background learning \(\times\)1, \(\times\)3)\\
\addlinespace
\multicolumn{4}{@{}l}{\emph{Finance and contracts}}\\
Real cost of capital & 7\% & Assumption & 5\%, 9\%\\
Construction spending & Five equal shares at the start of each construction year & Assumption & Fixed\\
Reactor contract & 20 years & Assumption & 10, 30 years\\
Post-contract and merchant price & 0.8 \(\times\) wholesale price including capacity value & Assumption & Fixed\\
Merchant sales & Up to 20\% of sold output & Assumption & None (no merchant sales), 50\% (merchant sales up to 50\%)\\
Minimum sales & 20\% of available output & Assumption & None (no minimum sales requirement)\\
Post-contract price in break-even prices & 44\,USD per MWh & Assumption & Fixed\\
Entry criterion & Plan value above 20 million USD; one plant under sequential entry & Assumption & Fixed\\
Continuity criterion & At least two plants a year in five consecutive years after support ends; every later batch has nonnegative value & Assumption & Ten years\\
\addlinespace
\multicolumn{4}{@{}l}{\emph{Buyer prices}}\\
Price basis & Wholesale-based & Assumption & Retail outside organized markets (retail prices outside markets), retail for all buyers (retail baseline price)\\
Wholesale price & 2024 day-ahead regional prices & System operators\cite{caiso2024prices,ercot2024prices,isone2024prices,miso2024prices,nyiso2024prices,pjm2024prices,spp2024prices} & Fixed\\
Capacity value & PJM 13.8, ISO-NE 4.1, other markets 0, outside markets 6.3\,USD per MWh & Auction results\cite{pjm2026capacity,isonecapacity}; assumption & 6.3 in all regions (uniform capacity value)\\
Delivery charge in baseline price & 8.0\,USD per MWh; 8.2 in ERCOT & Assumption; ref.~\cite{kavulla2025} & Fixed\\
Price path & Real commercial price index & EIA\cite{eia2026} & Fixed\\
Retail price & Industrial revenue divided by sales & Form EIA-861\cite{eia8612024} & Used in both retail price cases\\
Clean energy value & 15\,USD per MWh for clean energy buyers; 0 for others & Assumption & 0 (no clean energy value), 30 (clean value doubled)\\
Competing clean supply & From 2034 at 25\,USD per MWh above the grid price & Assumption & From 2040 or 2045 (Extended Data Fig.~\ref{main-ed:perspectives}b); 10 above the grid price (clean substitute premium)\\
Emissions intensity & Grid 0.35, competing clean supply 0.05\,t CO\(_2\) per MWh & Assumption & Fixed\\
Value of early supply & 0 & Assumption & 50\,USD per MWh on first contracts (speed-to-power value)\\
\addlinespace
\multicolumn{4}{@{}l}{\emph{Delivery}}\\
Reactor delivery cost & Grid 8.0, private wire 2.0\,USD per MWh & Assumption & Grid 12 (grid delivery adder)\\
Connection cost & Grid 300, private wire 150\,USD per kW & Assumption & Grid 150, 450\\
Delivered share of output & 1 & Assumption & Grid 0.85 (grid revenue haircut 15\%)\\
Avoided delivery value of private wire & 0 & Assumption & 20\,USD per MWh (private wire bypass value)\\
Standby reserve & 8.9\,USD per contracted kW-year (50 in 2022 dollars, divided by six modules) & Assumption & Fixed\\
Private wire pools & Connected groups of sites and loads within 15\,km & Assumption & One pool per region (private wire pools by region)\\
Regions outside organized markets & Balancing authorities & Assumption & Pooled into broad regions (non-ISO regions pooled)\\
Interconnection lead time & Regional medians & Queued Up\cite{geo_queuedup2026} & Fixed\\
\addlinespace
\multicolumn{4}{@{}l}{\emph{Sites}}\\
Siting screen & Reference screen, 8,249 usable sites with 26,596 plant positions & Assumption; Supplementary Note~\ref{note:siting} & Strict screen, 1,982 sites with 5,343 positions (strict siting screen, Fig.~\ref{main-fig:levers})\\
Site readiness & Earliest order years of Supplementary Table~\ref{tab:readiness} & Assumption & Every site 3 years earlier or later (sites ready 3 years earlier, later)\\
Plant positions & One to four per usable site, open from the site's earliest order year & Assumption & Cumulative positions open in each region and private wire pool \(\times\)100 or \(\times\)0.5; sites and opening years unchanged (plant positions \(\times\)100, halved; Fig.~\ref{main-fig:levers})\\
\addlinespace
\multicolumn{4}{@{}l}{\emph{Purchase timing and demand}}\\
First-purchase window & Delivery from 1 year before to 1 year after arrival & Assumption & Buyer waits up to 2 or 3 years\\
Lock-in to other supply & 15 years; renewal every 16 years & Assumption & 5, 10, 20 years; no renewal; open renewal (renewal always open)\\
Window closing dates & First-purchase and renewal windows as above & Assumption & Every first-purchase and renewal window closes 2 years later; opening years and renewal cycle unchanged (purchase windows two years longer, Fig.~\ref{main-fig:levers})\\
Unannounced load & Excluded & Assumption & Half, all\\
Operating load & Not re-contracted & Assumption & 5\% a year from 2030 (existing load turnover)\\
Demand eligibility & Lasting load increases at located facilities that can contract with reactors & Assumption & Stricter eligibility (strict eligibility; Supplementary Note~\ref{note:demand}); loads without a balancing authority excluded\\
Segment definition & Price bins of 10\,USD per MWh; at least 0.5\,MW & Assumption & Fixed\\
\addlinespace
\multicolumn{4}{@{}l}{\emph{Manufacturing}}\\
Initial factory output & 12 modules a year & Assumption & Fixed\\
Growth of factory output & 20\% a year & Assumption & 30\%, 40\%; the faster manufacturing ramp of Fig.~\ref{main-fig:levers} combines 40\% with doubled ceilings\\
National ceilings & 1.5, 3, 6 and 12\,GW a year in 2030, 2035, 2040 and 2050, linear in between & Assumption & Doubled, with each growth rate\\
\addlinespace
\multicolumn{4}{@{}l}{\emph{Policy}}\\
Reference ITC & 30\% to 2033, 22.5\% in 2034, 15\% in 2035 & Section 48E\cite{irs48e}; assumed calendar & Extended ITC, none\\
Extended ITC & 30\% to 2050 & Assumption & --\\
PTC & 31.0\,USD per MWh in 2026 dollars (29.0 in 2024 dollars) for 10 years from completion; full value for orders to 2033, 75\% in 2034 and 50\% in 2035 & IRS\cite{irs2026ptc} & Instead of the ITC\\
Loan guarantee & Cost of capital 2 percentage points lower, orders to 2035 & Assumption & With the reference ITC\\
Carbon price & 190\,USD per t CO\(_2\) (2020 dollars), 226.2 in 2024 dollars & EPA\cite{epa2023scc} & Alone or with the reference ITC\\
\end{longtable}
\endgroup
\suppnote{Model formulation}{note:model}

\subsection*{Notation}
Supplementary Table~\ref{tab:symbols} defines the notation used here and in the Methods. We express monetary quantities in 2024 USD and discount cash flows to 2030. Constants that do not change across scenarios appear as numbers rather than as separate symbols. They include six modules per plant, the 20\% fixed share in system learning and the 0.8 multiplier on post-contract prices.

\begingroup\footnotesize\setlength{\tabcolsep}{4pt}
\begin{longtable}{@{}>{\raggedright\arraybackslash}p{0.25\textwidth}>{\raggedright\arraybackslash}p{0.71\textwidth}@{}}
\caption[Symbols]{\textbf{Symbols used in the model formulation.} Brackets give units and reference case values where relevant. FOM, fixed operation and maintenance; ITC, investment tax credit; PTC, production tax credit; USD, United States dollars.}\label{tab:symbols}\\
\toprule
Symbol & Meaning\\
\midrule\endfirsthead
\multicolumn{2}{@{}l}{Supplementary Table~\thetable\ (continued)}\\
\toprule
Symbol & Meaning\\
\midrule\endhead
\bottomrule\endfoot
\multicolumn{2}{@{}l}{\emph{Indices and sets}}\\
\(t\in\mathcal T\) & Order year, 2030--2060\\
\(y\) & Calendar year of a cash flow\\
\(k\in\mathcal K\); \(\mathcal K_g\) & Cost item; items that learn in group \(g\)\\
\(g\) & Learning group: factory or site\\
\(\nu\) & Module number in the national order sequence\\
\(p\) & Plant number in the national order sequence; plant \(p\) comprises modules \(6p-5,\dots,6p\)\\
\(s\in\mathcal S\) & Demand segment\\
\(r\in\mathcal R\) & Delivery region\\
\(w\in\mathcal W\) & Private wire pool\\
\(i\in\mathcal I\) & Plant order option, defined by order year \(t_i\), delivery region \(r_i\) and delivery mode (grid or private wire in pool \(w_i\))\\
\(j\in\mathcal J\) & Contract option linking order option \(i(j)\) to demand segment \(s(j)\)\\
\(e\) & Interval of the piecewise-linear cost approximation\\
\(q\) & Renewal number, \(q=1,2,\dots\)\\
\(\omega\in\Omega\) & First year of a qualifying order window; \(\Omega\) is the set of admissible start years\\
\addlinespace
\multicolumn{2}{@{}l}{\emph{Cost and learning}}\\
\(\chi_k\) & First-plant allocation of item \(k\) [USD per kW]\\
\(\lambda_k\), \(\beta_k\) & Learning rate of item \(k\) and its exponent \(\beta_k=\log_2(1-\lambda_k)\)\\
\(E_g(\nu)\) & Cumulative experience in group \(g\) at module \(\nu\)\\
\(\kappa_g\) & Normalization factor of group \(g\)\\
\(C_\nu\) & Construction cost of module \(\nu\) [USD per kW]\\
\(C_{\mathrm{fixed}}\) & Combined allocation of the items that do not learn, which forms the long-run cost floor [USD per kW]\\
\(\bar C_p\), \(\bar C_{k,p}\) & New-plant cost of plant \(p\) and the contribution of item \(k\) to it [USD per kW]; \(\bar C_1\) is the first-plant cost\\
\(\mathcal L_{\mathrm{forward}}\), \(\mathcal L_{\mathrm{average}}\) & Whole-plant forward and average learning rates\\
\(\lambda^{\mathrm{sys}}\), \(\beta^{\mathrm{sys}}\) & System learning rate (10\%, 15\% or 20\%) and its exponent\\
\(\xi\) & External experience expressed as a multiple of domestic orders [0]\\
\(G(N)\), \(\widetilde G(N)\) & Exact cumulative construction cost of the first \(N\) modules and its piecewise-linear approximation [USD]\\
\(\hat N_e\), \(\sigma_e\) & Upper breakpoint [modules] and slope [USD per module] of cost interval \(e\)\\
\addlinespace
\multicolumn{2}{@{}l}{\emph{Demand, sites and timing}}\\
\(D_s\), \(D_{sw}\) & Candidate load of segment \(s\) and the part reachable within private wire pool \(w\) [average MW]\\
\(a_s\) & Arrival year of segment \(s\)\\
\(\mathcal Y_s\) & Years in which reactor delivery to segment \(s\) may begin\\
\(H^{\mathrm{early}}\), \(H^{\mathrm{wait}}\) & Length of the initial purchase window before and after arrival [1 year each]\\
\(H^{\mathrm{ext}}\) & Extension of each purchase window's closing year [0]\\
\(H^{\mathrm{lock}}\), \(H^{\mathrm{cyc}}\) & Commitment to alternative supply [15 years] and renewal cycle, \(H^{\mathrm{wait}}+H^{\mathrm{lock}}\) [16 years]\\
\(H^{\mathrm{build}}\), \(H^{\mathrm{life}}\), \(H^{\mathrm{ctr}}\) & Construction period [5 years], operating life [30 years] and reactor contract [20 years]\\
\(H^{\mathrm{ic}}_i\) & Interconnection lead time for the region and delivery mode of option \(i\) [years]\\
\(H^{\mathrm{q}}\) & Required duration of a qualifying order window [5 or 10 years]\\
\(y^{\mathrm{op}}_i\), \(y^{\mathrm{del}}_i\), \(y^{\mathrm{ret}}_i\) & Completion year, first delivery year and retirement year of option \(i\)\\
\(Z^{\mathrm{reg}}_{rt}\), \(Z^{\mathrm{pool}}_{wt}\) & Plant positions available for orders by year \(t\) in delivery region \(r\) and private wire pool \(w\)\\
\(Q^{\mathrm{mod}}\) & Module capacity [77\,MW]\\
\(\eta\) & Availability [0.93]\\
\(Q^{\mathrm{avg}}\) & Average output of one plant, \(6Q^{\mathrm{mod}}\eta\) [429.7\,MW]\\
\(\bar n_t\) & Maximum manufacturing output in year \(t\) [modules]\\
\(\gamma\) & Annual growth of factory output [0.2]\\
\(Q^{\mathrm{cap}}_t\) & National ceiling on annual orders [MW per year]\\
\(\varphi_j\) & Fraction of generated electricity delivered under contract \(j\) [1]\\
\(\mu^{\mathrm{min}}\), \(\mu^{\mathrm{merch}}\) & Minimum fraction of available output sold [0.2] and maximum merchant share of sold output [0.2]\\
\addlinespace
\multicolumn{2}{@{}l}{\emph{Prices and finance}}\\
\(\pi^{\mathrm{grid}}_{sy}\) & Grid electricity price of segment \(s\), comprising wholesale electricity, delivery charge and capacity value [USD per MWh]\\
\(\pi^{\mathrm{wh}}_{sy}\) & Wholesale price including capacity value but excluding the delivery charge [USD per MWh]\\
\(\pi^{\mathrm{clean}}_s\) & Clean energy value [15 for clean energy buyers, 0 otherwise; USD per MWh]\\
\(\pi^{\mathrm{alt}}\), \(y^{\mathrm{alt}}\) & Price premium of competing clean supply over grid electricity [25\,USD per MWh] and the first year it is available [2034]\\
\(\varepsilon^{\mathrm{grid}}\), \(\varepsilon^{\mathrm{alt}}\) & Emissions intensity of grid and competing clean supply [0.35 and 0.05\,t CO\(_2\) per MWh]\\
\(\tau\) & Carbon price [USD per t CO\(_2\)]\\
\(\pi^{0}_{sy}\) & Baseline price of segment \(s\) [USD per MWh]\\
\(\Delta\) & Additional revenue [USD per MWh]\\
\(\pi^{\mathrm{ctr}}_{sy}\), \(\pi^{\mathrm{post}}_{sy}\) & Reactor contract and post-contract electricity prices [USD per MWh]\\
\(\pi_{jy}\), \(C^{\mathrm{sb}}_{jy}\) & Electricity price received and standby charge paid under contract option \(j\) in year \(y\)\\
\(m_{jy}\) & Operating margin of contract option \(j\) in year \(y\) [USD per MWh of contracted load]\\
\(\pi^{\mathrm{PTC}}_{ty}\) & Production tax credit in year \(y\) for a plant ordered in \(t\) [USD per MWh]\\
\(\rho_0\), \(\rho_t\) & Base real discount rate [0.07] and cost of capital for orders in year \(t\)\\
\(\iota_t\) & ITC rate for orders in year \(t\)\\
\(C^{\mathrm{var}}\) & Variable operation, maintenance and fuel cost [14.5\,USD per MWh]\\
\(C^{\mathrm{del}}_i\) & Delivery cost [8.0 grid, 2.0 private wire; USD per MWh]\\
\(\delta_i\) & Delivery mode indicator of option \(i\) (1 for grid, 0 for private wire)\\
\(C^{\mathrm{FOM}}\), \(C^{\mathrm{con}}_i\) & Fixed operation and maintenance [USD per kW-year] and connection cost [USD per kW]\\
\(C^{\mathrm{sb}}\) & Standby reserve charge [USD per contracted kW-year]\\
\(A_j\) & Discounted lifetime contribution per average MW contracted through option \(j\) [USD per MW]\\
\(B_i\) & Discounted lifetime contribution per average MW of merchant output under option \(i\) [USD per MW]\\
\(F_i\) & Discounted fixed expenditure per plant for order option \(i\) [USD]\\
\(\alpha_t\) & Capital cost factor for orders in year \(t\), which includes construction period discounting and the ITC\\
\(V_t\) & Discounted lifetime value of the annual batch ordered in year \(t\) [USD]\\
\addlinespace
\multicolumn{2}{@{}l}{\emph{Decision variables}}\\
\(n_i\) & Plants ordered under option \(i\) (nonnegative integer)\\
\(N_t\) & Cumulative modules ordered by the end of year \(t\)\\
\(X_j\) & Contracted load [average MW]\\
\(U_i\) & Merchant output [average MW]\\
\(\theta_{te}\), \(\zeta_{te}\) & Modules allocated to cost interval \(e\) in year \(t\) and the binary ordering indicator of that interval\\
\(\psi_\omega\) & Binary indicator that selects the qualifying window starting in year \(\omega\)\\
\addlinespace
\multicolumn{2}{@{}l}{\emph{Minimum-support analysis}}\\
\(t^{\mathrm{sup}}\) & Last order year covered by flexible early support [2035 or 2040]\\
\(M_t\) & Support paid to the batch ordered in year \(t\le t^{\mathrm{sup}}\) [USD]\\
\(M^{\mathrm{net}}\), \(M^{\mathrm{gross}}\) & Minimum net support and minimum gross support without recovery [USD]\\
\(V^{-}_t\) & Value deficit of the batch ordered in year \(t>t^{\mathrm{sup}}\) [USD]\\
\end{longtable}
\endgroup

\subsection*{Construction cost and learning}
For the component-level construction cost in Methods equation~\eqref{main-eq:component}, the normalization factors and mean new-plant cost are
\begin{equation}
\kappa_g=\frac{\sum_{k\in\mathcal K_g}\chi_k}{\tfrac16\sum_{\nu=1}^{6}\sum_{k\in\mathcal K_g}\chi_k E_g(\nu)^{\beta_k}},\qquad
\bar C_p=\frac16\sum_{\nu=6p-5}^{6p}C_\nu.\label{eq:kappa}
\end{equation}
These factors make each learning group's average contribution to the first plant equal to its allocated cost. Factory experience is \(E_{\mathrm{factory}}(\nu)=\nu\), whereas site experience in the reference case is \(E_{\mathrm{site}}(\nu)=\lceil\nu/6\rceil\). In two alternative cases, we measure site experience by \(\nu\) (per-module learning) or fix it at 1 (no transfer between plants). The per-site version of two-group learning (16\%/5\%; Supplementary Note~\ref{note:metrics}) caps site experience at \(\min\{4,\lceil\nu/6\rceil\}\), because one site holds at most four plants. Methods equation~\eqref{main-eq:weighted} expresses the resulting whole-plant forward rate as the cost-weighted average of item reductions over all items with positive cost. Under system learning, Methods equation~\eqref{main-eq:system} replaces equation~\eqref{main-eq:component}. The two-group representation instead assumes that all costs can learn. It applies a 16\% rate to factory items and a 5\% rate to all remaining items and normalizes both groups with equation~\eqref{eq:kappa}. When contingencies scale with cost, we remove the four contingency accounts from \(C_{\mathrm{fixed}}\) and multiply the remaining costs by the ratio of first-plant cost to first-plant cost excluding contingencies. The broader-coverage case applies the same treatment of contingencies and also moves accounts 31, 32 and 36, together with the project-specific part of account 35, into the site learning group at a rate of 3\%.

The exact cumulative construction cost of the first \(N\) modules is \(G(N)=1000\,Q^{\mathrm{mod}}\sum_{\nu=1}^{N}C_\nu\), which becomes \(G((1+\xi)N)/(1+\xi)\) with external experience. For the optimization, we approximate this cost by a piecewise-linear function \(\widetilde G\) whose breakpoints \(\hat N_e\) fall at whole numbers of plants. We place a breakpoint at every plant through plant 20 and let later intervals initially widen by a factor of 1.25. We then refine the breakpoints until the approximation differs from exact cumulative cost by less than 0.01\% and from every single-plant increment by less than 0.5\%. With \(\hat N_0=0\) and interval slopes \(\sigma_e=[G(\hat N_e)-G(\hat N_{e-1})]/(\hat N_e-\hat N_{e-1})\), the piecewise-linear formulation reads
\begin{equation}
\begin{aligned}
N_t&=\sum_e\theta_{te}, & \widetilde G(N_t)&=\sum_e\sigma_e\theta_{te},\\
0\le\theta_{te}&\le \hat N_e-\hat N_{e-1}, & \theta_{te}&\ge(\hat N_e-\hat N_{e-1})\,\zeta_{te},\\
\theta_{t,e+1}&\le(\hat N_{e+1}-\hat N_e)\,\zeta_{te}, & \theta_{te}&\ge\theta_{t-1,e},\quad \zeta_{te}\ge\zeta_{t-1,e}.
\end{aligned}\label{eq:pwl}
\end{equation}
The binary indicators make the model fill the intervals in order, so it cannot draw on cheaper later intervals before the earlier ones are full. The last two conditions keep cumulative module orders consistent from one year to the next.

\subsection*{Purchase windows and delivery}
In general form, Methods equation~\eqref{main-eq:windows} reads
\begin{equation}
\begin{aligned}
\mathcal Y_s={}&\{a_s-H^{\mathrm{early}},\dots,a_s+H^{\mathrm{wait}}+H^{\mathrm{ext}}\}\\
&\cup\bigcup_{q\ge1}\{a_s+qH^{\mathrm{cyc}},\dots,a_s+qH^{\mathrm{cyc}}+H^{\mathrm{wait}}+H^{\mathrm{ext}}\}.
\end{aligned}\label{eq:windows-si}
\end{equation}
The first set is the initial purchase window, and each later set is a renewal window that follows a 15-year commitment to alternative supply. When renewal is always open, every year from \(a_s+H^{\mathrm{cyc}}\) onward is eligible. In the longer-window case, \(H^{\mathrm{ext}}=2\) moves the end of every initial and renewal window but leaves opening dates and the renewal cycle unchanged. A plant ordered under option \(i\) in year \(t_i\) completes construction in \(y^{\mathrm{op}}_i=t_i+H^{\mathrm{build}}\), begins delivery in \(y^{\mathrm{del}}_i=t_i+\max(H^{\mathrm{build}},\lceil H^{\mathrm{ic}}_i\rceil)\) and retires in \(y^{\mathrm{ret}}_i=y^{\mathrm{op}}_i+H^{\mathrm{life}}\). Contract option \(j\) is feasible when \(y^{\mathrm{del}}_{i(j)}\in\mathcal Y_{s(j)}\) and segment \(s(j)\) is reachable from the selected delivery region or private wire pool. Such a contract starts in \(\max(y^{\mathrm{del}}_{i(j)},a_{s(j)})\) and runs for up to \(H^{\mathrm{ctr}}\) years, or until the plant retires if that comes first.

\subsection*{Physical constraints}
Annual orders, factory output and cumulative module orders follow Methods equation~\eqref{main-eq:manufacturing}. In its general form, the growth factor 1.2 becomes \(1+\gamma\) and \(Q^{\mathrm{mod}}\) replaces 77\,MW. We set the factory growth rate \(\gamma\) to 0.2 in the reference case and to 0.3 or 0.4 in the faster ramps. Output allocation, sales, demand and plant positions follow Methods equation~\eqref{main-eq:physical}. Its general form writes the minimum sold share 0.2 as \(\mu^{\mathrm{min}}\) and the merchant limit as \((1-\mu^{\mathrm{merch}})\,U_i\le\mu^{\mathrm{merch}}\sum_{j:i(j)=i}X_j/\varphi_j\), with \(\mu^{\mathrm{min}}=\mu^{\mathrm{merch}}=0.2\) in the reference case.

\subsection*{Prices and value}
Methods equation~\eqref{main-eq:baseline} gives the baseline price \(\pi^0_{sy}\), and the contract price is \(\pi^{\mathrm{ctr}}_{sy}=\pi^0_{sy}+\Delta\). The post-contract price is
\begin{equation}
\pi^{\mathrm{post}}_{sy}=0.8\left[\pi^{\mathrm{wh}}_{sy}+\min\{\tau\varepsilon^{\mathrm{grid}},\,\pi^{\mathrm{alt}}+\tau\varepsilon^{\mathrm{alt}}\}\right].\label{eq:price}
\end{equation}
Before competing clean supply becomes available in \(y^{\mathrm{alt}}\), we replace the minimum in \(\pi^{\mathrm{post}}_{sy}\) with \(\tau\varepsilon^{\mathrm{grid}}\). Post-contract sales earn neither the clean energy value nor additional revenue, and merchant generation earns the load-weighted post-contract price of its region. The capital cost factor is Methods equation~\eqref{main-eq:capital} with \(H^{\mathrm{build}}=5\) construction years. For a contract option \(j\), the discounted lifetime contribution \(A_j\) follows Methods equation~\eqref{main-eq:contribution} with \(i=i(j)\), \(s=s(j)\) and \(t=t_i\), and the margin is
\begin{equation}
m_{jy}=\begin{cases}\pi_{jy}+\left(\pi^{\mathrm{PTC}}_{ty}-C^{\mathrm{var}}-C^{\mathrm{del}}_i\right)/\varphi_j, & y\ge a_s,\\
\delta_i\left(\pi^{\mathrm{post}}_{sy}+\pi^{\mathrm{PTC}}_{ty}-C^{\mathrm{var}}\right)/\varphi_j, & y<a_s.\end{cases}\label{eq:A}
\end{equation}
In contract years, \(\pi_{jy}=\pi^{\mathrm{ctr}}_{sy}\) and \(C^{\mathrm{sb}}_{jy}=C^{\mathrm{sb}}\), and in all other years \(\pi_{jy}=\pi^{\mathrm{post}}_{sy}\) and \(C^{\mathrm{sb}}_{jy}=0\). The second branch applies when a plant can deliver before its buyer arrives, which the initial purchase window allows up to \(H^{\mathrm{early}}\) years ahead. In those years, a grid-connected plant sells at the post-contract price at the plant bus and pays no delivery charge. A private wire plant has no other customer, so it stays idle until the buyer arrives. Until then it earns no electricity revenue or production tax credit, but its fixed operation and maintenance remain in \(F_i\). The merchant contribution \(B_i\) uses the same discounted sum from \(y^{\mathrm{del}}_i\) onward, with the region's load-weighted post-contract price in place of \(\pi_{jy}\) and with \(\varphi_j=1\). Merchant electricity is sold at the plant bus, so \(B_i\) excludes delivery costs and standby charges. The fixed expenditure \(F_i\) comprises connection costs paid during construction and fixed operation and maintenance paid from completion until retirement. The annual-batch value \(V_t\) then follows Methods equation~\eqref{main-eq:npv}.

\subsection*{Coordinated deployment and sequential entry}
Under coordinated deployment, the model chooses plant orders, contracts and merchant output together to maximize \(\sum_tV_t\) subject to equation~\eqref{eq:pwl} and Methods equations~\eqref{main-eq:manufacturing} and~\eqref{main-eq:physical}. Earnings from later, lower-cost batches can then offset losses on earlier investments. Sequential entry instead proceeds year by year, and in each year \(t\) the model fixes previous orders and contracts and considers adding one plant at a time. After each addition, it reoptimizes that year's contracted and merchant sales and keeps the plant only if the annual-batch value \(V_t\) does not decrease. Learning from previously accepted orders still lowers the construction costs of later batches, but no plant's order decision accounts for those future learning benefits. A coordinated plan meets the entry criterion when \(\sum_tV_t\) exceeds 20 million USD, whereas sequential entry meets it once at least one plant order is accepted.

\subsection*{Minimum-support analysis}
The minimum-support formulation replaces project-specific policies (the ITC, PTC or loan guarantee) with flexible early support \(M_t\) for batches ordered up to and including \(t^{\mathrm{sup}}\). Additional revenue and any carbon price stay in effect after this support ends. The qualifying period of \(H^{\mathrm{q}}\) consecutive years must begin after the support deadline and end within the order horizon, which gives the admissible start years \(\Omega=\{\omega:\omega>t^{\mathrm{sup}},\ \omega+H^{\mathrm{q}}-1\le2060\}\). Methods equation~\eqref{main-eq:continuity} gives the continuity conditions, and the five- and ten-year continuity tests differ only in \(H^{\mathrm{q}}\). We solve the problem in two stages and first minimize the total deficit of batches ordered after support expires, \(\sum_{t>t^{\mathrm{sup}}}V^-_t\), using \(V^-_t\ge\max\{0,-V_t\}\) in place of the final constraint. We then maximize total plan value \(\sum_tV_t\) at the minimum achievable deficit, which is zero for every reported path. Minimum net support follows Methods equation~\eqref{main-eq:support}, and gross support without recovery is
\begin{equation}
M^{\mathrm{gross}}=\min\sum_{t\le t^{\mathrm{sup}}}M_t\quad\text{with } M_t\ge\max\{0,-V_t\}.\label{eq:support-si}
\end{equation}
Net support offsets early losses against the positive values of later batches in the same plan. Gross support without recovery instead covers the losses of each supported batch and credits none of the later gains. We calculate \(M^{\mathrm{gross}}\) in a separate optimization under the same constraints, and its deployment path may differ.
\suppnote{Supplementary results}{note:results}

\subsection*{Coordinated deployment and sequential entry by policy}
Supplementary Table~\ref{tab:perspectives} and Extended Data Fig.~\ref{main-ed:perspectives}a give the additional revenue that first orders require under coordinated deployment and sequential entry for each policy. With mid-range first-plant cost and component learning, coordination lowers the entry level by 1.2--10.5\,USD per MWh across policies, including 2.3\,USD per MWh under the reference ITC. Under sequential entry, extending the ITC brings no improvement over the reference schedule (86.7--87.9\,USD per MWh in both cases) because the first batch receives the same 30\% credit and later credits do not enter its decision. A coordinated planner, however, values the credits that later batches receive, so the extension lowers its entry level by 4.7\,USD per MWh. Coordination matters more with low first-plant cost and 20\% system learning, where it lowers the entry level by 18.8 to 52.7\,USD per MWh. Under those assumptions and carbon pricing, a coordinated plan is viable at buyers' baseline prices, whereas sequential entry still needs 52.7\,USD per MWh of additional revenue. The two backgrounds differ in both first-plant cost and learning, so the difference in coordination value cannot be attributed to learning alone.

\begin{table}[htbp]
\centering\footnotesize\setlength{\tabcolsep}{3pt}
\caption[Additional revenue needed for first orders under coordinated deployment and sequential entry]{\textbf{Additional revenue required for first orders under coordinated deployment and sequential entry.} Each interval (USD per MWh) runs from the last revenue level at which the entry criterion was not met to the first level at which it was met, and 0 indicates entry without additional revenue. Coord., coordinated deployment; Seq., sequential entry; Diff., difference between the upper bounds; ITC, investment tax credit; PTC, production tax credit; USD, United States dollars.}\label{tab:perspectives}
\begin{tabular}{@{}lrrrrrr@{}}
\toprule
 & \multicolumn{3}{c}{Mid-range cost, component learning} & \multicolumn{3}{c}{Low cost, 20\% system learning}\\
\cmidrule(lr){2-4}\cmidrule(lr){5-7}
Policy & Coord. & Seq. & Diff. & Coord. & Seq. & Diff.\\
\midrule
No support & 113.7--114.8 & 124.2--125.4 & 10.5 & 32.8--34.0 & 85.5--86.7 & 52.7\\
Reference ITC & 84.4--85.5 & 86.7--87.9 & 2.3 & 29.3--30.5 & 58.6--59.8 & 29.3\\
Extended ITC & 79.7--80.9 & 86.7--87.9 & 7.0 & 19.9--21.1 & 58.6--59.8 & 38.7\\
PTC & 99.6--100.8 & 104.3--105.5 & 4.7 & 28.1--29.3 & 66.8--68.0 & 38.7\\
Carbon price & 83.2--84.4 & 90.2--91.4 & 7.0 & 0 & 51.6--52.7 & 52.7\\
ITC and carbon price & 55.1--56.3 & 59.8--60.9 & 4.7 & 0 & 31.6--32.8 & 32.8\\
ITC and loan guarantee & 59.8--60.9 & 60.9--62.1 & 1.2 & 19.9--21.1 & 38.7--39.8 & 18.8\\
\bottomrule
\end{tabular}
\end{table}

With low first-plant costs and 20\% system learning, a carbon price alone produces orders at baseline prices, which no policy does under component learning. Its reach is limited because we let competing clean electricity cap the cost of buyers' alternative supply from 2034. A delay in competing clean supply to 2040 or 2045 lowers the entry level only when a carbon price applies (Extended Data Fig.~\ref{main-ed:perspectives}b). The carbon price raises the grid price more than the price of competing clean supply, so a later cap lets the carbon price act on baseline prices for longer. Across first-plant costs and learning representations (Extended Data Fig.~\ref{main-ed:heatmap}), high-end component rates and a learning first-plant premium give the same entry level as each other except with high first-plant cost, where they differ by one bisection step (131.3 and 132.4\,USD per MWh).

\subsection*{Orders near the entry level}
At the entry level of 85.5\,USD per MWh, the plan with mid-range first-plant cost, component learning and the reference ITC orders six plants (2.8\,GW) in 2030--2033. At 105.5\,USD per MWh, the plan fills factory capacity in every year through 2034. It orders two plants a year in 2030--2032, three in 2033 and four in 2034, or 13 in total. The 2034 batch qualifies for a 22.5\% credit, but ordering stops in 2035 when the credit falls to 15\%. At 150\,USD per MWh, the 187 plants serve 80.3\,GW of average electricity demand (86.5\% of candidate load), and their capacity-weighted mean order year is 2044.6. Across the revenue ladder of Extended Data Fig.~\ref{main-ed:paths}, all plans coincide in 2030--2031. The five plans from 105.5\,USD per MWh upward remain identical through 2034, and the four plans from 115.5\,USD per MWh upward remain identical through 2035. Each of these four plans orders 17 plants by 2035, so 7.9\,GW is in operation by 2040. The plans at 135.5 and 150\,USD per MWh differ by at most one plant through 2043.

The last plant costs 9,683\,USD per kW in the 13-plant plan and 9,028\,USD per kW in the 187-plant plan, or 8.9\% and 15.0\% below first-plant cost. In the larger plan, the plant ordered in 2038 already costs 9,547\,USD per kW, which is 10.2\% below first-plant cost. The 166 plants ordered after 2038 contribute about a third of the total reduction. Deployment responds more strongly to additional revenue with low first-plant cost and 20\% system learning. Under that alternative background, the plan orders 39 plants (18.0\,GW) at its entry level of 30.5\,USD per MWh and 186 plants (85.9\,GW) at 50.5\,USD per MWh. Orders rise to 204 plants (94.2\,GW) at 75\,USD per MWh and 223 plants (103.0\,GW) at 150\,USD per MWh, and this last plan serves 88.5\,GW of average load.

\subsection*{Public support by policy}
Supplementary Table~\ref{tab:fiscal} reports plant orders and the present value of public credit payments at the revenue level of Fig.~\ref{main-fig:policy}a (105.5\,USD per MWh) and at 150\,USD per MWh. It covers the four policies in Fig.~\ref{main-fig:policy}a and the reference ITC combined with carbon pricing. We count only direct credit payments as public support and model carbon pricing as raising the cost of alternative electricity supply without government expenditure. At 105.5\,USD per MWh, the extended ITC raises total credit spending from 10.22 to 59.56 billion USD. Orders rise from 13 to 136 plants at the same time, so spending per GW ordered falls from 1.70 to 0.95 billion USD. When the reference ITC is combined with carbon pricing, orders remain unchanged at 170 plants, but the ITC adds 11.58 billion USD in credits for projects ordered before it expires. At 150\,USD per MWh, the reference ITC does not raise orders above the 187 plants obtained without support.

\begin{table}[htbp]
\centering\footnotesize\setlength{\tabcolsep}{3pt}
\caption[Orders and public support at fixed additional revenue by policy]{\textbf{Plant orders and public support under alternative policies at fixed additional revenue.} All cases assume mid-range first-plant cost, component learning and coordinated deployment. Support is the present value in 2030 of public tax credit payments in billions of 2024 USD, and ``Per GW'' divides this amount by ordered capacity. ITC, investment tax credit; USD, United States dollars.}\label{tab:fiscal}
\begin{tabular}{@{}lrrrrrrrr@{}}
\toprule
 & \multicolumn{4}{c}{105.5\,USD per MWh} & \multicolumn{4}{c}{150\,USD per MWh}\\
\cmidrule(lr){2-5}\cmidrule(lr){6-9}
Policy & Plants & GW & Support & Per GW & Plants & GW & Support & Per GW\\
\midrule
No support & 0 & 0.0 & 0.00 & -- & 187 & 86.4 & 0.00 & 0.00\\
Reference ITC & 13 & 6.0 & 10.22 & 1.70 & 187 & 86.4 & 11.58 & 0.13\\
Extended ITC & 136 & 62.8 & 59.56 & 0.95 & 193 & 89.2 & 69.33 & 0.78\\
Carbon price & 170 & 78.5 & 0.00 & 0.00 & 197 & 91.0 & 0.00 & 0.00\\
ITC and carbon price & 170 & 78.5 & 11.58 & 0.15 & 198 & 91.5 & 11.58 & 0.13\\
\bottomrule
\end{tabular}
\end{table}

\subsection*{Single changes at fixed additional revenue}
Supplementary Table~\ref{tab:single} gives the plant orders behind Fig.~\ref{main-fig:levers} and shows how many of them are placed before 2035. Of the single changes, only the faster manufacturing ramp raises early orders above the reference total of 13 plants. It permits 17 such orders at 105.5\,USD per MWh and 19 at 150\,USD per MWh. At 150\,USD per MWh, a doubled national ceiling with 30--40\% factory growth brings orders forward by 2.8--3.4 years and adds one or two plants. Near the component learning entry level, 30\% or 40\% growth adds three or four plants to the 13-plant plan under either ceiling (Extended Data Fig.~\ref{main-ed:manufacturing}). In contrast, the strict siting screen reduces early orders to seven plants at 105.5\,USD per MWh, and a three-year delay in site readiness reduces them to three. At 150\,USD per MWh, however, both sensitivities give overall order totals close to the reference plan. Halving the plant positions or increasing them 100-fold changes orders by at most one plant at either revenue level.

\begin{table}[htbp]
\centering\footnotesize\setlength{\tabcolsep}{3pt}
\caption[Orders under single changes to the reference plan]{\textbf{Plant orders under single-factor changes to the reference plan.} Assumptions are mid-range first-plant cost, component learning and the reference ITC unless the stated change replaces them. ``Plants'' counts orders placed in 2030--2060, GW gives ordered capacity and ``Pre-2035'' counts orders placed before 2035. ITC, investment tax credit; USD, United States dollars. \(^{\dagger}\)The solver reached its time limit, and Supplementary Table~\ref{tab:status} lists the final gaps.}\label{tab:single}
\begin{tabular}{@{}lrrrrrr@{}}
\toprule
 & \multicolumn{3}{c}{105.5\,USD per MWh} & \multicolumn{3}{c}{150\,USD per MWh}\\
\cmidrule(lr){2-4}\cmidrule(lr){5-7}
Change & Plants & GW & Pre-2035 & Plants & GW & Pre-2035\\
\midrule
Reference plan & 13 & 6.0 & 13 & 187\(^{\dagger}\) & 86.4 & 13\\
\addlinespace
\multicolumn{7}{@{}l}{\emph{Demand and land}}\\
Half of unannounced load & 13 & 6.0 & 13 & 230\(^{\dagger}\) & 106.3 & 13\\
All unannounced load & 13 & 6.0 & 13 & 286\(^{\dagger}\) & 132.1 & 13\\
Renewal always open & 15 & 6.9 & 13 & 204\(^{\dagger}\) & 94.2 & 13\\
Purchase windows two years longer & 14 & 6.5 & 13 & 199\(^{\dagger}\) & 91.9 & 13\\
Plant positions \(\times\)100 & 13 & 6.0 & 13 & 187\(^{\dagger}\) & 86.4 & 13\\
Plant positions halved & 13 & 6.0 & 13 & 186\(^{\dagger}\) & 85.9 & 13\\
\addlinespace
\multicolumn{7}{@{}l}{\emph{Timing and supply}}\\
Strict siting screen & 7 & 3.2 & 7 & 185\(^{\dagger}\) & 85.5 & 7\\
Sites ready three years later & 3 & 1.4 & 3 & 187\(^{\dagger}\) & 86.4 & 7\\
Faster manufacturing ramp & 17 & 7.9 & 17 & 188\(^{\dagger}\) & 86.9 & 19\\
\addlinespace
\multicolumn{7}{@{}l}{\emph{Learning}}\\
Faster learning & 80\(^{\dagger}\) & 37.0 & 13 & 193\(^{\dagger}\) & 89.2 & 13\\
Broader learning coverage & 39 & 18.0 & 13 & 192\(^{\dagger}\) & 88.7 & 13\\
\addlinespace
\multicolumn{7}{@{}l}{\emph{Policy}}\\
No support & 0 & 0.0 & 0 & 187\(^{\dagger}\) & 86.4 & 13\\
Extended ITC & 136 & 62.8 & 13 & 193\(^{\dagger}\) & 89.2 & 13\\
Carbon price instead of ITC & 170\(^{\dagger}\) & 78.5 & 13 & 197\(^{\dagger}\) & 91.0 & 13\\
ITC and carbon price & 170\(^{\dagger}\) & 78.5 & 13 & 198\(^{\dagger}\) & 91.5 & 13\\
\bottomrule
\end{tabular}
\end{table}

\subsection*{Minimum-support paths}
Supplementary Table~\ref{tab:support} summarizes the four minimum-support paths shown in Fig.~\ref{main-fig:policy}c. Three of them use additional revenue 5\,USD per MWh above the upper bound of their continuity thresholds. The high-cost path instead uses 80.0\,USD per MWh, which is 6.2\,USD per MWh above its upper bound of 73.8\,USD per MWh. In the three paths with support ending in 2035, all supported orders are placed by that year. By then, each low-cost path has ordered eight plants and the high-cost path 14. Orders then pause until renewal demand opens and resume in 2039 for the high-cost path and in 2041 for both low-cost paths. Each path meets the five-year continuity requirement from that point. Despite spare factory capacity, orders later fall below two plants per year in 2046 for the low-cost paths and in 2051 for the high-cost path. In the low-cost paths, 10.6--12.4\,GW of renewal load remains open in each year of 2046--2049, yet one more plant, whether connected to the grid or by private wire, would have negative lifetime value in each of these years. In the high-cost path, the renewal load not yet served falls to 0.3--1.0\,GW a year in 2051--2054, and orders resume with the next renewals in 2055. When support extends to 2040, the first qualifying five-year window ends in 2060, so we cannot assess whether orders persist beyond the model horizon. When the required window grows from five to ten consecutive years, minimum net support rises by 10.0--10.2\% under 20\% system learning and by 11.5--11.7\% under 15\% system learning. These ranges use unrounded interval bounds and may differ slightly from values calculated from the displayed numbers. Gross support without recovery exceeds net support in every case because net support credits the positive values of later batches against early losses. The gap is largest with high first-plant cost (11.16--11.27 versus 4.42--4.57 billion USD).

\begin{table}[htbp]
\centering\footnotesize\setlength{\tabcolsep}{3pt}
\caption[Minimum-support paths]{\textbf{Minimum-support deployment paths.} Each path combines low or high first-plant cost with system learning, and flexible early support covers batches ordered up to and including the stated year. Continuity requires at least two plant orders per year over five consecutive years after support expires, and every batch ordered after support expires must have nonnegative lifetime value. Additional revenue is in USD per MWh. Support is in billions of 2024 USD at present value in 2030, and each interval spans the solver bound and the best feasible plan. Ten-year continuity was calculated only for the two low-cost paths that end support in 2035, and -- marks the cases not calculated. ``Window'' is the first qualifying period, and ``Lapse'' is the first later year with fewer than two orders. In the Lapse column, -- indicates no observed decline before 2060. USD, United States dollars.}\label{tab:support}
\begin{tabular}{@{}lrrrrrrr@{}}
\toprule
First-plant cost, learning, & Additional & \multicolumn{2}{c}{Net support} & Without & Plants & Window & Lapse\\
\cmidrule(lr){3-4}
support end & revenue & Five years & Ten years & recovery & & &\\
\midrule
Low, 20\%, 2035 & 29.6 & 3.99--4.00 & 4.39--4.41 & 4.61--4.65 & 33 & 2041--2045 & 2046\\
Low, 15\%, 2035 & 40.2 & 3.51--3.52 & 3.91--3.93 & 4.12--4.13 & 33 & 2041--2045 & 2046\\
High, 20\%, 2035 & 80.0 & 4.42--4.57 & -- & 11.16--11.27 & 142 & 2039--2043 & 2051\\
Low, 20\%, 2040 & 21.4 & 8.63--8.65 & -- & 8.69--8.71 & 42 & 2056--2060 & --\\
\bottomrule
\end{tabular}
\end{table}

\subsection*{Unannounced demand}
The reference candidate load includes only announced projects, so no new load arrives after 2041. To test later demand growth, we add half or all of the unannounced load and treat it with the same persistence rule and segmentation as announced load (Methods and Supplementary Note~\ref{note:demand}). Candidate load then rises from 92.8 to 119.8 or 146.8\,GW, and new load stays open to first contracts until 2046.

Under component learning, the added load changes neither the entry level (Fig.~\ref{main-fig:learning}d) nor the plan at 105.5\,USD per MWh, which still orders 13 plants before 2035. At 150\,USD per MWh, the plans order 230 and 286 plants instead of 187, and the last plant costs 15.5\% and 15.9\% less than the first, compared with 15.0\% in the reference plan (Supplementary Table~\ref{tab:single} and Fig.~\ref{main-fig:levers}). With all unannounced load, every continuity threshold we searched stays in its reference interval. These intervals are 108.98--110.16\,USD per MWh under component learning and 39.84--41.02, 23.44--24.61 and 72.66--73.83\,USD per MWh under 20\% system learning with mid-range, low and high first-plant costs. With half of this load, the search intervals contain the same values.

Supplementary Table~\ref{tab:unannounced} repeats the four minimum-support paths with the added load and unchanged additional revenue. With half of the unannounced load, the two low-cost paths still fall below two orders a year in 2045. The high-cost path instead keeps ordering at least two plants a year until 2058, and its net support falls from 4.42--4.57 to 0.98--1.48 billion USD. With all of the unannounced load, orders continue until 2057 in the 15\% path and until 2059 in the high-cost path, which then needs no net support. The 20\% path drops to one order in 2048 and resumes in 2053, and the path with support through 2040 does not change. The added orders lower the cost of later plants. After the orders placed by 2048, the next plant in the 15\% path costs 55.7\% less than the first, compared with 49.5\% in the reference path, and the announced load it serves at renewal in 2046--2052 rises from 0.8 to 9.5\,GW. All eight solves stopped at the time limit, six of them with relative gaps of 2.5--34\% (Supplementary Table~\ref{tab:status}). Net support is therefore given as the interval between the solver bound and the best plan found, and the orders are those of the best plan found.

\begin{table}[htbp]
\centering\footnotesize\setlength{\tabcolsep}{3pt}
\caption[Minimum-support paths with unannounced load]{\textbf{Minimum-support paths with unannounced load added.} Each path repeats one in Supplementary Table~\ref{tab:support} with none, half or all of the unannounced load and the same additional revenue, in USD per MWh. Support is in billions of 2024 USD at present value in 2030 for the five-year requirement, and each interval spans the solver bound and the best feasible plan. ``Window'' is the first qualifying period, and ``Lapse'' is the first later year with fewer than two orders. In the Lapse column, -- indicates no observed decline before 2060, and lapses in 2058--2060 may reflect the finite model horizon. USD, United States dollars.}\label{tab:unannounced}
\begin{tabular}{@{}llrrrrrr@{}}
\toprule
First-plant cost, learning, & Unannounced & Additional & Net & Without & Plants & Window & Lapse\\
support end & load & revenue & support & recovery & & &\\
\midrule
Low, 20\%, 2035 & None & 29.6 & 3.99--4.00 & 4.61--4.65 & 33 & 2041--2045 & 2046\\
 & Half & 29.6 & 3.69--3.89 & 4.45--4.62 & 36 & 2040--2044 & 2045\\
 & All & 29.6 & 3.10--3.63 & 3.99--4.62 & 87 & 2040--2044 & 2048\\
\addlinespace
Low, 15\%, 2035 & None & 40.2 & 3.51--3.52 & 4.12--4.13 & 33 & 2041--2045 & 2046\\
 & Half & 40.2 & 3.33--3.41 & 3.33--4.11 & 36 & 2040--2044 & 2045\\
 & All & 40.2 & 2.66--3.04 & 3.69--4.11 & 110 & 2040--2044 & 2058\\
\addlinespace
High, 20\%, 2035 & None & 80.0 & 4.42--4.57 & 11.16--11.27 & 142 & 2039--2043 & 2051\\
 & Half & 80.0 & 0.98--1.48 & 10.14--11.03 & 179 & 2040--2044 & 2059\\
 & All & 80.0 & 0.00 & 9.16--10.84 & 232 & 2039--2043 & 2060\\
\addlinespace
Low, 20\%, 2040 & None & 21.4 & 8.63--8.65 & 8.69--8.71 & 42 & 2056--2060 & --\\
 & Half & 21.4 & 7.88--7.89 & 7.95 & 42 & 2056--2060 & --\\
 & All & 21.4 & 7.74 & 7.80--7.81 & 42 & 2056--2060 & --\\
\bottomrule
\end{tabular}
\end{table}
\suppnote{Numerical accuracy and scope}{note:numerics}

\subsection*{Numerical accuracy}
We find entry levels and continuity thresholds by seven bisection steps over additional revenue of 0--150\,USD per MWh. The resulting intervals are 1.17\,USD per MWh wide, so effects smaller than one search step cannot be resolved. Each interval runs from the last value at which the criterion was not met to the first value at which it was met. Figures show the upper bounds, and changes across cases are differences between those bounds. We calculate these differences before rounding, so they may deviate by 0.1 from differences between the printed numbers. A search point is decided once the solver either finds a feasible plan that meets the criterion or proves that none exists. Points still undecided at the initial time limit were solved again with longer limits, so every search within the range ends in a closed interval. Thresholds above 150\,USD per MWh are reported as exceeding the search ceiling.

Methods gives the solver tolerances and time limits. For solves that stop at the time limit, we report the best feasible plan and its remaining gap (Supplementary Table~\ref{tab:status}). Plant totals from such solutions can differ slightly without any real difference in deployment, as with 186 and 187 plants at 150\,USD per MWh.

\begingroup\footnotesize\setlength{\tabcolsep}{4pt}
\begin{longtable}{@{}>{\raggedright\arraybackslash}p{0.47\textwidth}>{\raggedright\arraybackslash}p{0.16\textwidth}>{\raggedright\arraybackslash}p{0.30\textwidth}@{}}
\caption[Solution status of the reported plans]{\textbf{Solver status of reported deployment plans and support cases.} ``Target'' means that the solve stopped at the specified 0.1\% relative optimality gap, and ``Limit'' means that it stopped at the time limit. Parentheses give the final relative gaps in percent. Unless otherwise stated, cases use mid-range first-plant cost, component learning, the reference investment tax credit (ITC) and coordinated deployment. USD, United States dollars.}\label{tab:status}\\
\toprule
Case & Additional revenue (USD per MWh) & Status (gap, \%)\\
\midrule\endfirsthead
\multicolumn{3}{@{}l}{Supplementary Table~\thetable\ (continued)}\\
\toprule
Case & Additional revenue (USD per MWh) & Status (gap, \%)\\
\midrule\endhead
\bottomrule\endfoot
\multicolumn{3}{@{}l}{\emph{Thresholds (Figs.~\ref{main-fig:learning}d and~\ref{main-fig:policy}b; Extended Data Figs.~\ref{main-ed:perspectives}--\ref{main-ed:single} and~\ref{main-ed:continuity})}}\\
All entry and continuity searches & 0--150 & Closed intervals or above 150\\
\addlinespace
\multicolumn{3}{@{}l}{\emph{Revenue path (Fig.~\ref{main-fig:clocks}b; Extended Data Fig.~\ref{main-ed:paths})}}\\
Entry level & 85.5 & Target (0.0)\\
Revenue path & 95.5 & Target (0.0)\\
Revenue path & 105.5 & Target (0.0)\\
Revenue path & 115.5 & Target (0.1)\\
Revenue path & 125.5 & Target (0.1)\\
Revenue path & 135.5 & Target (0.1)\\
Revenue path & 150.0 & Limit (0.2)\\
\addlinespace
\multicolumn{3}{@{}l}{\emph{Low first-plant cost, 20\% system learning}}\\
Entry level & 30.5 & Target (0.1)\\
Revenue path & 50.5 & Limit (0.6)\\
Revenue path & 75.0 & Limit (0.5)\\
Revenue path & 100.0 & Limit (0.4)\\
Revenue path & 150.0 & Limit (0.3)\\
\addlinespace
\multicolumn{3}{@{}l}{\emph{Single changes and policy paths (Figs.~\ref{main-fig:policy}a and~\ref{main-fig:levers})}}\\
Half of unannounced load & 105.5 / 150.0 & Target (0.0) / Limit (0.3)\\
All unannounced load & 105.5 / 150.0 & Target (0.1) / Limit (0.4)\\
Renewal always open & 105.5 / 150.0 & Target (0.1) / Limit (1.6)\\
Purchase windows two years longer & 105.5 / 150.0 & Target (0.0) / Limit (1.5)\\
Plant positions \(\times\)100 & 105.5 / 150.0 & Target (0.1) / Limit (0.2)\\
Plant positions halved & 105.5 / 150.0 & Target (0.0) / Limit (0.2)\\
Strict siting screen & 105.5 / 150.0 & Target (0.0) / Limit (0.3)\\
Sites ready three years later & 105.5 / 150.0 & Target (0.0) / Limit (0.3)\\
Faster manufacturing ramp & 105.5 / 150.0 & Target (0.0) / Limit (0.2)\\
Faster learning & 105.5 / 150.0 & Limit (0.1) / Limit (0.8)\\
Broader learning coverage & 105.5 / 150.0 & Target (0.1) / Limit (0.7)\\
No support & 105.5 / 150.0 & Target (0.0) / Limit (0.3)\\
Extended ITC & 105.5 / 150.0 & Target (0.1) / Limit (0.7)\\
Carbon price instead of ITC & 105.5 / 150.0 & Limit (0.8) / Limit (0.9)\\
ITC and carbon price & 105.5 / 150.0 & Limit (0.6) / Limit (0.9)\\
\addlinespace
\multicolumn{3}{@{}l}{\emph{Faster manufacturing ramps (Extended Data Fig.~\ref{main-ed:manufacturing})}}\\
Mid-range cost, component learning, six variants & 105.5 & Target (0.0)\\
Mid-range cost at 150.0 and low cost with 20\% system learning, 18 variants & 50.5, 150.0 & Limit (0.2--0.6)\\
\addlinespace
\multicolumn{3}{@{}l}{\emph{Minimum support, net-support objective (Fig.~\ref{main-fig:policy}c)}}\\
Low cost, 20\% system learning, support to 2035, five years & 29.6 & Target (0.1)\\
Low cost, 20\% system learning, support to 2035, ten years & 29.6 & Limit (0.1)\\
Low cost, 15\% system learning, support to 2035, five years & 40.2 & Limit (0.1)\\
Low cost, 15\% system learning, support to 2035, ten years & 40.2 & Limit (0.1)\\
Low cost, 20\% system learning, support to 2040, five years & 21.4 & Target (0.1)\\
High cost, 20\% system learning, support to 2035, five years & 80.0 & Limit (3.4)\\
\addlinespace
\multicolumn{3}{@{}l}{\emph{Minimum support with half or all of the unannounced load (Supplementary Table~\ref{tab:unannounced})}}\\
Low cost, 20\% system learning, support to 2035, half / all & 29.6 & Limit (5.2) / Limit (14.7)\\
Low cost, 15\% system learning, support to 2035, half / all & 40.2 & Limit (2.5) / Limit (12.4)\\
Low cost, 20\% system learning, support to 2040, half / all & 21.4 & Limit (0.1) / Limit (0.1)\\
High cost, 20\% system learning, support to 2035, half / all & 80.0 & Limit (34.1) / Limit (32.8)\\
\end{longtable}
\endgroup

\subsection*{Scope}
Several assumptions set the scope of this analysis. SMRs have not yet been manufactured in series, so we transfer component learning rates from analogous activities. We also credit learning when a plant is ordered, share site experience nationally and hold the reactor design fixed at six modules per plant. The demand inventory discounts announced projects by their expected realization, assigns no load where usable capacity is missing and treats unannounced demand separately. Baseline electricity prices approximate the cost of buyers' alternative supply at the regional level. We use additional revenue to measure the price gap without specifying whether buyers, taxpayers or others would close it. The siting screen identifies candidate land for further investigation and does not replace detailed site studies, licensing, land acquisition, cooling water permitting or transmission assessments. We infer interconnection lead times from projects that successfully completed the queue process. Neither the availability of construction financing nor fuel supply constrains orders, so a positive batch value does not show that a project could be financed. Orders are allowed through 2060, and we follow each plant's cash flows to retirement. The reference model coordinates all orders under a single planner. This choice favors deployment because later profits can offset early losses. Finally, the intervals we report are numerical bounds from bisection or optimization, not statistical confidence intervals.
\suppnote{Literature comparison}{note:lit}

\subsection*{Comparing learning rates}
When we compare learning rates across studies, we must account for the costs each rate covers, its measure of cumulative experience and its starting point. For example, a rate measured for factory-built modules does not directly describe the reduction in whole-plant costs per doubling of plants. Rates estimated from historical construction experience may likewise include design changes and regulatory developments as well as repetition. Supplementary Table~\ref{tab:literature} therefore reports both the experience measure and the cost boundary of each estimate. Our 10\% system learning sensitivity is close to the 9.5\% rate adopted by INL and the Annual Technology Baseline (ATB). Yet its assumed 80\% learning share, 20\% fixed floor and module-based experience measure are specific to this study, and the resulting cost curve does not reproduce ATB projections.

\begingroup\footnotesize\setlength{\tabcolsep}{4pt}
\begin{longtable}{@{}>{\raggedright\arraybackslash}p{0.21\textwidth}>{\raggedright\arraybackslash}p{0.30\textwidth}>{\raggedright\arraybackslash}p{0.44\textwidth}@{}}
\caption[Learning representations in the literature and in this study]{\textbf{Learning assumptions in previous studies and the present analysis.} Learning rates are reported per doubling of the stated measure of experience. Literature values should be read as prospective assumptions or estimates that are conditional on each study's definition of costs and experience. ATB, Annual Technology Baseline; INL, Idaho National Laboratory; SMR, small modular reactor.}\label{tab:literature}\\
\toprule
Source & Rate and experience measure & Costs covered and relation to this study\\
\midrule\endfirsthead
\multicolumn{3}{@{}l}{Supplementary Table~\thetable\ (continued)}\\
\toprule
Source & Rate and experience measure & Costs covered and relation to this study\\
\midrule\endhead
\bottomrule\endfoot
Ernst \& Young (2016)\cite{ey2016} & 5--10\% for the whole SMR, with 8\% in the central case; cumulative production & Combines factory rates of 8--15\%, site labor rates of 3--4\% and no learning for site materials. The blended rate covers the whole plant, whereas the factory rate applies only to manufactured equipment.\\
\addlinespace
Stewart and Shirvan (2022)\cite{stewart2022} & Factory 16\%, site labor 13.1\%, site materials 7.1\%; experience tracked by category & Transfers factory learning from other technologies and estimates labor and material learning from historical nuclear construction. The aggregate rate of about 7\% assumes no new equipment and initial factory experience of 100 units.\\
\addlinespace
Vanatta et al. (2025)\cite{vanatta2025} & Module manufacturing 16\%, site work 5\% & Two cost groups spanning the plant, with rules for repeated and parallel construction at one location. Adapted here as two-group learning with national experience (cost reductions at 100\,GW of 44.7\% fleet-wide and 27.6\% per site).\\
\addlinespace
INL and ATB (2024)\cite{aboujaoude2024,nrelatb2024} & 9.5\%; reactor deployment & Prospective aggregate rate synthesized from historical and bottom-up evidence and applied to the whole plant. ATB adopts the INL value.\\
\addlinespace
Department of Energy (2023)\cite{doe2023liftoff} & 12--15\%; reactor to reactor & Assumes repeated construction of one design with a continuous workforce and supply chain. Experience is counted by reactors rather than six-module plants.\\
\addlinespace
US Energy Information Administration (2026)\cite{eia2026emm} & 5\%, 3\% and 1\% in successive experience stages; installed capacity & Applies to advanced nuclear capacity, with a minimum annual rate of improvement.\\
\addlinespace
Department of Energy (2024); Bolisetti et al. (2024)\cite{doe2024liftoff,bolisetti2024} & 45--60\% cumulative cost reduction from the first to the third plant & Captures reductions in early project overruns, design completion and project delivery improvements as well as repeated construction.\\
\addlinespace
This study, component learning & Item-level rates of 2--8\% per doubling of modules or plants; forward whole-plant rate of 3.2\% at the first plant and 1.6\% near 100\,GW; average rate of 2.1\% & Learning covers 45.0\% of first-plant cost, while contingencies, indirect services and other recurring items (55.0\%) remain at their first-plant values. New-plant cost falls by 15.3\% at 100\,GW.\\
\addlinespace
This study, system learning & 10\%, 15\% or 20\%; module-based experience & Applies to 80\% of first-plant cost and leaves a 20\% fixed floor. At 100\,GW, new-plant cost declines by 48.4\%, 60.9\% and 68.9\%, respectively.\\
\end{longtable}
\endgroup

\subsection*{Historical evidence and other technologies}
Earlier work has long proposed component-level aggregation as an explanation for declining whole-technology learning rates as the scope for improvement narrows across constituent activities\cite{ferioli2009,harrison2014}. Related component-based work has also questioned optimistic experience rates for fusion energy\cite{tang2026}. Nuclear cost analyses have similarly separated factory production from site work and examined the role of committed order books\cite{vanatta2025,ey2016,stewart2022,bolisetti2024}. Historical reactor construction costs vary substantially between countries and periods\cite{lovering2016}, and costs rose during the expansion of France's nuclear program\cite{Grubler2010}. In the United States, studies attribute much of the observed cost escalation to indirect expenditure and on-site labor productivity\cite{EashGates2020,Buongiorno2019}. These findings are consistent with the substantial share of first-plant cost that our decomposition assigns to activities and expenditures incurred anew for each project. Our analysis extends this perspective to the size and timing of a national market, in which the location and purchasing cycles of data center customers determine how much cumulative experience individual reactor cost items can acquire.

\subsection*{First-plant cost}
Our first-plant assumption of 10,000\,USD per kW in 2022 dollars follows the conservative overnight capital cost estimate for SMRs in Table~A-1 of the INL assessment\cite{aboujaoude2024}. INL describes this estimate as applying to the first commercial units after demonstration, or the ``beginning of a kind''. We normalize the first six-module plant to this value in all learning representations. This calibration does not identify a separately removable first-of-a-kind overrun relative to the cost of a well-executed first plant. Nor are the contingency allowances, which we hold fixed, the same as cost overruns. Bolisetti et al.\cite{bolisetti2024} distinguish well-executed first plants from projects with large early overruns, and most of their modeled cost reduction from the first to the third plant comes from reducing those overruns. That reduction therefore measures more than the repetition of components. Our reference case holds some accounts fixed, but this choice does not rule out savings from design simplification, better contracting, less rework or smaller contingency allowances. The broader-coverage and first-plant premium sensitivities in Supplementary Note~\ref{note:metrics} explore these pathways.

\FloatBarrier
\addcontentsline{toc}{section}{Supplementary references}
\bibliography{references}

\begin{thebibliography}{10}
\expandafter\ifx\csname url\endcsname\relax
  \def\url#1{\burl{#1}}\fi
\expandafter\ifx\csname urlprefix\endcsname\relax\def\urlprefix{URL }\fi
\providecommand{\bibinfo}[2]{#2}
\providecommand{\eprint}[2][]{\url{#2}}
\providecommand{\doi}[1]{\url{https://doi.org/#1}}
\bibcommenthead

\bibitem{NEA2021}
\bibinfo{author}{{OECD Nuclear Energy Agency}}.
\newblock \bibinfo{title}{Small Modular Reactors: Challenges and
  Opportunities}.
\newblock \bibinfo{type}{Tech. Rep.}, \bibinfo{institution}{OECD Publishing},
  \bibinfo{address}{Paris} (\bibinfo{year}{2021}).
\newblock \doi{10.1787/18fbb76c-en}.

\bibitem{Locatelli2014}
\bibinfo{author}{Locatelli, G.}, \bibinfo{author}{Bingham, C.} \&
  \bibinfo{author}{Mancini, M.}
\newblock \bibinfo{title}{Small modular reactors: A comprehensive overview of
  their economics and strategic aspects}.
\newblock \emph{\bibinfo{journal}{Progress in Nuclear Energy}}
  \textbf{\bibinfo{volume}{73}}, \bibinfo{pages}{75--85}
  (\bibinfo{year}{2014}).
\newblock \doi{10.1016/j.pnucene.2014.01.010}.

\bibitem{mignacca2020}
\bibinfo{author}{Mignacca, B.} \& \bibinfo{author}{Locatelli, G.}
\newblock \bibinfo{title}{Economics and finance of {Small Modular Reactors}: A
  systematic review and research agenda}.
\newblock \emph{\bibinfo{journal}{Renewable and Sustainable Energy Reviews}}
  \textbf{\bibinfo{volume}{118}}, \bibinfo{pages}{109519}
  (\bibinfo{year}{2020}).
\newblock \doi{10.1016/j.rser.2019.109519}.

\bibitem{aboujaoude2024}
\bibinfo{author}{Abou-Jaoude, A.} \emph{et~al.}
\newblock \bibinfo{title}{Meta-Analysis of Advanced Nuclear Reactor Cost
  Estimations}.
\newblock \bibinfo{type}{Tech. Rep.} \bibinfo{number}{INL/RPT-24-77048},
  \bibinfo{institution}{Idaho National Laboratory} (\bibinfo{year}{2024}).
\newblock \doi{10.2172/2371533},
  \urlprefix\url{https://gain.inl.gov/content/uploads/4/2024/06/INL-RPT-24-77048-R1.xlsx}.

\bibitem{nrelatb2024}
\bibinfo{author}{{National Renewable Energy Laboratory}}.
\newblock \bibinfo{title}{Nuclear: 2024 Annual Technology Baseline}
  (\bibinfo{year}{2024}).
\newblock \urlprefix\url{https://atb.nlr.gov/electricity/2024/nuclear}.
\newblock \bibinfo{note}{Accessed 28 October 2026}.

\bibitem{doe2024liftoff}
\bibinfo{author}{{U.S. Department of Energy}}.
\newblock \bibinfo{title}{Pathways to Commercial Liftoff: Advanced Nuclear}.
\newblock \bibinfo{type}{Tech. Rep.}, \bibinfo{institution}{U.S. Department of
  Energy} (\bibinfo{year}{2024}).
\newblock \bibinfo{version}{September 2024 update}.
\newblock
  \urlprefix\url{https://www.energy.gov/sites/default/files/2025-07/LIFTOFF_DOE_Advanced-Nuclear-Update.pdf}.

\bibitem{WNN2023CFPP}
\bibinfo{author}{{World Nuclear News}}.
\newblock \bibinfo{title}{Further cost refinements announced for first {US}
  {SMR} plant} (\bibinfo{year}{2023}).
\newblock
  \urlprefix\url{https://world-nuclear-news.org/articles/further-cost-refinements-announced-for-first-us-sm}.
\newblock \bibinfo{note}{9 January 2023}.

\bibitem{UAMPS2023}
\bibinfo{author}{{Utah Associated Municipal Power Systems}}.
\newblock \bibinfo{title}{Carbon Free Power Project}.
\newblock \urlprefix\url{https://www.uamps.com/carbon-free}.
\newblock \bibinfo{note}{Termination announced 8 November 2023; page accessed
  29 October 2026}.

\bibitem{smith2026}
\bibinfo{author}{Smith, S.~J.} \emph{et~al.}
\newblock \bibinfo{title}{United States Data Center Energy Usage Report: 2025
  Update}.
\newblock \bibinfo{type}{Tech. Rep.} \bibinfo{number}{LBNL-2001758},
  \bibinfo{institution}{Lawrence Berkeley National Laboratory}
  (\bibinfo{year}{2026}).
\newblock \doi{10.71468/P1RP4F}.

\bibitem{nerc2025ltra}
\bibinfo{author}{{North American Electric Reliability Corporation}}.
\newblock \bibinfo{title}{2025 Long-Term Reliability Assessment}.
\newblock \bibinfo{type}{Tech. Rep.}, \bibinfo{institution}{North American
  Electric Reliability Corporation} (\bibinfo{year}{2026}).
\newblock
  \urlprefix\url{https://www.nerc.com/globalassets/our-work/assessments/nerc_ltra_2025.pdf}.

\bibitem{google2024kairos}
\bibinfo{author}{Terrell, M.}
\newblock \bibinfo{title}{New Nuclear Clean Energy Agreement with {Kairos
  Power}}.
\newblock \bibinfo{howpublished}{Google} (\bibinfo{year}{2024}).
\newblock
  \urlprefix\url{https://blog.google/company-news/outreach-and-initiatives/sustainability/google-kairos-power-nuclear-energy-agreement/}.
\newblock \bibinfo{note}{14 October 2024; accessed 28 October 2026}.

\bibitem{Meta2024RFP}
\bibinfo{author}{{Meta}}.
\newblock \bibinfo{title}{Accelerating the Next Wave of Nuclear to Power {AI}
  Innovation} (\bibinfo{year}{2024}).
\newblock \urlprefix\url{https://sustainability.atmeta.com/?p=6672}.
\newblock \bibinfo{note}{3 December 2024}.

\bibitem{WNN2024Amazon}
\bibinfo{author}{{World Nuclear News}}.
\newblock \bibinfo{title}{Amazon invests in {X-energy}, unveils {SMR} project
  plans} (\bibinfo{year}{2024}).
\newblock
  \urlprefix\url{https://world-nuclear-news.org/articles/amazon-invests-in-x-energy-unveils-smr-project-plans}.
\newblock \bibinfo{note}{16 October 2024}.

\bibitem{stewart2022}
\bibinfo{author}{Stewart, W.~R.} \& \bibinfo{author}{Shirvan, K.}
\newblock \bibinfo{title}{Capital cost estimation for advanced nuclear power
  plants}.
\newblock \emph{\bibinfo{journal}{Renewable and Sustainable Energy Reviews}}
  \textbf{\bibinfo{volume}{155}}, \bibinfo{pages}{111880}
  (\bibinfo{year}{2022}).
\newblock \doi{10.1016/j.rser.2021.111880}.

\bibitem{vanatta2025}
\bibinfo{author}{Vanatta, M.}, \bibinfo{author}{Stewart, W.~R.} \&
  \bibinfo{author}{Craig, M.~T.}
\newblock \bibinfo{title}{The role of policy and module manufacturing learning
  in industrial decarbonization by small modular reactors}.
\newblock \emph{\bibinfo{journal}{Nature Energy}}
  \textbf{\bibinfo{volume}{10}}, \bibinfo{pages}{77--89}
  (\bibinfo{year}{2025}).
\newblock \doi{10.1038/s41560-024-01665-w}.

\bibitem{ferioli2009}
\bibinfo{author}{Ferioli, F.}, \bibinfo{author}{Schoots, K.} \&
  \bibinfo{author}{van~der Zwaan, B. C.~C.}
\newblock \bibinfo{title}{Use and limitations of learning curves for energy
  technology policy: A component-learning hypothesis}.
\newblock \emph{\bibinfo{journal}{Energy Policy}}
  \textbf{\bibinfo{volume}{37}}, \bibinfo{pages}{2525--2535}
  (\bibinfo{year}{2009}).
\newblock \doi{10.1016/j.enpol.2008.10.043}.

\bibitem{garrouste2026}
\bibinfo{author}{Garrouste, M.}, \bibinfo{author}{Kochunas, B.},
  \bibinfo{author}{Vanatta, M.} \& \bibinfo{author}{Craig, M.~T.}
\newblock \bibinfo{title}{Technoeconomic competitiveness of small modular
  reactors across {U.S.} power and industrial sectors}.
\newblock \emph{\bibinfo{journal}{Nature Communications}}
  \textbf{\bibinfo{volume}{17}}, \bibinfo{pages}{9399} (\bibinfo{year}{2026}).
\newblock \doi{10.1038/s41467-026-76077-3}.

\bibitem{geo_belles2012}
\bibinfo{author}{Belles, R.~J.}, \bibinfo{author}{Mays, G.~T.},
  \bibinfo{author}{Omitaomu, O.~A.} \& \bibinfo{author}{Poore, W.~P.}
\newblock \bibinfo{title}{Updated Application of Spatial Data Modeling and
  Geographical Information Systems (GIS) for Identification of Potential Siting
  Options for Small Modular Reactors}.
\newblock \bibinfo{type}{Tech. Rep.} \bibinfo{number}{ORNL/TM-2012/403},
  \bibinfo{institution}{Oak Ridge National Laboratory} (\bibinfo{year}{2012}).
\newblock \doi{10.2172/1052267}.
\newblock \bibinfo{note}{Accessed 28 October 2026}.

\bibitem{omitaomu2022}
\bibinfo{author}{Omitaomu, O.~A.}, \bibinfo{author}{Belles, R.},
  \bibinfo{author}{Roberts, N.} \& \bibinfo{author}{Worrall, A.}
\newblock \bibinfo{title}{Methods and system for siting advanced nuclear
  reactors and evaluating energy policy concerns}.
\newblock \emph{\bibinfo{journal}{Progress in Nuclear Energy}}
  \textbf{\bibinfo{volume}{148}}, \bibinfo{pages}{104197}
  (\bibinfo{year}{2022}).
\newblock \doi{10.1016/j.pnucene.2022.104197}.

\bibitem{irs48e}
\bibinfo{author}{{Internal Revenue Service}}.
\newblock \bibinfo{title}{Clean Electricity Investment Credit}
  (\bibinfo{year}{2026}).
\newblock
  \urlprefix\url{https://www.irs.gov/credits-deductions/clean-electricity-investment-credit}.
\newblock \bibinfo{note}{Internal Revenue Code Section 48E}.

\bibitem{epa2023scc}
\bibinfo{author}{{U.S. Environmental Protection Agency}}.
\newblock \bibinfo{title}{{EPA} Report on the Social Cost of Greenhouse Gases:
  Estimates Incorporating Recent Scientific Advances}.
\newblock \bibinfo{type}{Tech. Rep.}, \bibinfo{institution}{U.S. Environmental
  Protection Agency} (\bibinfo{year}{2023}).
\newblock
  \urlprefix\url{https://www.epa.gov/system/files/documents/2023-12/epa_scghg_2023_report_final.pdf}.

\bibitem{eia2026emm}
\bibinfo{author}{{U.S. Energy Information Administration}}.
\newblock \bibinfo{title}{Assumptions to the Annual Energy Outlook 2026:
  Electricity Market Module}.
\newblock \bibinfo{type}{Tech. Rep.}, \bibinfo{institution}{U.S. Energy
  Information Administration} (\bibinfo{year}{2026}).
\newblock
  \urlprefix\url{https://www.eia.gov/outlooks/aeo/assumptions/pdf/EMM_Assumptions.pdf}.

\bibitem{EashGates2020}
\bibinfo{author}{Eash-Gates, P.} \emph{et~al.}
\newblock \bibinfo{title}{Sources of cost overrun in nuclear power plant
  construction call for a new approach to engineering design}.
\newblock \emph{\bibinfo{journal}{Joule}} \textbf{\bibinfo{volume}{4}},
  \bibinfo{pages}{2348--2373} (\bibinfo{year}{2020}).
\newblock \doi{10.1016/j.joule.2020.10.001}.

\bibitem{Buongiorno2019}
\bibinfo{author}{Buongiorno, J.}, \bibinfo{author}{Corradini, M.},
  \bibinfo{author}{Parsons, J.} \& \bibinfo{author}{Petti, D.}
\newblock \bibinfo{title}{Nuclear energy in a carbon-constrained world: Big
  challenges and big opportunities}.
\newblock \emph{\bibinfo{journal}{IEEE Power and Energy Magazine}}
  \textbf{\bibinfo{volume}{17}}, \bibinfo{pages}{69--77}
  (\bibinfo{year}{2019}).
\newblock \doi{10.1109/MPE.2018.2885250}.

\bibitem{schank2011}
\bibinfo{author}{Schank, J.~F.} \emph{et~al.}
\newblock \bibinfo{title}{Learning from Experience: Volume II: Lessons from the
  {U.S. Navy's Ohio, Seawolf, and Virginia} Submarine Programs}.
\newblock \bibinfo{type}{Tech. Rep.} \bibinfo{number}{MG-1128/2-NAVY},
  \bibinfo{institution}{RAND Corporation} (\bibinfo{year}{2011}).
\newblock \urlprefix\url{https://www.rand.org/pubs/monographs/MG1128z2.html}.

\bibitem{gao2019}
\bibinfo{author}{{U.S. Government Accountability Office}}.
\newblock \bibinfo{title}{Columbia Class Submarine: Overly Optimistic Cost
  Estimate Will Likely Lead to Budget Increases}.
\newblock \bibinfo{type}{Tech. Rep.} \bibinfo{number}{GAO-19-497},
  \bibinfo{institution}{U.S. Government Accountability Office}
  (\bibinfo{year}{2019}).
\newblock \urlprefix\url{https://www.gao.gov/products/gao-19-497}.

\bibitem{yeh2007}
\bibinfo{author}{Yeh, S.} \& \bibinfo{author}{Rubin, E.~S.}
\newblock \bibinfo{title}{A centurial history of technological change and
  learning curves for pulverized coal-fired utility boilers}.
\newblock \emph{\bibinfo{journal}{Energy}} \textbf{\bibinfo{volume}{32}},
  \bibinfo{pages}{1996--2005} (\bibinfo{year}{2007}).
\newblock \doi{10.1016/j.energy.2007.03.004}.

\bibitem{rubin2015}
\bibinfo{author}{Rubin, E.~S.}, \bibinfo{author}{Azevedo, I. M.~L.},
  \bibinfo{author}{Jaramillo, P.} \& \bibinfo{author}{Yeh, S.}
\newblock \bibinfo{title}{A review of learning rates for electricity supply
  technologies}.
\newblock \emph{\bibinfo{journal}{Energy Policy}}
  \textbf{\bibinfo{volume}{86}}, \bibinfo{pages}{198--218}
  (\bibinfo{year}{2015}).
\newblock \doi{10.1016/j.enpol.2015.06.011}.

\bibitem{ugulu2018}
\bibinfo{author}{Ugulu, R.~A.} \& \bibinfo{author}{Allen, S.}
\newblock \bibinfo{title}{Using the learning curve theory in the investigation
  of on-site craft gangs' blockwork construction productivity}.
\newblock \emph{\bibinfo{journal}{Built Environment Project and Asset
  Management}} \textbf{\bibinfo{volume}{8}}, \bibinfo{pages}{267--280}
  (\bibinfo{year}{2018}).
\newblock \doi{10.1108/BEPAM-09-2017-0067}.

\bibitem{pellegrino2012}
\bibinfo{author}{Pellegrino, R.}, \bibinfo{author}{Costantino, N.},
  \bibinfo{author}{Pietroforte, R.} \& \bibinfo{author}{Sancilio, S.}
\newblock \bibinfo{title}{Construction of multi-storey concrete structures in
  {Italy}: patterns of productivity and learning curves}.
\newblock \emph{\bibinfo{journal}{Construction Management and Economics}}
  \textbf{\bibinfo{volume}{30}}, \bibinfo{pages}{103--115}
  (\bibinfo{year}{2012}).
\newblock \doi{10.1080/01446193.2012.660776}.

\bibitem{benkard1999}
\bibinfo{author}{Benkard, C.~L.}
\newblock \bibinfo{title}{Learning and Forgetting: The Dynamics of Aircraft
  Production}.
\newblock \bibinfo{type}{Working Paper} \bibinfo{number}{7127},
  \bibinfo{institution}{National Bureau of Economic Research}
  (\bibinfo{year}{1999}).
\newblock \doi{10.3386/w7127}.

\bibitem{harrison2014}
\bibinfo{author}{Harrison, T.~J.}
\newblock \bibinfo{title}{Development of the Mathematics of Learning Curve
  Models for Evaluating Small Modular Reactor Economics}.
\newblock \bibinfo{type}{Tech. Rep.} \bibinfo{number}{ORNL/TM-2014/28},
  \bibinfo{institution}{Oak Ridge National Laboratory} (\bibinfo{year}{2014}).
\newblock \doi{10.2172/1185415}.

\bibitem{bea2026}
\bibinfo{author}{{U.S. Bureau of Economic Analysis}}.
\newblock \bibinfo{title}{National Income and Product Accounts, Table 1.1.9:
  Implicit Price Deflators for Gross Domestic Product} (\bibinfo{year}{2026}).
\newblock
  \urlprefix\url{https://apps.bea.gov/iTable/?reqid=19&step=3&isuri=1&1921=survey&1903=13}.
\newblock \bibinfo{note}{Table 1.1.9, line 1}.

\bibitem{cleanview2026}
\bibinfo{author}{{Cleanview}}.
\newblock \bibinfo{title}{{U.S.} Data Centers} (\bibinfo{year}{2026}).
\newblock \urlprefix\url{https://www.cleanview.co/data-centers/us}.

\bibitem{epoch2026}
\bibinfo{author}{{Epoch AI}}.
\newblock \bibinfo{title}{{AI} Data Centers} (\bibinfo{year}{2026}).
\newblock \urlprefix\url{https://epoch.ai/data/ai-data-centers}.

\bibitem{computeatlas2026}
\bibinfo{author}{{Compute Atlas}}.
\newblock \bibinfo{title}{Compute Atlas Facility Database}
  (\bibinfo{year}{2026}).
\newblock \urlprefix\url{https://www.compute-atlas.com/}.

\bibitem{servercountry2026}
\bibinfo{author}{{Server Country}}.
\newblock \bibinfo{title}{{U.S.} Data Center Project Database}
  (\bibinfo{year}{2026}).
\newblock \urlprefix\url{https://servercountry.org/}.

\bibitem{aterio2026}
\bibinfo{author}{{Aterio}}.
\newblock \bibinfo{title}{{U.S.} Data Centers Dataset and Dashboard}
  (\bibinfo{year}{2026}).
\newblock \urlprefix\url{https://www.aterio.io/datasets/lst_us_data_centers}.

\bibitem{mongird2026}
\bibinfo{author}{Mongird, K.}, \bibinfo{author}{Vernon, C.},
  \bibinfo{author}{Burleyson, C.}, \bibinfo{author}{Akdemir, K.~Z.} \&
  \bibinfo{author}{Rice, J.}
\newblock \bibinfo{title}{IM3 Open Source Data Center Atlas}
  (\bibinfo{year}{2026}).
\newblock \bibinfo{version}{Version 2026.02.09}.
\newblock \doi{10.57931/3017294},
  \urlprefix\url{https://data.msdlive.org/records/p147s-4h760}.
\newblock \bibinfo{note}{Accessed 28 October 2026}.

\bibitem{eia2026}
\bibinfo{author}{{U.S. Energy Information Administration}}.
\newblock \bibinfo{title}{Annual Energy Outlook 2026}.
\newblock \bibinfo{type}{Tech. Rep.}, \bibinfo{institution}{U.S. Energy
  Information Administration} (\bibinfo{year}{2026}).
\newblock \urlprefix\url{https://www.eia.gov/outlooks/aeo/}.

\bibitem{geo_nlcd2025}
\bibinfo{author}{{U.S. Geological Survey}}.
\newblock \bibinfo{title}{Annual National Land Cover Database (NLCD) Collection
  1 Land Cover, Conterminous United States} (\bibinfo{year}{2025}).
\newblock \bibinfo{version}{Version 1.1, June 2025; 2024 land-cover layer}.
\newblock \doi{10.5066/P94UXNTS}.
\newblock \bibinfo{note}{Accessed 28 October 2026}.

\bibitem{geo_padus41}
\bibinfo{author}{{U.S. Geological Survey Gap Analysis Project}}.
\newblock \bibinfo{title}{Protected Areas Database of the United States
  (PAD-US) 4.1: Raster Analysis} (\bibinfo{year}{2024}).
\newblock \bibinfo{version}{Version 4.1; raster released 31 March 2025}.
\newblock \doi{10.5066/P96WBCHS},
  \urlprefix\url{https://www.sciencebase.gov/catalog/item/6759b67ed34edfeb8710a3db}.
\newblock \bibinfo{note}{Accessed 28 October 2026}.

\bibitem{geo_nfhl}
\bibinfo{author}{{Federal Emergency Management Agency}}.
\newblock \bibinfo{title}{National Flood Hazard Layer: Flood Hazard Zones and
  Availability} (\bibinfo{year}{2026}).
\newblock \bibinfo{version}{MapServer layers 28 and 0}.
\newblock
  \urlprefix\url{https://hazards.fema.gov/arcgis/rest/services/public/NFHL/MapServer}.
\newblock \bibinfo{note}{Dataset snapshot used in September 2026; accessed 28
  October 2026}.

\bibitem{geo_nshm2023}
\bibinfo{author}{Petersen, M.~D.}, \bibinfo{author}{Shumway, A.~M.},
  \bibinfo{author}{Powers, P.~M.} \emph{et~al.}
\newblock \bibinfo{title}{Data Release for the 2023 U.S. 50-State National
  Seismic Hazard Model: Uniform-Hazard Ground Motion Maps}
  (\bibinfo{year}{2023}).
\newblock \bibinfo{version}{2023 release, 21 December 2023}.
\newblock \doi{10.5066/P9GNPCOD},
  \urlprefix\url{https://www.sciencebase.gov/catalog/item/64ff886dd34ed30c2057b4d9}.
\newblock \bibinfo{note}{Accessed 28 October 2026}.

\bibitem{geo_faa}
\bibinfo{author}{{Federal Aviation Administration}}.
\newblock \bibinfo{title}{Airports and Runways: Aeronautical Information
  Services} (\bibinfo{year}{2026}).
\newblock \bibinfo{version}{Effective 17 June--12 August 2021}.
\newblock
  \urlprefix\url{https://services6.arcgis.com/ssFJjBXIUyZDrSYZ/arcgis/rest/services/US_Airport/FeatureServer/0}.
\newblock \bibinfo{note}{Dataset snapshot used in September 2026; accessed 28
  October 2026}.

\bibitem{geo_eia8602024}
\bibinfo{author}{{U.S. Energy Information Administration}}.
\newblock \bibinfo{title}{Form EIA-860 Detailed Data: 2024 Final Files}
  (\bibinfo{year}{2026}).
\newblock \bibinfo{version}{2024 final data}.
\newblock
  \urlprefix\url{https://www.eia.gov/electricity/data/eia860/xls/eia8602024.zip}.
\newblock \bibinfo{note}{Dataset snapshot used in September 2026; accessed 28
  October 2026}.

\bibitem{geo_omitaomu2024}
\bibinfo{author}{Omitaomu, F.}, \bibinfo{author}{Belles, R.},
  \bibinfo{author}{Davidson, E.} \& \bibinfo{author}{Kim, T.~K.}
\newblock \bibinfo{title}{Evaluation of Nuclear Power Plant and Coal Power
  Plant Sites for New Nuclear Capacity}.
\newblock \bibinfo{type}{Tech. Rep.} \bibinfo{number}{ORNL/SPR-2024/3483},
  \bibinfo{institution}{Oak Ridge National Laboratory and Argonne National
  Laboratory} (\bibinfo{year}{2024}).
\newblock \bibinfo{version}{3 September 2024}.
\newblock
  \urlprefix\url{https://sai.inl.gov/report/evaluation-of-nuclear-power-plant-and-coal-power-plant-sites-for-new-nuclear-capacity/}.
\newblock \bibinfo{note}{Accessed 28 October 2026}.

\bibitem{geo_queuedup2026}
\bibinfo{author}{Rand, J.} \emph{et~al.}
\newblock \bibinfo{title}{Queued Up: 2026 Edition, Characteristics of Power
  Plants Seeking Transmission Interconnection as of the End of 2025}.
\newblock \bibinfo{type}{Tech. Rep.}, \bibinfo{institution}{Lawrence Berkeley
  National Laboratory and GridTracker} (\bibinfo{year}{2026}).
\newblock \bibinfo{version}{May 2026 edition; project data through 2025}.
\newblock
  \urlprefix\url{https://eta.lbl.gov/publications/queued-2026-edition-characteristics}.
\newblock \bibinfo{note}{Accessed 28 October 2026}.

\bibitem{caiso2024prices}
\bibinfo{author}{{California Independent System Operator}}.
\newblock \bibinfo{title}{Open Access Same-Time Information System: Locational
  Marginal Prices} (\bibinfo{year}{2024}).
\newblock \urlprefix\url{https://oasis.caiso.com/mrioasis/logon.do}.
\newblock \bibinfo{note}{Calendar-year 2024 market observations}.

\bibitem{ercot2024prices}
\bibinfo{author}{{Electric Reliability Council of Texas}}.
\newblock \bibinfo{title}{Historical {DAM} Load Zone and Hub Prices,
  {NP4-180-ER}: 2024} (\bibinfo{year}{2024}).
\newblock
  \urlprefix\url{https://www.ercot.com/mp/data-products/data-product-details?id=NP4-180-ER}.
\newblock \bibinfo{note}{Accessed 4 September 2026}.

\bibitem{isone2024prices}
\bibinfo{author}{{ISO New England}}.
\newblock \bibinfo{title}{Hourly Day-Ahead Locational Marginal Prices}
  (\bibinfo{year}{2024}).
\newblock
  \urlprefix\url{https://www.iso-ne.com/isoexpress/web/reports/pricing/-/tree/lmps-da-hourly}.
\newblock \bibinfo{note}{Calendar-year 2024 market observations}.

\bibitem{miso2024prices}
\bibinfo{author}{{Midcontinent Independent System Operator}}.
\newblock \bibinfo{title}{Market Reports: Day-Ahead Ex-Post Locational Marginal
  Prices} (\bibinfo{year}{2024}).
\newblock
  \urlprefix\url{https://www.misoenergy.org/markets-and-operations/real-time--market-data/market-reports/}.
\newblock \bibinfo{note}{Calendar-year 2024 market observations}.

\bibitem{nyiso2024prices}
\bibinfo{author}{{New York Independent System Operator}}.
\newblock \bibinfo{title}{Day-Ahead Market Zonal Locational Based Marginal
  Prices} (\bibinfo{year}{2024}).
\newblock \urlprefix\url{https://mis.nyiso.com/public/P-2Alist.htm}.
\newblock \bibinfo{note}{Calendar-year 2024 market observations}.

\bibitem{pjm2024prices}
\bibinfo{author}{{PJM Interconnection}}.
\newblock \bibinfo{title}{Data Miner: Day-Ahead Hourly Locational Marginal
  Prices} (\bibinfo{year}{2024}).
\newblock \urlprefix\url{https://dataminer2.pjm.com/feed/da_hrl_lmps}.
\newblock \bibinfo{note}{Calendar-year 2024 market observations}.

\bibitem{spp2024prices}
\bibinfo{author}{{Southwest Power Pool}}.
\newblock \bibinfo{title}{Integrated Marketplace: Day-Ahead Locational Marginal
  Prices by Settlement Location} (\bibinfo{year}{2024}).
\newblock
  \urlprefix\url{https://portal.spp.org/pages/da-lmp-by-settlement-location}.
\newblock \bibinfo{note}{Calendar-year 2024 market observations}.

\bibitem{pjm2026capacity}
\bibinfo{author}{{PJM Interconnection}}.
\newblock \bibinfo{title}{2028/2029 Base Residual Auction Report}.
\newblock \bibinfo{type}{Tech. Rep.}, \bibinfo{institution}{PJM
  Interconnection} (\bibinfo{year}{2026}).
\newblock
  \urlprefix\url{https://www.pjm.com/-/media/DotCom/markets-ops/rpm/rpm-auction-info/2028-2029/2028-2029-bra-results-report.pdf}.
\newblock \bibinfo{note}{14 July 2026}.

\bibitem{isonecapacity}
\bibinfo{author}{{ISO New England}}.
\newblock \bibinfo{title}{Results of the Annual Forward Capacity Auctions}
  (\bibinfo{year}{2026}).
\newblock \urlprefix\url{https://www.iso-ne.com/about/key-stats/markets}.
\newblock \bibinfo{note}{Forward Capacity Auctions 16--18}.

\bibitem{kavulla2025}
\bibinfo{author}{Kavulla, T.}
\newblock \bibinfo{title}{Transmission in {ERCOT}: Are Residential Customers
  Paying Too Much? Remarks on Transmission Cost Allocation and Rate Design in
  {ERCOT}}.
\newblock \bibinfo{howpublished}{NRG Energy, ERCOT Market Summit, Austin,
  Texas} (\bibinfo{year}{2025}).
\newblock
  \urlprefix\url{https://www.nrg.com/assets/documents/energy-policy/ercot-transmission-costs-and-rate-design-remarks-on-feb-25-2025.pdf}.
\newblock \bibinfo{note}{25 February 2025}.

\bibitem{eia8612024}
\bibinfo{author}{{U.S. Energy Information Administration}}.
\newblock \bibinfo{title}{Annual Electric Power Industry Report, Form
  {EIA-861}: 2024 Final Detailed Data Files} (\bibinfo{year}{2025}).
\newblock \urlprefix\url{https://www.eia.gov/electricity/data/eia861/}.
\newblock \bibinfo{note}{Final 2024 release, October--December 2025; accessed 4
  September 2026}.

\bibitem{irs2026ptc}
\bibinfo{author}{{Internal Revenue Service}}.
\newblock \bibinfo{title}{Notice 2026-47: Inflation Adjustment Factor and
  Applicable Amounts for Clean Electricity Production Credit for Calendar Year
  2026}.
\newblock \bibinfo{howpublished}{Internal Revenue Bulletin 2026-41}
  (\bibinfo{year}{2026}).
\newblock \urlprefix\url{https://www.irs.gov/irb/2026-41_irb}.
\newblock \bibinfo{note}{5 October 2026}.

\bibitem{gurobi2026}
\bibinfo{author}{{Gurobi Optimization, LLC}}.
\newblock \bibinfo{title}{Gurobi Optimizer Reference Manual}
  (\bibinfo{year}{2026}).
\newblock
  \urlprefix\url{https://docs.gurobi.com/projects/optimizer/en/current/}.
\newblock \bibinfo{note}{Optimizer release 13.0.3 used for the reported
  calculations}.

\end{thebibliography}


\begin{thebibliography}{10}
\expandafter\ifx\csname url\endcsname\relax
  \def\url#1{\burl{#1}}\fi
\expandafter\ifx\csname urlprefix\endcsname\relax\def\urlprefix{URL }\fi
\providecommand{\bibinfo}[2]{#2}
\providecommand{\eprint}[2][]{\url{#2}}
\providecommand{\doi}[1]{\url{https://doi.org/#1}}
\bibcommenthead

\bibitem{aboujaoude2024}
\bibinfo{author}{Abou-Jaoude, A.} \emph{et~al.}
\newblock \bibinfo{title}{Meta-Analysis of Advanced Nuclear Reactor Cost
  Estimations}.
\newblock \bibinfo{type}{Tech. Rep.} \bibinfo{number}{INL/RPT-24-77048},
  \bibinfo{institution}{Idaho National Laboratory} (\bibinfo{year}{2024}).
\newblock \doi{10.2172/2371533},
  \urlprefix\url{https://gain.inl.gov/content/uploads/4/2024/06/INL-RPT-24-77048-R1.xlsx}.

\bibitem{vanatta2025}
\bibinfo{author}{Vanatta, M.}, \bibinfo{author}{Stewart, W.~R.} \&
  \bibinfo{author}{Craig, M.~T.}
\newblock \bibinfo{title}{The role of policy and module manufacturing learning
  in industrial decarbonization by small modular reactors}.
\newblock \emph{\bibinfo{journal}{Nature Energy}}
  \textbf{\bibinfo{volume}{10}}, \bibinfo{pages}{77--89}
  (\bibinfo{year}{2025}).
\newblock \doi{10.1038/s41560-024-01665-w}.

\bibitem{bea2026}
\bibinfo{author}{{U.S. Bureau of Economic Analysis}}.
\newblock \bibinfo{title}{National Income and Product Accounts, Table 1.1.9:
  Implicit Price Deflators for Gross Domestic Product} (\bibinfo{year}{2026}).
\newblock
  \urlprefix\url{https://apps.bea.gov/iTable/?reqid=19&step=3&isuri=1&1921=survey&1903=13}.
\newblock \bibinfo{note}{Table 1.1.9, line 1}.

\bibitem{schank2011}
\bibinfo{author}{Schank, J.~F.} \emph{et~al.}
\newblock \bibinfo{title}{Learning from Experience: Volume II: Lessons from the
  {U.S. Navy's Ohio, Seawolf, and Virginia} Submarine Programs}.
\newblock \bibinfo{type}{Tech. Rep.} \bibinfo{number}{MG-1128/2-NAVY},
  \bibinfo{institution}{RAND Corporation} (\bibinfo{year}{2011}).
\newblock \urlprefix\url{https://www.rand.org/pubs/monographs/MG1128z2.html}.

\bibitem{gao2019}
\bibinfo{author}{{U.S. Government Accountability Office}}.
\newblock \bibinfo{title}{Columbia Class Submarine: Overly Optimistic Cost
  Estimate Will Likely Lead to Budget Increases}.
\newblock \bibinfo{type}{Tech. Rep.} \bibinfo{number}{GAO-19-497},
  \bibinfo{institution}{U.S. Government Accountability Office}
  (\bibinfo{year}{2019}).
\newblock \urlprefix\url{https://www.gao.gov/products/gao-19-497}.

\bibitem{yeh2007}
\bibinfo{author}{Yeh, S.} \& \bibinfo{author}{Rubin, E.~S.}
\newblock \bibinfo{title}{A centurial history of technological change and
  learning curves for pulverized coal-fired utility boilers}.
\newblock \emph{\bibinfo{journal}{Energy}} \textbf{\bibinfo{volume}{32}},
  \bibinfo{pages}{1996--2005} (\bibinfo{year}{2007}).
\newblock \doi{10.1016/j.energy.2007.03.004}.

\bibitem{rubin2015}
\bibinfo{author}{Rubin, E.~S.}, \bibinfo{author}{Azevedo, I. M.~L.},
  \bibinfo{author}{Jaramillo, P.} \& \bibinfo{author}{Yeh, S.}
\newblock \bibinfo{title}{A review of learning rates for electricity supply
  technologies}.
\newblock \emph{\bibinfo{journal}{Energy Policy}}
  \textbf{\bibinfo{volume}{86}}, \bibinfo{pages}{198--218}
  (\bibinfo{year}{2015}).
\newblock \doi{10.1016/j.enpol.2015.06.011}.

\bibitem{ugulu2018}
\bibinfo{author}{Ugulu, R.~A.} \& \bibinfo{author}{Allen, S.}
\newblock \bibinfo{title}{Using the learning curve theory in the investigation
  of on-site craft gangs' blockwork construction productivity}.
\newblock \emph{\bibinfo{journal}{Built Environment Project and Asset
  Management}} \textbf{\bibinfo{volume}{8}}, \bibinfo{pages}{267--280}
  (\bibinfo{year}{2018}).
\newblock \doi{10.1108/BEPAM-09-2017-0067}.

\bibitem{pellegrino2012}
\bibinfo{author}{Pellegrino, R.}, \bibinfo{author}{Costantino, N.},
  \bibinfo{author}{Pietroforte, R.} \& \bibinfo{author}{Sancilio, S.}
\newblock \bibinfo{title}{Construction of multi-storey concrete structures in
  {Italy}: patterns of productivity and learning curves}.
\newblock \emph{\bibinfo{journal}{Construction Management and Economics}}
  \textbf{\bibinfo{volume}{30}}, \bibinfo{pages}{103--115}
  (\bibinfo{year}{2012}).
\newblock \doi{10.1080/01446193.2012.660776}.

\bibitem{benkard1999}
\bibinfo{author}{Benkard, C.~L.}
\newblock \bibinfo{title}{Learning and Forgetting: The Dynamics of Aircraft
  Production}.
\newblock \bibinfo{type}{Working Paper} \bibinfo{number}{7127},
  \bibinfo{institution}{National Bureau of Economic Research}
  (\bibinfo{year}{1999}).
\newblock \doi{10.3386/w7127}.

\bibitem{harrison2014}
\bibinfo{author}{Harrison, T.~J.}
\newblock \bibinfo{title}{Development of the Mathematics of Learning Curve
  Models for Evaluating Small Modular Reactor Economics}.
\newblock \bibinfo{type}{Tech. Rep.} \bibinfo{number}{ORNL/TM-2014/28},
  \bibinfo{institution}{Oak Ridge National Laboratory} (\bibinfo{year}{2014}).
\newblock \doi{10.2172/1185415}.

\bibitem{smith2026}
\bibinfo{author}{Smith, S.~J.} \emph{et~al.}
\newblock \bibinfo{title}{United States Data Center Energy Usage Report: 2025
  Update}.
\newblock \bibinfo{type}{Tech. Rep.} \bibinfo{number}{LBNL-2001758},
  \bibinfo{institution}{Lawrence Berkeley National Laboratory}
  (\bibinfo{year}{2026}).
\newblock \doi{10.71468/P1RP4F}.

\bibitem{eia2026}
\bibinfo{author}{{U.S. Energy Information Administration}}.
\newblock \bibinfo{title}{Annual Energy Outlook 2026}.
\newblock \bibinfo{type}{Tech. Rep.}, \bibinfo{institution}{U.S. Energy
  Information Administration} (\bibinfo{year}{2026}).
\newblock \urlprefix\url{https://www.eia.gov/outlooks/aeo/}.

\bibitem{cleanview2026}
\bibinfo{author}{{Cleanview}}.
\newblock \bibinfo{title}{{U.S.} Data Centers} (\bibinfo{year}{2026}).
\newblock \urlprefix\url{https://www.cleanview.co/data-centers/us}.

\bibitem{epoch2026}
\bibinfo{author}{{Epoch AI}}.
\newblock \bibinfo{title}{{AI} Data Centers} (\bibinfo{year}{2026}).
\newblock \urlprefix\url{https://epoch.ai/data/ai-data-centers}.

\bibitem{computeatlas2026}
\bibinfo{author}{{Compute Atlas}}.
\newblock \bibinfo{title}{Compute Atlas Facility Database}
  (\bibinfo{year}{2026}).
\newblock \urlprefix\url{https://www.compute-atlas.com/}.

\bibitem{servercountry2026}
\bibinfo{author}{{Server Country}}.
\newblock \bibinfo{title}{{U.S.} Data Center Project Database}
  (\bibinfo{year}{2026}).
\newblock \urlprefix\url{https://servercountry.org/}.

\bibitem{aterio2026}
\bibinfo{author}{{Aterio}}.
\newblock \bibinfo{title}{{U.S.} Data Centers Dataset and Dashboard}
  (\bibinfo{year}{2026}).
\newblock \urlprefix\url{https://www.aterio.io/datasets/lst_us_data_centers}.

\bibitem{mongird2026}
\bibinfo{author}{Mongird, K.}, \bibinfo{author}{Vernon, C.},
  \bibinfo{author}{Burleyson, C.}, \bibinfo{author}{Akdemir, K.~Z.} \&
  \bibinfo{author}{Rice, J.}
\newblock \bibinfo{title}{IM3 Open Source Data Center Atlas}
  (\bibinfo{year}{2026}).
\newblock \bibinfo{version}{Version 2026.02.09}.
\newblock \doi{10.57931/3017294},
  \urlprefix\url{https://data.msdlive.org/records/p147s-4h760}.
\newblock \bibinfo{note}{Accessed 28 October 2026}.

\bibitem{geo_peeringdb}
\bibinfo{author}{{PeeringDB}}.
\newblock \bibinfo{title}{PeeringDB: United States Interconnection Facilities}
  (\bibinfo{year}{2026}).
\newblock \urlprefix\url{https://www.peeringdb.com/api/fac?country=US}.
\newblock \bibinfo{note}{Dataset snapshot used in September 2026; accessed 28
  October 2026}.

\bibitem{geo_belles2012}
\bibinfo{author}{Belles, R.~J.}, \bibinfo{author}{Mays, G.~T.},
  \bibinfo{author}{Omitaomu, O.~A.} \& \bibinfo{author}{Poore, W.~P.}
\newblock \bibinfo{title}{Updated Application of Spatial Data Modeling and
  Geographical Information Systems (GIS) for Identification of Potential Siting
  Options for Small Modular Reactors}.
\newblock \bibinfo{type}{Tech. Rep.} \bibinfo{number}{ORNL/TM-2012/403},
  \bibinfo{institution}{Oak Ridge National Laboratory} (\bibinfo{year}{2012}).
\newblock \doi{10.2172/1052267}.
\newblock \bibinfo{note}{Accessed 28 October 2026}.

\bibitem{omitaomu2022}
\bibinfo{author}{Omitaomu, O.~A.}, \bibinfo{author}{Belles, R.},
  \bibinfo{author}{Roberts, N.} \& \bibinfo{author}{Worrall, A.}
\newblock \bibinfo{title}{Methods and system for siting advanced nuclear
  reactors and evaluating energy policy concerns}.
\newblock \emph{\bibinfo{journal}{Progress in Nuclear Energy}}
  \textbf{\bibinfo{volume}{148}}, \bibinfo{pages}{104197}
  (\bibinfo{year}{2022}).
\newblock \doi{10.1016/j.pnucene.2022.104197}.

\bibitem{geo_omitaomu2024}
\bibinfo{author}{Omitaomu, F.}, \bibinfo{author}{Belles, R.},
  \bibinfo{author}{Davidson, E.} \& \bibinfo{author}{Kim, T.~K.}
\newblock \bibinfo{title}{Evaluation of Nuclear Power Plant and Coal Power
  Plant Sites for New Nuclear Capacity}.
\newblock \bibinfo{type}{Tech. Rep.} \bibinfo{number}{ORNL/SPR-2024/3483},
  \bibinfo{institution}{Oak Ridge National Laboratory and Argonne National
  Laboratory} (\bibinfo{year}{2024}).
\newblock \bibinfo{version}{3 September 2024}.
\newblock
  \urlprefix\url{https://sai.inl.gov/report/evaluation-of-nuclear-power-plant-and-coal-power-plant-sites-for-new-nuclear-capacity/}.
\newblock \bibinfo{note}{Accessed 28 October 2026}.

\bibitem{geo_lopez2023}
\bibinfo{author}{Lopez, A.} \emph{et~al.}
\newblock \bibinfo{title}{Impact of siting ordinances on land availability for
  wind and solar development}.
\newblock \emph{\bibinfo{journal}{Nature Energy}} \textbf{\bibinfo{volume}{8}},
  \bibinfo{pages}{1034--1043} (\bibinfo{year}{2023}).
\newblock \doi{10.1038/s41560-023-01319-3}.

\bibitem{vernon2023}
\bibinfo{author}{Vernon, C.~R.}, \bibinfo{author}{Mongird, K.},
  \bibinfo{author}{Nelson, K.~D.} \& \bibinfo{author}{Rice, J.~S.}
\newblock \bibinfo{title}{Harmonized geospatial data to support infrastructure
  siting feasibility planning for energy system transitions}.
\newblock \emph{\bibinfo{journal}{Scientific Data}}
  \textbf{\bibinfo{volume}{10}}, \bibinfo{pages}{786} (\bibinfo{year}{2023}).
\newblock \doi{10.1038/s41597-023-02694-y}.

\bibitem{geo_nlcd2025}
\bibinfo{author}{{U.S. Geological Survey}}.
\newblock \bibinfo{title}{Annual National Land Cover Database (NLCD) Collection
  1 Land Cover, Conterminous United States} (\bibinfo{year}{2025}).
\newblock \bibinfo{version}{Version 1.1, June 2025; 2024 land-cover layer}.
\newblock \doi{10.5066/P94UXNTS}.
\newblock \bibinfo{note}{Accessed 28 October 2026}.

\bibitem{geo_padus41}
\bibinfo{author}{{U.S. Geological Survey Gap Analysis Project}}.
\newblock \bibinfo{title}{Protected Areas Database of the United States
  (PAD-US) 4.1: Raster Analysis} (\bibinfo{year}{2024}).
\newblock \bibinfo{version}{Version 4.1; raster released 31 March 2025}.
\newblock \doi{10.5066/P96WBCHS},
  \urlprefix\url{https://www.sciencebase.gov/catalog/item/6759b67ed34edfeb8710a3db}.
\newblock \bibinfo{note}{Accessed 28 October 2026}.

\bibitem{geo_tiger2024}
\bibinfo{author}{{U.S. Census Bureau}}.
\newblock \bibinfo{title}{2024 TIGER/Line Shapefiles} (\bibinfo{year}{2024}).
\newblock \bibinfo{version}{2024 release}.
\newblock \urlprefix\url{https://www2.census.gov/geo/tiger/TIGER2024/}.
\newblock \bibinfo{note}{Accessed 28 October 2026}.

\bibitem{geo_censusblocks2020}
\bibinfo{author}{{U.S. Census Bureau}}.
\newblock \bibinfo{title}{TIGERweb Census 2020: Census Blocks}
  (\bibinfo{year}{2020}).
\newblock \bibinfo{version}{2020 Census; 1 January 2020 geography vintage}.
\newblock
  \urlprefix\url{https://tigerweb.geo.census.gov/arcgis/rest/services/TIGERweb/tigerWMS_Census2020/MapServer/10}.
\newblock \bibinfo{note}{Dataset snapshot used in September 2026; accessed 28
  October 2026}.

\bibitem{geo_urban2020}
\bibinfo{author}{{U.S. Census Bureau}}.
\newblock \bibinfo{title}{2020 Census Urban Areas: Population and Housing Unit
  Counts} (\bibinfo{year}{2020}).
\newblock \bibinfo{version}{2020 Census urban areas}.
\newblock
  \urlprefix\url{https://www2.census.gov/geo/docs/reference/ua/ua_list_all.txt}.
\newblock \bibinfo{note}{Dataset snapshot used in September 2026; accessed 28
  October 2026}.

\bibitem{geo_gazetteer2024}
\bibinfo{author}{{U.S. Census Bureau}}.
\newblock \bibinfo{title}{2024 Gazetteer Files: Places, County Subdivisions and
  Counties} (\bibinfo{year}{2024}).
\newblock \bibinfo{version}{2024 national files}.
\newblock
  \urlprefix\url{https://www2.census.gov/geo/docs/maps-data/data/gazetteer/2024_Gazetteer/}.
\newblock \bibinfo{note}{Accessed 28 October 2026}.

\bibitem{geo_state2023}
\bibinfo{author}{{U.S. Census Bureau}}.
\newblock \bibinfo{title}{2023 Cartographic Boundary File: U.S. States,
  1:5,000,000} (\bibinfo{year}{2023}).
\newblock \bibinfo{version}{2023 cartographic boundary release}.
\newblock
  \urlprefix\url{https://www2.census.gov/geo/tiger/GENZ2023/shp/cb_2023_us_state_5m.zip}.
\newblock \bibinfo{note}{Accessed 28 October 2026}.

\bibitem{geo_3dep}
\bibinfo{author}{{U.S. Geological Survey}}.
\newblock \bibinfo{title}{3D Elevation Program: 1 Arc-Second Seamless Digital
  Elevation Models} (\bibinfo{year}{2026}).
\newblock \bibinfo{version}{1 arc-second seamless product}.
\newblock
  \urlprefix\url{https://www.usgs.gov/3d-elevation-program/about-3dep-products-services}.
\newblock \bibinfo{note}{Dataset snapshot used in September 2026; accessed 28
  October 2026}.

\bibitem{geo_nshm2023}
\bibinfo{author}{Petersen, M.~D.}, \bibinfo{author}{Shumway, A.~M.},
  \bibinfo{author}{Powers, P.~M.} \emph{et~al.}
\newblock \bibinfo{title}{Data Release for the 2023 U.S. 50-State National
  Seismic Hazard Model: Uniform-Hazard Ground Motion Maps}
  (\bibinfo{year}{2023}).
\newblock \bibinfo{version}{2023 release, 21 December 2023}.
\newblock \doi{10.5066/P9GNPCOD},
  \urlprefix\url{https://www.sciencebase.gov/catalog/item/64ff886dd34ed30c2057b4d9}.
\newblock \bibinfo{note}{Accessed 28 October 2026}.

\bibitem{geo_qfaults}
\bibinfo{author}{{U.S. Geological Survey}}.
\newblock \bibinfo{title}{Quaternary Fault and Fold Database of the United
  States} (\bibinfo{year}{2026}).
\newblock
  \urlprefix\url{https://www.usgs.gov/programs/earthquake-hazards/faults}.
\newblock \bibinfo{note}{Dataset snapshot used in September 2026; accessed 28
  October 2026}.

\bibitem{geo_landslide2024}
\bibinfo{author}{Belair, G.~M.}, \bibinfo{author}{Jones, J.~M.},
  \bibinfo{author}{Martinez, S.~N.}, \bibinfo{author}{Mirus, B.~B.} \&
  \bibinfo{author}{Wood, N.~J.}
\newblock \bibinfo{title}{Slope-Relief Threshold Landslide Susceptibility
  Models for the United States and Puerto Rico} (\bibinfo{year}{2024}).
\newblock \bibinfo{version}{30 August 2024 data release}.
\newblock \doi{10.5066/P13KAGU3}.
\newblock \bibinfo{note}{Accessed 28 October 2026}.

\bibitem{geo_nfhl}
\bibinfo{author}{{Federal Emergency Management Agency}}.
\newblock \bibinfo{title}{National Flood Hazard Layer: Flood Hazard Zones and
  Availability} (\bibinfo{year}{2026}).
\newblock \bibinfo{version}{MapServer layers 28 and 0}.
\newblock
  \urlprefix\url{https://hazards.fema.gov/arcgis/rest/services/public/NFHL/MapServer}.
\newblock \bibinfo{note}{Dataset snapshot used in September 2026; accessed 28
  October 2026}.

\bibitem{geo_nid}
\bibinfo{author}{{U.S. Army Corps of Engineers}}.
\newblock \bibinfo{title}{National Inventory of Dams} (\bibinfo{year}{2026}).
\newblock \urlprefix\url{https://nid.sec.usace.army.mil/}.
\newblock \bibinfo{note}{Dataset snapshot used in September 2026; accessed 28
  October 2026}.

\bibitem{geo_nwi}
\bibinfo{author}{{U.S. Fish and Wildlife Service}}.
\newblock \bibinfo{title}{National Wetlands Inventory: State Wetlands Data}
  (\bibinfo{year}{2026}).
\newblock
  \urlprefix\url{https://www.fws.gov/program/national-wetlands-inventory/download-state-wetlands-data}.
\newblock \bibinfo{note}{Dataset snapshot used in September 2026; accessed 28
  October 2026}.

\bibitem{geo_crithab}
\bibinfo{author}{{U.S. Fish and Wildlife Service}}.
\newblock \bibinfo{title}{ECOS Critical Habitat Spatial Data: All Species}
  (\bibinfo{year}{2026}).
\newblock
  \urlprefix\url{https://ecos.fws.gov/ecp/report/table/critical-habitat.html}.
\newblock \bibinfo{note}{Dataset snapshot used in September 2026; accessed 28
  October 2026}.

\bibitem{geo_nrhp}
\bibinfo{author}{{National Park Service}}.
\newblock \bibinfo{title}{National Register of Historic Places: Public Spatial
  Dataset} (\bibinfo{year}{2026}).
\newblock
  \urlprefix\url{https://www.nps.gov/subjects/nationalregister/data-downloads.htm}.
\newblock \bibinfo{note}{Dataset snapshot used in September 2026; accessed 28
  October 2026}.

\bibitem{geo_nhd}
\bibinfo{author}{{U.S. Geological Survey}}.
\newblock \bibinfo{title}{National Hydrography Dataset: The National Map
  Hydrography Service} (\bibinfo{year}{2026}).
\newblock
  \urlprefix\url{https://hydro.nationalmap.gov/arcgis/rest/services/nhd/MapServer}.
\newblock \bibinfo{note}{Dataset snapshot used in September 2026; accessed 28
  October 2026}.

\bibitem{geo_waterway}
\bibinfo{author}{{U.S. Department of Transportation, Bureau of Transportation
  Statistics}}.
\newblock \bibinfo{title}{National Transportation Atlas Database: National
  Waterway Network} (\bibinfo{year}{2026}).
\newblock
  \urlprefix\url{https://services7.arcgis.com/n1YM8pTrFmm7L4hs/ArcGIS/rest/services/Waterway_Networks/FeatureServer}.
\newblock \bibinfo{note}{Dataset snapshot used in September 2026; accessed 28
  October 2026}.

\bibitem{geo_faa}
\bibinfo{author}{{Federal Aviation Administration}}.
\newblock \bibinfo{title}{Airports and Runways: Aeronautical Information
  Services} (\bibinfo{year}{2026}).
\newblock \bibinfo{version}{Effective 17 June--12 August 2021}.
\newblock
  \urlprefix\url{https://services6.arcgis.com/ssFJjBXIUyZDrSYZ/arcgis/rest/services/US_Airport/FeatureServer/0}.
\newblock \bibinfo{note}{Dataset snapshot used in September 2026; accessed 28
  October 2026}.

\bibitem{geo_hifldtx}
\bibinfo{author}{{Homeland Infrastructure Foundation-Level Data}}.
\newblock \bibinfo{title}{U.S. Electric Power Transmission Lines: HIFLD Public
  Archive Copy} (\bibinfo{year}{2026}).
\newblock
  \urlprefix\url{https://services2.arcgis.com/FiaPA4ga0iQKduv3/arcgis/rest/services/US_Electric_Power_Transmission_Lines/FeatureServer/0}.
\newblock \bibinfo{note}{Dataset snapshot used in September 2026; accessed 28
  October 2026}.

\bibitem{geo_hifldsubs}
\bibinfo{author}{{Homeland Infrastructure Foundation-Level Data}}.
\newblock \bibinfo{title}{Electric Substations: HIFLD Public Copy}
  (\bibinfo{year}{2026}).
\newblock
  \urlprefix\url{https://services1.arcgis.com/PMShNXB1carltgVf/arcgis/rest/services/Electric_Substations/FeatureServer/0}.
\newblock \bibinfo{note}{Dataset snapshot used in September 2026; accessed 28
  October 2026}.

\bibitem{geo_hifldpipes}
\bibinfo{author}{{U.S. Energy Information Administration}} \&
  \bibinfo{author}{{Homeland Infrastructure Foundation-Level Data}}.
\newblock \bibinfo{title}{Natural Gas, Crude Oil, Hydrocarbon Gas Liquid and
  Petroleum Product Pipeline Layers: Public Archive Copies}
  (\bibinfo{year}{2026}).
\newblock
  \urlprefix\url{https://services2.arcgis.com/FiaPA4ga0iQKduv3/arcgis/rest/services/}.
\newblock \bibinfo{note}{Dataset snapshot used in September 2026; accessed 28
  October 2026}.

\bibitem{geo_frs}
\bibinfo{author}{{U.S. Environmental Protection Agency}}.
\newblock \bibinfo{title}{Facility Registry Service: National Single File}
  (\bibinfo{year}{2026}).
\newblock \urlprefix\url{https://www.epa.gov/frs/frs-data-download-options}.
\newblock \bibinfo{note}{Dataset snapshot used in September 2026; accessed 28
  October 2026}.

\bibitem{geo_greenbook}
\bibinfo{author}{{U.S. Environmental Protection Agency}}.
\newblock \bibinfo{title}{Green Book: GIS Downloads of Nonattainment
  Designation Areas} (\bibinfo{year}{2026}).
\newblock
  \urlprefix\url{https://www.epa.gov/green-book/green-book-gis-download}.
\newblock \bibinfo{note}{Dataset snapshot used in September 2026; accessed 28
  October 2026}.

\bibitem{geo_structures}
\bibinfo{author}{{Federal Emergency Management Agency}} \&
  \bibinfo{author}{{Oak Ridge National Laboratory}}.
\newblock \bibinfo{title}{USA Structures: Building Footprints and Occupancy
  Classification} (\bibinfo{year}{2026}).
\newblock \bibinfo{version}{State releases, May 2023--June 2025}.
\newblock \urlprefix\url{https://disasters.geoplatform.gov/USA_Structures/}.
\newblock \bibinfo{note}{Dataset snapshot used in September 2026; accessed 28
  October 2026}.

\bibitem{geo_wind}
\bibinfo{author}{Hoen, B.} \emph{et~al.}
\newblock \bibinfo{title}{United States Wind Turbine Database}
  (\bibinfo{year}{2018}).
\newblock \bibinfo{version}{Version 9.0, 26 June 2026}.
\newblock \doi{10.5066/F7TX3DN0}.
\newblock \bibinfo{note}{Accessed 28 October 2026}.

\bibitem{geo_solar}
\bibinfo{author}{Fujita, K.~S.} \emph{et~al.}
\newblock \bibinfo{title}{United States Large-Scale Solar Photovoltaic
  Database} (\bibinfo{year}{2026}).
\newblock \bibinfo{version}{Version 4.0, 14 April 2026}.
\newblock \doi{10.5066/P9IA3TUS}.
\newblock \bibinfo{note}{Accessed 28 October 2026}.

\bibitem{geo_karst}
\bibinfo{author}{Weary, D.~J.} \& \bibinfo{author}{Doctor, D.~H.}
\newblock \bibinfo{title}{Karst in the United States: A Digital Map Compilation
  and Database}.
\newblock \bibinfo{type}{Open-File Report} \bibinfo{number}{2014--1156},
  \bibinfo{institution}{U.S. Geological Survey} (\bibinfo{year}{2014}).
\newblock \doi{10.3133/ofr20141156}.
\newblock \bibinfo{note}{Accessed 28 October 2026}.

\bibitem{geo_vs30}
\bibinfo{author}{Worden, C.~B.} \& \bibinfo{author}{Heath, D.~C.}
\newblock \bibinfo{title}{Global Vs30 Map: Topographic-Slope Proxy with
  Regional Embedded Maps} (\bibinfo{year}{2026}).
\newblock \urlprefix\url{https://github.com/usgs/earthquake-global_vs30}.
\newblock \bibinfo{note}{Dataset snapshot used in September 2026; accessed 28
  October 2026}.

\bibitem{geo_mines}
\bibinfo{author}{{National Energy Technology Laboratory}}.
\newblock \bibinfo{title}{Underground Coal Mining: Current, Past and Pre-1977
  Abandoned Mining Layers} (\bibinfo{year}{2026}).
\newblock
  \urlprefix\url{https://arcgis.netl.doe.gov/server/rest/services/Hosted/Coal_Mining_Underground_Current/FeatureServer/0}.
\newblock \bibinfo{note}{Dataset snapshot used in September 2026; accessed 28
  October 2026}.

\bibitem{geo_wildfire}
\bibinfo{author}{Dillon, G.~K.}
\newblock \bibinfo{title}{Wildfire Hazard Potential for the United States
  (270-m)} (\bibinfo{year}{2023}).
\newblock \bibinfo{version}{Version 2023, fourth edition; updated 17 July
  2024}.
\newblock \doi{10.2737/RDS-2015-0047-4}.
\newblock \bibinfo{note}{Accessed 28 October 2026}.

\bibitem{geo_eia8602024}
\bibinfo{author}{{U.S. Energy Information Administration}}.
\newblock \bibinfo{title}{Form EIA-860 Detailed Data: 2024 Final Files}
  (\bibinfo{year}{2026}).
\newblock \bibinfo{version}{2024 final data}.
\newblock
  \urlprefix\url{https://www.eia.gov/electricity/data/eia860/xls/eia8602024.zip}.
\newblock \bibinfo{note}{Dataset snapshot used in September 2026; accessed 28
  October 2026}.

\bibitem{geo_hifldterritory}
\bibinfo{author}{{Oak Ridge National Laboratory}} \& \bibinfo{author}{{U.S.
  Department of Energy, Office of Cybersecurity, Energy Security, and Emergency
  Response}}.
\newblock \bibinfo{title}{Electric Retail Service Territories: HIFLD Layer}
  (\bibinfo{year}{2026}).
\newblock \bibinfo{version}{Updated 24 October 2022}.
\newblock
  \urlprefix\url{https://services3.arcgis.com/OYP7N6mAJJCyH6hd/arcgis/rest/services/Electric_Retail_Service_Territories_HIFLD/FeatureServer/0}.
\newblock \bibinfo{note}{Dataset snapshot used in September 2026; accessed 28
  October 2026}.

\bibitem{eia8612024}
\bibinfo{author}{{U.S. Energy Information Administration}}.
\newblock \bibinfo{title}{Annual Electric Power Industry Report, Form
  {EIA-861}: 2024 Final Detailed Data Files} (\bibinfo{year}{2025}).
\newblock \urlprefix\url{https://www.eia.gov/electricity/data/eia861/}.
\newblock \bibinfo{note}{Final 2024 release, October--December 2025; accessed 4
  September 2026}.

\bibitem{geo_isoregions}
\bibinfo{author}{{Esri Urban Observatory}}.
\newblock \bibinfo{title}{Independent System Operator and Non-ISO Region
  Polygons: Public ArcGIS Copy} (\bibinfo{year}{2026}).
\newblock \bibinfo{version}{2019 boundaries}.
\newblock
  \urlprefix\url{https://services1.arcgis.com/4yjifSiIG17X0gW4/ArcGIS/rest/services/Data_Center_Demand_by_Region/FeatureServer/2}.
\newblock \bibinfo{note}{Dataset snapshot used in September 2026; accessed 28
  October 2026}.

\bibitem{geo_energycommunity}
\bibinfo{author}{{National Energy Technology Laboratory}}.
\newblock \bibinfo{title}{2024 Energy Community Mapping Layers: Coal Closures
  and Metropolitan/Nonmetropolitan Statistical Areas} (\bibinfo{year}{2026}).
\newblock \bibinfo{version}{2024 mapping layers}.
\newblock
  \urlprefix\url{https://arcgis.netl.doe.gov/server/rest/services/Hosted/2024_Coal_Closure_Energy_Communities/FeatureServer/0}.
\newblock \bibinfo{note}{Dataset snapshot used in September 2026; accessed 28
  October 2026}.

\bibitem{geo_queuedup2026}
\bibinfo{author}{Rand, J.} \emph{et~al.}
\newblock \bibinfo{title}{Queued Up: 2026 Edition, Characteristics of Power
  Plants Seeking Transmission Interconnection as of the End of 2025}.
\newblock \bibinfo{type}{Tech. Rep.}, \bibinfo{institution}{Lawrence Berkeley
  National Laboratory and GridTracker} (\bibinfo{year}{2026}).
\newblock \bibinfo{version}{May 2026 edition; project data through 2025}.
\newblock
  \urlprefix\url{https://eta.lbl.gov/publications/queued-2026-edition-characteristics}.
\newblock \bibinfo{note}{Accessed 28 October 2026}.

\bibitem{geo_nrc2024}
\bibinfo{author}{{U.S. Nuclear Regulatory Commission}}.
\newblock \bibinfo{title}{General Site Suitability Criteria for Nuclear Power
  Stations}.
\newblock \bibinfo{type}{Tech. Rep.} \bibinfo{number}{RG 4.7, Revision 4},
  \bibinfo{institution}{U.S. Nuclear Regulatory Commission}
  (\bibinfo{year}{2024}).
\newblock \bibinfo{version}{February 2024}.
\newblock \urlprefix\url{https://www.nrc.gov/docs/ML2334/ML23348A082.pdf}.
\newblock \bibinfo{note}{ADAMS accession ML23348A082; accessed 28 October
  2026}.

\bibitem{geo_faa77}
\bibinfo{author}{{Federal Aviation Administration}}.
\newblock \bibinfo{title}{14 CFR 77.9: Construction or Alteration Requiring
  Notice} (\bibinfo{year}{2026}).
\newblock
  \urlprefix\url{https://www.ecfr.gov/current/title-14/chapter-I/subchapter-E/part-77/subpart-B/section-77.9}.
\newblock \bibinfo{note}{Dataset snapshot used in September 2026; accessed 28
  October 2026}.

\bibitem{caiso2024prices}
\bibinfo{author}{{California Independent System Operator}}.
\newblock \bibinfo{title}{Open Access Same-Time Information System: Locational
  Marginal Prices} (\bibinfo{year}{2024}).
\newblock \urlprefix\url{https://oasis.caiso.com/mrioasis/logon.do}.
\newblock \bibinfo{note}{Calendar-year 2024 market observations}.

\bibitem{ercot2024prices}
\bibinfo{author}{{Electric Reliability Council of Texas}}.
\newblock \bibinfo{title}{Historical {DAM} Load Zone and Hub Prices,
  {NP4-180-ER}: 2024} (\bibinfo{year}{2024}).
\newblock
  \urlprefix\url{https://www.ercot.com/mp/data-products/data-product-details?id=NP4-180-ER}.
\newblock \bibinfo{note}{Accessed 4 September 2026}.

\bibitem{isone2024prices}
\bibinfo{author}{{ISO New England}}.
\newblock \bibinfo{title}{Hourly Day-Ahead Locational Marginal Prices}
  (\bibinfo{year}{2024}).
\newblock
  \urlprefix\url{https://www.iso-ne.com/isoexpress/web/reports/pricing/-/tree/lmps-da-hourly}.
\newblock \bibinfo{note}{Calendar-year 2024 market observations}.

\bibitem{miso2024prices}
\bibinfo{author}{{Midcontinent Independent System Operator}}.
\newblock \bibinfo{title}{Market Reports: Day-Ahead Ex-Post Locational Marginal
  Prices} (\bibinfo{year}{2024}).
\newblock
  \urlprefix\url{https://www.misoenergy.org/markets-and-operations/real-time--market-data/market-reports/}.
\newblock \bibinfo{note}{Calendar-year 2024 market observations}.

\bibitem{nyiso2024prices}
\bibinfo{author}{{New York Independent System Operator}}.
\newblock \bibinfo{title}{Day-Ahead Market Zonal Locational Based Marginal
  Prices} (\bibinfo{year}{2024}).
\newblock \urlprefix\url{https://mis.nyiso.com/public/P-2Alist.htm}.
\newblock \bibinfo{note}{Calendar-year 2024 market observations}.

\bibitem{pjm2024prices}
\bibinfo{author}{{PJM Interconnection}}.
\newblock \bibinfo{title}{Data Miner: Day-Ahead Hourly Locational Marginal
  Prices} (\bibinfo{year}{2024}).
\newblock \urlprefix\url{https://dataminer2.pjm.com/feed/da_hrl_lmps}.
\newblock \bibinfo{note}{Calendar-year 2024 market observations}.

\bibitem{spp2024prices}
\bibinfo{author}{{Southwest Power Pool}}.
\newblock \bibinfo{title}{Integrated Marketplace: Day-Ahead Locational Marginal
  Prices by Settlement Location} (\bibinfo{year}{2024}).
\newblock
  \urlprefix\url{https://portal.spp.org/pages/da-lmp-by-settlement-location}.
\newblock \bibinfo{note}{Calendar-year 2024 market observations}.

\bibitem{pjm2026capacity}
\bibinfo{author}{{PJM Interconnection}}.
\newblock \bibinfo{title}{2028/2029 Base Residual Auction Report}.
\newblock \bibinfo{type}{Tech. Rep.}, \bibinfo{institution}{PJM
  Interconnection} (\bibinfo{year}{2026}).
\newblock
  \urlprefix\url{https://www.pjm.com/-/media/DotCom/markets-ops/rpm/rpm-auction-info/2028-2029/2028-2029-bra-results-report.pdf}.
\newblock \bibinfo{note}{14 July 2026}.

\bibitem{isonecapacity}
\bibinfo{author}{{ISO New England}}.
\newblock \bibinfo{title}{Results of the Annual Forward Capacity Auctions}
  (\bibinfo{year}{2026}).
\newblock \urlprefix\url{https://www.iso-ne.com/about/key-stats/markets}.
\newblock \bibinfo{note}{Forward Capacity Auctions 16--18}.

\bibitem{kavulla2025}
\bibinfo{author}{Kavulla, T.}
\newblock \bibinfo{title}{Transmission in {ERCOT}: Are Residential Customers
  Paying Too Much? Remarks on Transmission Cost Allocation and Rate Design in
  {ERCOT}}.
\newblock \bibinfo{howpublished}{NRG Energy, ERCOT Market Summit, Austin,
  Texas} (\bibinfo{year}{2025}).
\newblock
  \urlprefix\url{https://www.nrg.com/assets/documents/energy-policy/ercot-transmission-costs-and-rate-design-remarks-on-feb-25-2025.pdf}.
\newblock \bibinfo{note}{25 February 2025}.

\bibitem{irs48e}
\bibinfo{author}{{Internal Revenue Service}}.
\newblock \bibinfo{title}{Clean Electricity Investment Credit}
  (\bibinfo{year}{2026}).
\newblock
  \urlprefix\url{https://www.irs.gov/credits-deductions/clean-electricity-investment-credit}.
\newblock \bibinfo{note}{Internal Revenue Code Section 48E}.

\bibitem{irs2026ptc}
\bibinfo{author}{{Internal Revenue Service}}.
\newblock \bibinfo{title}{Notice 2026-47: Inflation Adjustment Factor and
  Applicable Amounts for Clean Electricity Production Credit for Calendar Year
  2026}.
\newblock \bibinfo{howpublished}{Internal Revenue Bulletin 2026-41}
  (\bibinfo{year}{2026}).
\newblock \urlprefix\url{https://www.irs.gov/irb/2026-41_irb}.
\newblock \bibinfo{note}{5 October 2026}.

\bibitem{epa2023scc}
\bibinfo{author}{{U.S. Environmental Protection Agency}}.
\newblock \bibinfo{title}{{EPA} Report on the Social Cost of Greenhouse Gases:
  Estimates Incorporating Recent Scientific Advances}.
\newblock \bibinfo{type}{Tech. Rep.}, \bibinfo{institution}{U.S. Environmental
  Protection Agency} (\bibinfo{year}{2023}).
\newblock
  \urlprefix\url{https://www.epa.gov/system/files/documents/2023-12/epa_scghg_2023_report_final.pdf}.

\bibitem{ey2016}
\bibinfo{author}{{Ernst \& Young}}.
\newblock \bibinfo{title}{Small Modular Reactors: Can Building Nuclear Power
  Become More Cost-effective?}
\newblock \bibinfo{type}{Tech. Rep.}, \bibinfo{institution}{Ernst \& Young}
  (\bibinfo{year}{2016}).
\newblock
  \urlprefix\url{https://assets.publishing.service.gov.uk/media/5a8244b8ed915d74e6236aef/TEA_Projects_5-7_-_SMR_Cost_Reduction_Study.pdf}.
\newblock \bibinfo{note}{Prepared for the UK Department of Energy and Climate
  Change; Techno-Economic Assessment Projects 5--7}.

\bibitem{stewart2022}
\bibinfo{author}{Stewart, W.~R.} \& \bibinfo{author}{Shirvan, K.}
\newblock \bibinfo{title}{Capital cost estimation for advanced nuclear power
  plants}.
\newblock \emph{\bibinfo{journal}{Renewable and Sustainable Energy Reviews}}
  \textbf{\bibinfo{volume}{155}}, \bibinfo{pages}{111880}
  (\bibinfo{year}{2022}).
\newblock \doi{10.1016/j.rser.2021.111880}.

\bibitem{nrelatb2024}
\bibinfo{author}{{National Renewable Energy Laboratory}}.
\newblock \bibinfo{title}{Nuclear: 2024 Annual Technology Baseline}
  (\bibinfo{year}{2024}).
\newblock \urlprefix\url{https://atb.nlr.gov/electricity/2024/nuclear}.
\newblock \bibinfo{note}{Accessed 28 October 2026}.

\bibitem{doe2023liftoff}
\bibinfo{author}{{U.S. Department of Energy}}.
\newblock \bibinfo{title}{Pathways to Commercial Liftoff: Advanced Nuclear}.
\newblock \bibinfo{type}{Tech. Rep.}, \bibinfo{institution}{U.S. Department of
  Energy} (\bibinfo{year}{2023}).
\newblock \bibinfo{version}{March 2023 edition}.
\newblock
  \urlprefix\url{https://www.energy.gov/sites/default/files/2025-07/LIFTOFF_DOE_Advanced-Nuclear.pdf}.

\bibitem{eia2026emm}
\bibinfo{author}{{U.S. Energy Information Administration}}.
\newblock \bibinfo{title}{Assumptions to the Annual Energy Outlook 2026:
  Electricity Market Module}.
\newblock \bibinfo{type}{Tech. Rep.}, \bibinfo{institution}{U.S. Energy
  Information Administration} (\bibinfo{year}{2026}).
\newblock
  \urlprefix\url{https://www.eia.gov/outlooks/aeo/assumptions/pdf/EMM_Assumptions.pdf}.

\bibitem{doe2024liftoff}
\bibinfo{author}{{U.S. Department of Energy}}.
\newblock \bibinfo{title}{Pathways to Commercial Liftoff: Advanced Nuclear}.
\newblock \bibinfo{type}{Tech. Rep.}, \bibinfo{institution}{U.S. Department of
  Energy} (\bibinfo{year}{2024}).
\newblock \bibinfo{version}{September 2024 update}.
\newblock
  \urlprefix\url{https://www.energy.gov/sites/default/files/2025-07/LIFTOFF_DOE_Advanced-Nuclear-Update.pdf}.

\bibitem{bolisetti2024}
\bibinfo{author}{Bolisetti, C.} \emph{et~al.}
\newblock \bibinfo{title}{Quantifying Capital Cost Reduction Pathways for
  Advanced Nuclear Reactors}.
\newblock \bibinfo{type}{Tech. Rep.}, \bibinfo{institution}{Idaho National
  Laboratory} (\bibinfo{year}{2024}).
\newblock
  \urlprefix\url{https://sai.inl.gov/content/uploads/29/2024/11/Sort_109810.pdf}.
\newblock \bibinfo{note}{6 June 2024}.

\bibitem{ferioli2009}
\bibinfo{author}{Ferioli, F.}, \bibinfo{author}{Schoots, K.} \&
  \bibinfo{author}{van~der Zwaan, B. C.~C.}
\newblock \bibinfo{title}{Use and limitations of learning curves for energy
  technology policy: A component-learning hypothesis}.
\newblock \emph{\bibinfo{journal}{Energy Policy}}
  \textbf{\bibinfo{volume}{37}}, \bibinfo{pages}{2525--2535}
  (\bibinfo{year}{2009}).
\newblock \doi{10.1016/j.enpol.2008.10.043}.

\bibitem{tang2026}
\bibinfo{author}{Tang, L.}, \bibinfo{author}{Noll, B.}, \bibinfo{author}{Panda,
  A.} \& \bibinfo{author}{Schmidt, T.~S.}
\newblock \bibinfo{title}{Fusion power experience rates are overestimated}.
\newblock \emph{\bibinfo{journal}{Nature Energy}}
  \textbf{\bibinfo{volume}{11}}, \bibinfo{pages}{926--934}
  (\bibinfo{year}{2026}).
\newblock \doi{10.1038/s41560-026-02023-8}.

\bibitem{lovering2016}
\bibinfo{author}{Lovering, J.~R.}, \bibinfo{author}{Yip, A.} \&
  \bibinfo{author}{Nordhaus, T.}
\newblock \bibinfo{title}{Historical construction costs of global nuclear power
  reactors}.
\newblock \emph{\bibinfo{journal}{Energy Policy}}
  \textbf{\bibinfo{volume}{91}}, \bibinfo{pages}{371--382}
  (\bibinfo{year}{2016}).
\newblock \doi{10.1016/j.enpol.2016.01.011}.

\bibitem{Grubler2010}
\bibinfo{author}{Grubler, A.}
\newblock \bibinfo{title}{The costs of the {F}rench nuclear scale-up: A case of
  negative learning by doing}.
\newblock \emph{\bibinfo{journal}{Energy Policy}}
  \textbf{\bibinfo{volume}{38}}, \bibinfo{pages}{5174--5188}
  (\bibinfo{year}{2010}).
\newblock \doi{10.1016/j.enpol.2010.05.003}.

\bibitem{EashGates2020}
\bibinfo{author}{Eash-Gates, P.} \emph{et~al.}
\newblock \bibinfo{title}{Sources of cost overrun in nuclear power plant
  construction call for a new approach to engineering design}.
\newblock \emph{\bibinfo{journal}{Joule}} \textbf{\bibinfo{volume}{4}},
  \bibinfo{pages}{2348--2373} (\bibinfo{year}{2020}).
\newblock \doi{10.1016/j.joule.2020.10.001}.

\bibitem{Buongiorno2019}
\bibinfo{author}{Buongiorno, J.}, \bibinfo{author}{Corradini, M.},
  \bibinfo{author}{Parsons, J.} \& \bibinfo{author}{Petti, D.}
\newblock \bibinfo{title}{Nuclear energy in a carbon-constrained world: Big
  challenges and big opportunities}.
\newblock \emph{\bibinfo{journal}{IEEE Power and Energy Magazine}}
  \textbf{\bibinfo{volume}{17}}, \bibinfo{pages}{69--77}
  (\bibinfo{year}{2019}).
\newblock \doi{10.1109/MPE.2018.2885250}.

\end{thebibliography}

\end{bibunit}
\end{document}